\documentclass[10pt,a4paper]{article}
\pdfoutput=1

\usepackage[T1]{fontenc}
\usepackage[utf8]{inputenc}
\usepackage[english]{babel}
\usepackage{lmodern}
\input{glyphtounicode}
\usepackage{geometry}
\usepackage{setspace}
\usepackage{microtype}
\usepackage{ragged2e}
\usepackage{caption}
\usepackage{xcolor}
\usepackage{graphicx}
\usepackage{float}

\usepackage{amsmath,amssymb,amsfonts,amsthm,mathtools}
\usepackage{bbm}
\usepackage{bm}
\usepackage{xparse}
\usepackage{relsize}

\usepackage{booktabs,array,tabularx,longtable,multirow,makecell,dcolumn,colortbl}
\usepackage{enumitem}

\usepackage{tikz}
\usepackage{pgfplots}
\pgfplotsset{compat=1.18}
\usetikzlibrary{arrows,decorations.markings,shadows}

\usepackage[colorlinks=true,linkcolor=blue,citecolor=blue,urlcolor=blue]{hyperref}
\usepackage{cleveref}
\usetikzlibrary{calc,decorations.pathreplacing,fit,shapes.misc}
\theoremstyle{plain}
\newtheorem{theorem}{Theorem}[section]
\newtheorem{lemma}{Lemma}
\newtheorem{proposition}{Proposition}[section]
\newtheorem{corollary}{Corollary}[section]
\newtheorem{definition}{Definition}
\theoremstyle{remark}
\newtheorem{remark}{Remark}
\newtheorem{example}{Example}[section]

\usepackage{amssymb}

\NewDocumentCommand{\ceil}{s O{} m}{%
	\IfBooleanTF{#1}{\left\lceil#3\right\rceil}{#2\lceil#3#2\rceil}}
\newcommand{\boldone}{\mathbbm{1}}

\usepackage{scalerel} %

\usepackage{relsize}

\newcommand{\Ind}[1]{%
	\mathchoice
	{\mathord{\scalebox{1}[1.28]{$\displaystyle\mathbb{I}$}}_{\smash{\raisebox{0.35ex}{$\scriptstyle\{\,#1\,\}$}}}}
	{\mathord{\scalebox{1}[1.28]{$\textstyle\mathbb{I}$}}_{\smash{\raisebox{0.35ex}{$\scriptstyle\{\,#1\,\}$}}}}
	{\mathord{\scalebox{1}[1.18]{$\scriptstyle\mathbb{I}$}}_{\smash{\raisebox{0.24ex}{$\scriptscriptstyle\{\,#1\,\}$}}}}
	{\mathord{\scalebox{1}[1.12]{$\scriptscriptstyle\mathbb{I}$}}_{\smash{\raisebox{0.20ex}{$\scriptscriptstyle\{\,#1\,\}$}}}}%
}
\title{A Rank-Based Diagonal--Off-Diagonal Test of Independence for Continuous Random Variables}

\author{%
  Sergio Luis Mercado Londo\~no\\
  \small\textit{Instituto de Matem\'aticas, Universidad de Antioquia,}\\
  \small\textit{Calle 67, No~53--108, Medell\'in, Colombia}\\
  \small E-mail: \href{mailto:luis.mercado@udea.edu.co}{\texttt{luis.mercado@udea.edu.co}}\\[0.8em]
  Christian E. Galarza\\
  \small\textit{ESPOL Polytechnic University, Guayaquil, Ecuador}\\
  \small E-mail: \href{mailto:chedgala@espol.edu.ec}{\texttt{chedgala@espol.edu.ec}}%
}

\date{} %

\begin{document}
	\justifying
	\maketitle	
\begin{abstract}

We propose a rank-based test of independence for two continuous random
variables using a diagonal--off-diagonal contrast. At each pivot observation,
the statistic compares an opposite-quadrant frequency from
the original paired sample with a weighted benchmark constructed from
off-diagonal marginal recombinations. An exact combinatorial identity links
this benchmark to the product of four leave--one--out marginal counts. This
identity, combined with a rank sweep using a binary indexed tree, permits
exact evaluation in $O(n\log n)$ time and $O(n)$ memory. We derive
finite-sample bounds and the exact null mean, establish invariance
under strictly monotone marginal transformations and coordinate reflections,
and identify the associated copula functional. Under independence,
\(90\sqrt n\,(\mathbb S_n^{\mathbf X}-\mu_n)\rightsquigarrow N(0,1)\), while
permutation calibration provides finite-sample validity. Monte Carlo results
support the asymptotic approximation and the first-order empirical-copula
representation. They also compare the proposed test with ten established
procedures and seven modern benchmarks (canonical raw-data distance covariance and six rank-scale procedures) across
linear, hidden nonlinear, and visible nonlinear dependence structures. The proposed test performs particularly well for several symmetric and hidden nonlinear alternatives, although no method is uniformly best. A breast-cancer gene-expression application illustrates its use as an
unsigned screen for pairwise dependence. Both
the asymptotic and exact-permutation tests are consistent against every fixed
alternative satisfying $\mathcal S(C)\ne1/36$. An explicit dependent copula
with $\mathcal S(C)=1/36$ shows that this functional does not characterize
independence; hence the consistency theorem does not extend to the
unrestricted copula class through population separation alone.
\end{abstract}
	
	
\section{Introduction}
Let $\boldsymbol{X}=(X_1,X_2)$ be a continuous bivariate random vector
with joint cumulative distribution function $F_{12}$ and marginal cumulative
distribution functions $F_1$ and $F_2$. Given an i.i.d.\ sample
$(X_{11},X_{21}),\ldots,(X_{1n},X_{2n})$, we study the null hypothesis
$H_0:X_1\perp X_2$. The proposed statistic compares the original pairing
with a weighted benchmark defined on the recombined off-diagonal set. It is
rank-based, can take either sign, and is invariant under marginal
reflections. Its sign records an excess or deficit relative to the benchmark,
not the direction of association.

Our main results are exact $O(n\log n)$ computation, deterministic
finite-sample bounds, monotone-marginal invariance, the exact null mean,
finite-sample validity of permutation calibration, and asymptotic normality
under independence. We also prove consistency of both the asymptotic and
exact-permutation tests for every fixed alternative separated from the null
by the population functional. An explicit absolutely continuous dependent
copula on the null level set, however, shows that this functional does not
characterize independence over the unrestricted copula class. The
counterexample delimits the consistency claim and distinguishes it from the
established omnibus guarantee of HHG~\cite{HellerGorfine2013}.

Nonparametric tests of bivariate dependence have a long history.
Rank-based measures include Spearman's $\rho_S$~\cite{Spearman1904} and
Kendall's $\tau$~\cite{Kendall1938}. Omnibus rank procedures
include Hoeffding's coefficient~\cite{Hoeffding1948}, the
Blum--Kiefer--Rosenblatt coefficient~\cite{BlumKieferRosenblatt1961},
and tests based on empirical copula processes
\cite{GenestRemillard2004,genest2019testing}. Our construction differs
from signed rank correlations by comparing a paired opposite-quadrant
frequency with a weighted off-diagonal benchmark. The following sections
define the statistic, establish its finite-sample properties and population
target, and describe permutation-based inference.

The broad principles of comparing a joint law with the product of its
marginals and calibrating independence tests by permutation are not new;
for example, Berrett, Kontoyiannis, and Samworth develop permutation tests
based on U-statistic estimators of an $L^2$ joint-versus-product discrepancy
\cite{BerrettKontoyiannisSamworth2021}. Nor is $O(n\log n)$ computation by
itself unique among bivariate rank tests: Even-Zohar gives algorithms of that
order for Hoeffding's $D$, the Blum--Kiefer--Rosenblatt $R$, and
Bergsma--Dassios--Yanagimoto $\tau^*$ \cite{EvenZohar2020}. Our contribution is narrower. An earlier stage of the first author's research on
variations of Hoeffding-type independence statistics was documented in his
doctoral thesis \cite{SergioLM2018}, and we make no priority claim for
material already contained in it. The present article develops the particular
weighted diagonal--off-diagonal opposite-quadrant contrast, the exact identity
reducing its recombination benchmark to four leave--one--out marginal counts,
and the resulting finite-sample and copula-functional theory. Its organizing
principle is that the same opposite-quadrant geometry defines the sample
contrast, yields the factorized recombination benchmark, and supports the
rank-sweep algorithm; the theory and implementation thus arise from one
construction rather than from separate devices. To the best of our
knowledge, apart from that thesis, we have not found a prior report of this specific
combination of statistic, identity, and theory. We do not claim that marginal recombination,
permutation calibration, quadrant counting, or fast rank algorithms are new
in themselves.

Modern omnibus approaches include distance covariance, which characterizes
independence for random vectors with finite first moments
\cite{SzekelyRizzoBakirov2007}, and kernel criteria based on reproducing-kernel
Hilbert spaces \cite{GrettonEtAl2005}, including the Hilbert--Schmidt
independence criterion (HSIC) \cite{GrettonEtAl2005HSIC}. More recently,
Shekhar, Kim, and Ramdas introduced the cross-statistic variants xHSIC and
xdCov \cite{ShekharKimRamdas2023}. Their construction modifies HSIC and
distance covariance so that a standard-normal limiting null distribution is
available, thereby avoiding permutation calibration; the resulting tests
remain consistent against fixed alternatives and retain rate-optimality over
the smooth classes studied by those authors. Their work and ours both seek a
computationally convenient Gaussian calibration, but for different statistics
and through different asymptotic arguments.

Other important developments include the
Bergsma--Dassios sign covariance $\tau^*$ \cite{BergsmaDassios2014}. For
continuous bivariate laws, its nonnegative population coefficient vanishes
exactly at independence, so its associated permutation test is omnibus
consistent, unlike Kendall's $\tau$ and Spearman's $\rho_S$. Subsequent work
placed $\tau^*$, Hoeffding's $D$, and related statistics in the broader class
of symmetric rank covariances, including multivariate extensions and efficient
U-statistic computation \cite{WeihsDrtonMeinshausen2018}. Maxima of $D$, the
Blum--Kiefer--Rosenblatt coefficient, and $\tau^*$ have also been developed
for distribution-free, high-dimensional testing of pairwise independence
\cite{DrtonHanShi2020}. These identification guarantees contrast with
the present functional:
Proposition~\ref{prop:failure-omnibus-identification} shows that its null
population value can also occur under dependence, so our consistency result
is necessarily restricted to alternatives separated by that functional.

Other modern procedures include multiscale graph correlation
\cite{VogelsteinEtAl2019} and the Multi-scale Fisher independence test
(MultiFIT) of Gorsky and Ma \cite{GorskyMa2022MultiFIT}. MultiFIT adaptively
scans nested dyadic partitions, applies Fisher exact tests to local
$2\times2$ tables, and controls the global level in finite samples through
multiple-testing adjustment, without resampling or a large-sample
approximation. Its nearly linear computational design also extends to two
random vectors rather than only two scalar variables. Chatterjee's rank
correlation \cite{Chatterjee2021} combines $O(n\log n)$ computation with a
population coefficient that vanishes exactly at independence, although its
independence test can have limited local power for some smooth alternatives;
nearest-neighbor extensions were developed to improve that behavior
\cite{LinHan2023}. A complementary recent direction uses sequential ranks and
test martingales to obtain time-uniform type-I error control when observations
are monitored continuously \cite{HenziLaw2024}. That sequential setting is
distinct from the fixed-sample problem considered here. These methods show that
computational complexity, omnibus identification, sensitivity to particular
alternative geometries, and calibration are distinct properties, and that no single
criterion is preferable in all settings.

Table~\ref{tab:conceptual-comparison} makes these distinctions explicit.
It compares population targets and identification separately from
implementation properties; entries refer to the canonical procedures, since
rank-transforming a distance or kernel method changes its invariance and its
population target.

\begin{table}[p]
\centering
\caption{Conceptual comparison with representative independence procedures.
``Identifies independence'' refers to the stated population setting, not to
finite-sample power. Computational orders describe one statistic evaluation,
not the cost of repeating it over permutations.}
\label{tab:conceptual-comparison}
\small
\setlength{\tabcolsep}{4pt}
\renewcommand{\arraystretch}{1.12}
\begin{tabularx}{\textwidth}{@{}p{.16\textwidth}X p{.25\textwidth}@{}}
\toprule
Method & Population target & Identifies independence?\\
\midrule
Proposed & Centered opposite-quadrant functional
$\mathcal S(C)-1/36$ & No over the unrestricted copula class; yes only on
classes separated by this functional.\\
Hoeffding $D$~\cite{Hoeffding1948} &
$\int(C-uv)^2\,dC$ & Not without qualifications over all continuous-margin
distributions; it identifies independence on the regular classes stated in
the classical theory.\\
BKR $R$~\cite{BlumKieferRosenblatt1961} &
$\int(C-uv)^2\,du\,dv$ & Yes for continuous bivariate margins.\\
$\tau^*$~\cite{BergsmaDassios2014,WeihsDrtonMeinshausen2018} &
Sign covariance based on concordance patterns of four observations & Yes for
continuous bivariate distributions.\\
Chatterjee $\xi$~\cite{Chatterjee2021} &
Directional conditional-distribution dependence coefficient & Yes:
$\xi(X,Y)=0$ iff $X$ and $Y$ are independent; the coefficient is asymmetric.\\
Lin--Han $\xi_{n,M}^{\pm}$~\cite{LinHan2023} &
Multi-right-nearest-neighbor estimator of the same directional population
coefficient, maximized over the two response signs & Yes under the conditions
stated by Lin and Han when $M/n\to0$.\\
Distance covariance~\cite{SzekelyRizzoBakirov2007} &
Weighted distance between the joint characteristic function and the product
of the marginals & Yes for random vectors with finite first moments.\\
HSIC~\cite{GrettonEtAl2005HSIC} &
Squared Hilbert--Schmidt norm of a kernel cross-covariance operator & Yes
when characteristic kernels are used.\\
HHG~\cite{HellerGorfine2013} &
Aggregation of local distance-rank $2\times2$ association scores & Yes
against general dependent alternatives in its stated metric-space setting.\\
\bottomrule
\end{tabularx}

\vspace{1em}
\begin{tabularx}{\textwidth}{@{}p{.15\textwidth}p{.18\textwidth}X p{.20\textwidth}p{.18\textwidth}@{}}
\toprule
Method & One evaluation & Invariance & Principal scope & Typical calibration\\
\midrule
Proposed & $O(n\log n)$; $O(n)$ memory & Strictly monotone marginal
transformations and coordinate reflections & Two continuous scalar margins;
no ties in the present theory & Exact permutation or asymptotic normal\\
Hoeffding $D$ & $O(n\log n)$ with a fast rank algorithm
\cite{EvenZohar2020} & Rank/monotone marginal invariance & Two scalar margins
& Asymptotic or permutation\\
BKR $R$ & $O(n\log n)$ with a fast rank algorithm
\cite{EvenZohar2020} & Rank/monotone marginal invariance & Two scalar margins
& Asymptotic or permutation\\
$\tau^*$ & $O(n\log n)$ with a fast rank algorithm
\cite{EvenZohar2020} & Rank/monotone marginal invariance & Two scalar margins
& Permutation or asymptotic\\
Chatterjee $\xi$ & $O(n\log n)$ & Rank invariant but directional in its
arguments & Two scalar variables & Asymptotic or permutation\\
Lin--Han $\xi_{n,M}^{\pm}$ & $O(n\log n+nM)$ & Rank invariant and invariant
to response-sign reversal by construction & Two scalar variables &
Simulation from the distribution-free rank null\\
Distance covariance & $O(n^2)$ direct; $O(n\log n)$ specialized univariate
algorithm~\cite{HuoSzekely2016} & Euclidean rather than arbitrary-monotone
invariance & Random vectors & Permutation or asymptotic\\
HSIC & $O(n^2)$ direct & Depends on the selected kernels & General domains
with valid kernels & Permutation, bootstrap, or asymptotic\\
HHG & Pairwise-distance implementation; at least quadratic direct storage or
work & Distance-rank geometry, not arbitrary marginal monotonicity & Random
vectors/metric data & Permutation; large-sample variants also exist\\
\bottomrule
\end{tabularx}
\end{table}
	
\section{Construction of the statistic}\label{label:Nonparametric}
\begin{definition} \label{def:cartesian_concordance}
Let \(X_1\) and \(X_2\) be continuous random variables with marginal
cumulative distribution functions (cdfs) \(F_1\) and \(F_2\), respectively.
Let \(\mathbf{X}=(X_1,X_2)\) denote the corresponding bivariate random vector,
with joint cdf \(F_{12}\). For $n\geq3$, let
$\{(X_{1j},X_{2j})\}_{j=1}^n$ be an i.i.d.\ sample from its distribution.
All sample definitions below are stated on the event of no ties in either
margin, which has probability one under the assumed continuous margins.
	
Write
\[
[n] := \{1,\dots,n\}.
\]
For a fixed $k\in[n]$, define the leave-one-out index set
\begin{align}
[n]_{-k} := [n]\setminus\{k\}.
\end{align}
Let
\begin{align}
\mathrm{A}_{n}(k) = \{X_{1j}: j\in [n]_{-k}\},
\qquad
\mathrm{B}_{n}(k) = \{X_{2j}: j\in [n]_{-k}\}.
 \end{align}
	
We consider the Cartesian product of $\mathrm{A}_{n}(k)$ and $\mathrm{B}_{n}(k)$,
\begin{align}
\mathrm{A}_{n}(k)\times \mathrm{B}_{n}(k)
= \bigl\{(X_{1j},X_{2m}) : (j,m)\in [n]_{-k}\times [n]_{-k}\bigr\}.
	\end{align}
	
The \emph{matched diagonal}, or paired set, within
$\mathrm{A}_{n}(k)\times \mathrm{B}_{n}(k)$ is
\begin{align}\label{equation:Deltak}
\Delta_{n}(\mathbf{X};k)
= \bigl\{(X_{1j},X_{2m}): (j,m)\in [n]_{-k}\times [n]_{-k},\ j=m\bigr\}
= \bigl\{(X_{1j},X_{2j}) : j\in [n]_{-k}\bigr\}.
 \end{align}
Since $\Delta_n(\mathbf X;k)$ is indexed by $[n]_{-k}$, its cardinality is
\[
|\Delta_n(\mathbf X;k)|=|[n]_{-k}|=n-1.
\]
	
The \emph{off-diagonal set} is the complement of $\Delta_{n}(\mathbf X;k)$ in $\mathrm{A}_{n}(k)\times \mathrm{B}_{n}(k)$, 
\begin{align} \label{equation:offDiagonalk}
\Delta_{n}^{c}(\mathbf{X};k)
= (\mathrm{A}_{n}(k)\times \mathrm{B}_{n}(k))\setminus \Delta_{n}(\mathbf{X};k)
= \bigl\{(X_{1j},X_{2m}) : (j,m)\in [n]_{-k}\times [n]_{-k},\ j\neq m\bigr\}.
\end{align}
Removing the $n-1$ matched pairs from the $(n-1)^2$ Cartesian-product pairs
gives $|\Delta_n^c(\mathbf X;k)|=m_n$, where
\begin{align}\label{eq_mn}
m_n=(n-1)(n-2).
\end{align}

We call the following sets the top-right and bottom-left concordant regions relative to the pivot
$(X_{1k},X_{2k})$, both for the matched set $\Delta_n(\mathbf X;k)$ and for
the off-diagonal set $\Delta_n^c(\mathbf X;k)$:
\begin{align} \label{equation:SetConcordant}
\begin{split}
\overset{\scriptscriptstyle >>}{\Delta \mkern-3mu}_{\!n}(\mathbf{X};k) = \{(u,v)\in \Delta_{n}(\mathbf{X};k) : u > X_{1k}\ \text{and}\ v > X_{2k}\}, \,\,
\overset{\scriptscriptstyle << }{\Delta\mkern-3mu}_{\!n}(\mathbf{X};k) = \{(u,v)\in \Delta_{n}(\mathbf{X};k) : u < X_{1k}\ \text{and}\ v < X_{2k}\},\\ 
\overset{\scriptscriptstyle >>}{\Delta^{c}\mkern-3mu}_{\!n}(\mathbf{X};k) = \{(u,v)\in \Delta_n^c(\mathbf{X};k) : u > X_{1k}\ \text{and}\ v > X_{2k}\}, \,\,
\overset{\scriptscriptstyle << }{\Delta^{c}\mkern-3mu}_{\!n}(\mathbf{X};k)= \{(u,v)\in \Delta_n^c(\mathbf{X};k) : u < X_{1k}\ \text{and}\ v < X_{2k}\}.
\end{split}
\end{align}

Similarly, define the top-left and bottom-right discordant regions relative
to the pivot:
\begin{align} \label{equation:SetDiscord} 
\begin{split}
\overset{\scriptscriptstyle <>}{\Delta\mkern-3mu}_{\!n}(\mathbf{X};k):= \{(u,v)\in \Delta_{n}(\mathbf{X};k) : u < X_{1k}\ \text{and}\ v > X_{2k}\}, \,\,
\overset{\scriptscriptstyle><}{\Delta\mkern-3mu}_{\!n}(\mathbf{X};k) = \{(u,v)\in \Delta_{n}(\mathbf{X};k) : u > X_{1k}\ \text{and}\ v < X_{2k}\},\\
\overset{\scriptscriptstyle<>}{\Delta^{c}\mkern-3mu}_{\!n}(\mathbf{X};k) = \{(u,v)\in \Delta_n^c(\mathbf{X};k) : u < X_{1k}\ \text{and}\ v > X_{2k}\}, \,\,
\overset{\scriptscriptstyle><}{\Delta^{c}\mkern-3mu}_{\!n}(\mathbf{X};k) = \{(u,v)\in \Delta_n^c(\mathbf{X};k) : u > X_{1k}\ \text{and}\ v < X_{2k}\}.
\end{split}
\end{align}

\smallskip
\noindent
\textbf{\textit{Remark.}} Since $X_1$ and $X_2$ are continuous, ties occur with probability zero; hence,
strict inequalities are used throughout.
\end{definition}

\begin{definition}[Local statistic]
\label{local-statistic}
Fix $k\in[n]$. Throughout this definition, bold lowercase symbols denote
points in $\mathbb R^2$. Write two distinct matched points as
\[
\mathbf p=(X_{1j},X_{2j}),\qquad
\mathbf q=(X_{1\ell},X_{2\ell}),
\qquad j,\ell\in[n]_{-k},\quad j\ne\ell.
\]
Write two distinct off-diagonal points as
\[
\mathbf p=(X_{1j},X_{2r}),\qquad
\mathbf q=(X_{1\ell},X_{2s}),
\]
where $j,r,\ell,s\in[n]_{-k}$, $j\ne r$, $\ell\ne s$, and
$\mathbf p\ne\mathbf q$.

Using the diagonal subsets introduced in
equations~\eqref{equation:SetConcordant} and
\eqref{equation:SetDiscord}, define the paired
opposite-quadrant proportion by
\begin{equation}\label{eq:PDelta-Q1}
\mathrm P_{\Delta}^{\mathbf X}(n\mid k)
:=\frac{1}{m_n}
\sum_{\substack{\mathbf p,\mathbf q\in\Delta_n(\mathbf X;k)\\\mathbf p\ne\mathbf q}}
\Bigl[
\boldone\{\mathbf p\in\overset{\scriptscriptstyle >>}{\Delta\mkern-3mu}_{\!n}(\mathbf X;k),\,
             \mathbf q\in\overset{\scriptscriptstyle <<}{\Delta\mkern-3mu}_{\!n}(\mathbf X;k)\}+
\boldone\{\mathbf p\in\overset{\scriptscriptstyle <>}{\Delta\mkern-3mu}_{\!n}(\mathbf X;k),\,
             \mathbf q\in\overset{\scriptscriptstyle ><}{\Delta\mkern-3mu}_{\!n}(\mathbf X;k)\}
\Bigr].
\end{equation}
For the off-diagonal representations above, define
\begin{equation}\label{eq:offdiagonal-weight}
w_k(\mathbf p,\mathbf q):=
\begin{cases}
\tfrac12,& |\{j,r,\ell,s\}|=4,\\
1,& |\{j,r,\ell,s\}|<4,
\end{cases},
\end{equation}
where $j$, $r$, $\ell$, and $s$ are the observation indices in the representations
of $\mathbf p$ and $\mathbf q$ above.
The weighted off-diagonal benchmark is
\begin{equation}\label{eq:PO-Q1}
\mathrm P_{\mathrm O}^{\mathbf X}(n\mid k)
:=\frac{1}{m_n(m_n-1)}
\sum_{\substack{\mathbf p,\mathbf q\in\Delta_n^c(\mathbf X;k)\\\mathbf p\ne\mathbf q}}
w_k(\mathbf p,\mathbf q)\Bigl[
\Ind{(\mathbf p,\mathbf q)\in
\overset{\scriptscriptstyle >>}{\Delta^{c}\mkern-3mu}_{\!n}(\mathbf X;k)
\times
\overset{\scriptscriptstyle <<}{\Delta^{c}\mkern-3mu}_{\!n}(\mathbf X;k)}
+
\Ind{(\mathbf p,\mathbf q)\in
\overset{\scriptscriptstyle <>}{\Delta^{c}\mkern-3mu}_{\!n}(\mathbf X;k)
\times
\overset{\scriptscriptstyle ><}{\Delta^{c}\mkern-3mu}_{\!n}(\mathbf X;k)}
\Bigr].
\end{equation}
For $n\geq3$, define the local diagonal--off-diagonal contrast by
\begin{equation}\label{eq:Snk-P}
\mathbb S_n^{\mathbf X}(k)
:=\mathrm P_{\Delta}^{\mathbf X}(n\mid k)
-\mathrm P_{\mathrm O}^{\mathbf X}(n\mid k).
\end{equation}
Unlike an ordinary off-diagonal proportion, \eqref{eq:PO-Q1} is a
weighted average: pairs involving four distinct observation indices
receive weight $1/2$, and the remaining pairs receive weight $1$.
\end{definition}

\begin{definition}[Global statistic]
\label{Global-statistic}
The global diagonal--off-diagonal contrast is
\begin{equation}\label{eq:Sn-global}
\mathbb S_n^{\mathbf X}
:=\frac1n\sum_{k=1}^n\mathbb S_n^{\mathbf X}(k)
=\frac1n\sum_{k=1}^n
\left\{\mathrm P_{\Delta}^{\mathbf X}(n\mid k)
-\mathrm P_{\mathrm O}^{\mathbf X}(n\mid k)\right\}.
\end{equation}
\end{definition}

\subsection{Exact computation and complexity}
\label{sec:computational-complexity}

There is no need to construct the off-diagonal Cartesian product explicitly to evaluate \eqref{eq:PO-Q1}. The weighted
identity in Proposition~\ref{prop:weighted-identity} reduces its numerator to
four marginal counts, and the remaining joint quadrant counts can be obtained
for all pivots in a single rank sweep.

\begin{proposition}[Computational complexity]
\label{prop:computational-complexity}
For a sample of size $n\geq3$ without marginal ties, the exact value of
$\mathbb S_n^{\mathbf X}$ can be computed in $O(n\log n)$ time and $O(n)$
memory in the standard comparison/word-RAM model. If the two marginal rank
vectors are already available, the same upper bounds apply. Consequently,
calibration based on $B$ independently evaluated permutations costs
$O(Bn\log n)$ time and $O(n)$ working memory when permutations are processed
sequentially and only the running exceedance count is retained.
\end{proposition}

\begin{proof}
Sort the observations by the first coordinate and let $p_k$ be the zero-based
rank of the second coordinate of the observation in position $k$ of this
ordering. Constructing the two marginal orderings costs $O(n\log n)$ time
and $O(n)$ memory. During a left-to-right sweep, let
\[
 L_k=\#\{i<k:p_i<p_k\}.
\]
A binary indexed tree~\cite{Fenwick1994} returns $L_k$ as a prefix sum and
then inserts $p_k$. Each operation takes $O(\log n)$ time, and the data
structure requires $O(n)$ storage. The four diagonal quadrant counts at pivot
$k$ are therefore
\[
 A_k=L_k,\qquad B_k=k-L_k,\qquad C_k=p_k-L_k,\qquad
 D_k=n-1-k-p_k+L_k.
\]
The two products $A_kD_k$ and $B_kC_k$ count the two possible
opposite-quadrant configurations, so the numerator of
$\mathrm P_{\Delta}^{\mathbf X}(n\mid k)$ is $A_kD_k+B_kC_k$. Moreover, the
four leave--one--out marginal counts are $k$, $n-1-k$, $p_k$, and
$n-1-p_k$; by Proposition~\ref{prop:weighted-identity}, their product is the
numerator of $\mathrm P_{\mathrm O}^{\mathbf X}(n\mid k)$. Consequently, with
$m_n=(n-1)(n-2)$, the set-based statistic is evaluated exactly as
\begin{equation}
\label{eq:fast-exact-statistic}
\mathbb S_n^{\mathbf X}
=\frac1n\sum_{k=0}^{n-1}\left\{
 \frac{A_kD_k+B_kC_k}{m_n}
 -\frac{k(n-1-k)p_k(n-1-p_k)}{m_n(m_n-1)}
\right\}.
\end{equation}
After the prefix query, each summand in
\eqref{eq:fast-exact-statistic} requires $O(1)$ arithmetic operations. A binary
indexed tree query or update visits $O(\log n)$ array entries; the
$n$ queries and $n$ updates cost $O(n\log n)$, while the remaining
sweep costs $O(n)$. Including the two marginal sorts gives
\[
 T(n)=O(n\log n)+n\{O(\log n)+O(\log n)+O(1)\}
     =O(n\log n).
\]
The rank arrays and the binary indexed tree contain $O(n)$ entries, which
proves the memory bound. Repeating the same exact calculation for $B$
permutations gives the final claim.
\end{proof}

\begin{example}[A six-point rank sweep]
\label{ex:complexity-rank-sweep}
Consider the rank permutation
\[
 (p_0,p_1,p_2,p_3,p_4,p_5)=(3,0,4,1,5,2),
\]
obtained after sorting six observations by their first coordinate. The rank
diagram and the complete sweep are shown below. At step $k$, the tree contains
only $p_0,\ldots,p_{k-1}$, and its prefix query returns the number $L_k$ of
stored ranks below $p_k$.

\begin{center}
\begin{tikzpicture}[x=0.90cm,y=0.90cm,baseline=(current bounding box.center)]
  \fill[blue!2,rounded corners=2pt] (-0.18,-0.18) rectangle (4.68,4.68);
  \draw[step=0.90cm,gray!30,thin] (0,0) grid (4.5,4.5);
  \draw[->,semithick] (0,0) -- (4.95,0) node[right] {$k$};
  \draw[->,semithick] (0,0) -- (0,4.95) node[above] {$p_k$};
  \foreach \x in {0,...,5} {
    \node[below=3pt,font=\small] at ({0.90*\x},0) {\x};
    \node[left=3pt,font=\small] at (0,{0.90*\x}) {\x};
  }
  \foreach \x/\y in {0/3,1/0,2/4,3/1,4/5,5/2}
    \fill[blue!75!black] ({0.90*\x},{0.90*\y}) circle (3.1pt);
  \draw[->,line width=1.15pt,red!72!black]
    (0,-0.82) -- (4.5,-0.82)
    node[midway,below=3pt,font=\small\sffamily,text=red!65!black]
    {left-to-right sweep};
\end{tikzpicture}
\end{center}

Here $m_n=20$ and $m_n(m_n-1)=380$. Write
$Q_{\Delta,k}=A_kD_k+B_kC_k$ and
$Q_{\mathrm O,k}=k(5-k)p_k(5-p_k)$. The last column is the exact local
contrast $d_k=Q_{\Delta,k}/20-Q_{\mathrm O,k}/380$.

\begin{center}
\small
\setlength{\tabcolsep}{4.5pt}
\begin{tabular}{c c l c c c c c}
\toprule
$k$ & $p_k$ & ranks already stored & $L_k$ &
$(A_k,B_k,C_k,D_k)$ & $Q_{\Delta,k}$ & $Q_{\mathrm O,k}$ & $d_k$ \\
\midrule
0 & 3 & $\varnothing$       & 0 & $(0,0,3,2)$ & 0 & 0  & $0$ \\
1 & 0 & $\{3\}$             & 0 & $(0,1,0,4)$ & 0 & 0  & $0$ \\
2 & 4 & $\{3,0\}$           & 2 & $(2,0,2,1)$ & 2 & 24 & $14/380$ \\
3 & 1 & $\{3,0,4\}$         & 1 & $(1,2,0,2)$ & 2 & 24 & $14/380$ \\
4 & 5 & $\{3,0,4,1\}$       & 4 & $(4,0,1,0)$ & 0 & 0  & $0$ \\
5 & 2 & $\{3,0,4,1,5\}$     & 2 & $(2,3,0,0)$ & 0 & 0  & $0$ \\
\bottomrule
\end{tabular}
\end{center}

Thus the set-based definition is recovered exactly:
\[
 \mathbb S_6^{\mathbf X}
 =\frac16\sum_{k=0}^{5}d_k
 =\frac16\left(\frac{28}{380}\right)
 =\frac7{570}.
\]
The example needs only six prefix queries and six updates; the off-diagonal Cartesian-product pairs are never enumerated. For general $n$, the same sweep
uses exactly $n$ queries and $n$ updates; because each touches only
$O(\log n)$ entries of the binary indexed tree, their combined cost is
$O(n\log n)$.
\end{example}

\subsection{Geometric interpretation}
\label{sec:geometric-interpretation}

\begin{figure}[H]
\centering
\makebox[\textwidth][c]{\resizebox{1.03\textwidth}{!}{%
\begin{tikzpicture}[
  font=\small,>=stealth,
  blue quadrant/.style={
    font=\footnotesize\sffamily,
    text=blue!72!black,
    fill=blue!5,
    draw=blue!28,
    line width=.45pt,
    rounded corners=2.5pt,
    inner xsep=5.5pt,
    inner ysep=3pt
  },
  orange quadrant/.style={
    font=\footnotesize\sffamily,
    text=orange!88!black,
    fill=orange!6,
    draw=orange!35,
    line width=.45pt,
    rounded corners=2.5pt,
    inner xsep=5.5pt,
    inner ysep=3pt
  }
]
  \fill[blue!6]   (0.4,0.4) rectangle (4.0,3.0);
  \fill[blue!6]   (4.0,3.0) rectangle (8.0,6.2);
  \fill[orange!7] (0.4,3.0) rectangle (4.0,6.2);
  \fill[orange!7] (4.0,0.4) rectangle (8.0,3.0);
  \draw[->] (0.4,0.4)--(8.25,0.4)
    node[below left,xshift=-1pt,yshift=-1pt] {$x_1$};
  \draw[->] (0.4,0.4)--(0.4,6.45) node[above] {$x_2$};
  \draw[gray!75,dashed] (4.0,0.4)--(4.0,6.2);
  \draw[gray!75,dashed] (0.4,3.0)--(8.0,3.0);
  \fill[red!80!black] (4.0,3.0) circle (3.2pt);
  \node[red!80!black,fill=white,draw=red!25,
        inner xsep=3.5pt,inner ysep=2pt,
        font=\scriptsize,align=center,rounded corners=1.5pt,anchor=north]
       at (4.00,2.52) {pivot\\[-1pt]$(X_{1k},X_{2k})$};

  \foreach \xx/\yy in {
    0.92/4.18,2.35/4.95,
    5.28/4.82,7.02/4.82,5.28/4.05,7.02/4.05,
    1.65/0.68,2.45/0.76,3.22/0.66,1.18/2.48,2.08/2.42,
    4.72/0.78,5.52/0.72,6.52/0.80,7.32/0.74,5.10/2.52,5.82/2.68}{
    \draw[gray!65,thick] (\xx,\yy) ++(-0.10,0)--++(0.10,0.10)
         --++(0.10,-0.10)--++(-0.10,-0.10)--cycle;
  }
  \foreach \ii/\xx/\yy in {1/1.20/4.85,2/0.95/0.60,3/5.25/5.70,4/7.10/2.05}{
    \fill[blue!75!black] (\xx,\yy) circle (3.5pt);
  }
  \node[blue!75!black,anchor=east] at (1.08,4.85) {$i_1$};
  \node[blue!75!black,anchor=south west] at (1.03,0.68) {$i_2$};
  \node[blue!75!black,anchor=south east] at (5.17,5.80) {$i_3$};
  \node[blue!75!black,anchor=south west] at (7.19,2.14) {$i_4$};
  \fill[blue!75!black] (3.30,5.15) circle (3.5pt);
  \node[blue!75!black,anchor=south] at (3.30,5.33) {$i_5$};

  \draw[blue!80!black,very thick,<->,shorten <=4.5pt,shorten >=4.5pt]
       (0.95,0.60) .. controls (0.63,1.15) and (0.63,1.82) .. (0.82,2.22)
       .. controls (1.18,3.10) and (3.55,5.18) .. (5.25,5.70);
  \draw[orange!90!black,very thick,<->,shorten <=4.5pt,shorten >=4.5pt]
       (1.20,4.85) .. controls (2.65,4.35) and (5.35,2.35) .. (7.10,2.05);
  \node[orange quadrant,anchor=north west]
        at (0.62,5.88) {top-left\; $(\mathord{<}\,\mathord{>})$};
  \node[blue quadrant,anchor=north east]
        at (7.78,5.88) {top-right\; $(>\!>)$};
  \node[blue quadrant,anchor=center,font=\scriptsize\sffamily,inner xsep=3pt]
        at (2.00,1.50) {bottom-left\; $(<\!<)$};
  \node[orange quadrant,anchor=center]
        at (6.00,1.50) {bottom-right\; $(\mathord{>}\,\mathord{<})$};

  \node[draw=gray!65,fill=white,rounded corners,align=left,
        minimum width=6.8cm,minimum height=3.05cm,text width=6.25cm,inner sep=7pt,
        anchor=north west] at (9.00,6.2) {
    \textcolor{blue!75!black}{$\bullet$}\; $j=m$: observed pairing
      $\Delta_n(\mathbf X;k)$\\[2pt]
    \textcolor{gray!70}{$\diamond$}\; $j\ne m$: recombination
      $\Delta_n^c(\mathbf X;k)$\\[5pt]
    $N=n-1$ retained observations\\
    $N^2$ Cartesian-product points\\
    $N$ matched; $N(N-1)$ recombined};
  \node[draw=red!65!black,fill=red!4,rounded corners,align=center,
        minimum width=6.8cm,minimum height=3.05cm,text width=6.25cm,inner sep=7pt,
        anchor=north west] at (9.00,3.25) {
    $\displaystyle \mathbb S_n^{\mathbf X}(k)
      =\mathrm P_{\Delta}^{\mathbf X}(n\mid k)
       -\mathrm P_{\mathrm O}^{\mathbf X}(n\mid k)$\\[5pt]
    observed opposite-quadrant frequency\\
    $-$ weighted recombination benchmark\\[5pt]
    $>0$: local excess \qquad $<0$: local deficit};
\end{tikzpicture}}}
\caption{Single-diagram geometric interpretation of the local statistic.
After removing pivot $k$, blue circles are the $N=n-1$ observed pairings
($j=m$), while the gray diamonds illustrate the $N(N-1)$ coordinate
recombinations ($j\ne m$) in the same Cartesian product.  Relative to the pivot, only pairs
joining opposite quadrants contribute.  Their normalized frequency among the
observed pairings is compared with the corresponding weighted recombination
frequency.}
\label{fig:geometric-statistic}
\end{figure}
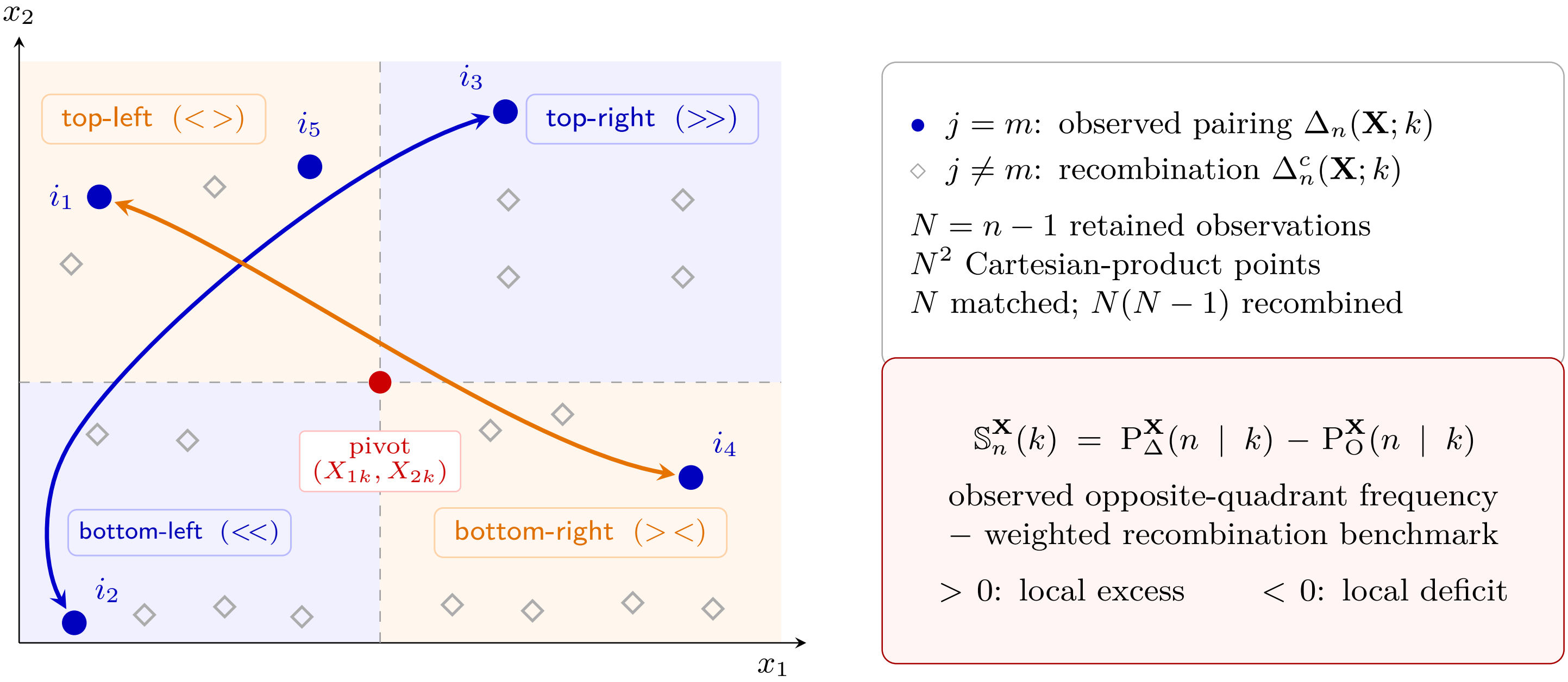

We use the term \emph{diagonal} for equality of observation indices, not for the Euclidean line $x_2=x_1$.  Each index pair $(j,m)\in [n]_{-k}^{2}$ determines the
Cartesian-product point $(X_{1j},X_{2m})$.  If $j=m$, this point preserves an
original bivariate observation and belongs to $\Delta_n(\mathbf X;k)$.  If
$j\ne m$, its two coordinates come from different observations and the point
belongs to $\Delta_n^c(\mathbf X;k)$.  Thus the diagonal--off-diagonal
distinction is combinatorial, even though the corresponding points are drawn
in the observation plane.  Figure~\ref{fig:geometric-statistic} displays both
classes in a single Cartesian-product diagram.

For a fixed pivot $(X_{1k},X_{2k})$, the vertical and horizontal lines through
the pivot partition the observation plane into four open quadrants.  A pair
contributes to the statistic precisely when its two points occupy opposite
quadrants: bottom-left and top-right, or top-left and bottom-right.  In
Figure~\ref{fig:geometric-statistic}, the two shaded bands identify these two
opposite-quadrant configurations.  The rule is applied separately to the
matched diagonal points and to the recombined off-diagonal points; no
alignment or equal spacing of the plotted points is required.

The curves in Figure~\ref{fig:geometric-statistic} simply join examples of points in opposite quadrants. They are visual guides only: they are not fitted relationships, and the points need not be collinear with the pivot.
The five retained indices are shown only to visualize the construction, which
applies to every $n\geq3$.

In summary, $\mathrm P_{\Delta}^{\mathbf X}(n\mid k)$ is the normalized
frequency with which two matched observations occupy opposite quadrants relative to
pivot $k$.  The term $\mathrm P_{\mathrm O}^{\mathbf X}(n\mid k)$ is the
corresponding weighted frequency among off-diagonal recombinations.  The
weights account for whether the two recombined points involve four distinct
observation indices or share one index.  Hence,
\[
\mathbb S_n^{\mathbf X}(k)
=\text{observed opposite-quadrant frequency}
-\text{weighted recombination frequency}
\]
is a local excess--deficit contrast.  A positive value means that the observed
pairing produces a larger opposite-quadrant frequency than the weighted
recombination benchmark, whereas a negative value means that it produces a
smaller frequency.  The global statistic $\mathbb S_n^{\mathbf X}$ averages
this contrast over all pivots.  Because the construction counts both types of
opposite-quadrant configuration, it is invariant under reflection of either
coordinate and therefore does not encode the direction of association.
Note also that, under independence, the finite-sample reference value of the raw statistic is $\mu_n$ and not zero, so inference has to be based on $\mathbb S_n^{\mathbf X}-\mu_n$ (or on its permutation
distribution), not on the uncentered sign of $\mathbb S_n^{\mathbf X}$.

\subsection{Range and null-centered interpretation}
\begin{proposition}[Deterministic finite-sample bounds]
\label{prop:finite-sample-bounds}
Let $n\geq3$, assume that there are no ties in either margin, and put
$N=n-1$ and $m_n=N(N-1)$. Define
\[
\beta_{\Delta}(n)
=\frac{\lfloor N^2/4\rfloor}{N(N-1)},
\qquad
\beta_{\mathrm O}(n)
=\frac{\lfloor N^2/4\rfloor^2}{m_n(m_n-1)},
\]
where $\lfloor x\rfloor$ is the greatest integer not exceeding $x$.
Then, for every pivot $k\in[n]$,
\[
0\leq\mathrm P_{\Delta}^{\mathbf X}(n\mid k)
\leq\beta_{\Delta}(n),
\qquad
0\leq\mathrm P_{\mathrm O}^{\mathbf X}(n\mid k)
\leq\beta_{\mathrm O}(n).
\]
Consequently,
\[
-\beta_{\mathrm O}(n)
\leq\mathbb S_n^{\mathbf X}(k)\leq\beta_{\Delta}(n),
\qquad
-\beta_{\mathrm O}(n)
\leq\mathbb S_n^{\mathbf X}\leq\beta_{\Delta}(n).
\]
\end{proposition}

\begin{proof}
Fix $k\in[n]$. Let $a,b,c,d$ be the numbers of matched observations in
the bottom-left, top-left, bottom-right, and top-right quadrants,
respectively, relative to the pivot. Then $a+b+c+d=N$, and the numerator
of $\mathrm P_{\Delta}^{\mathbf X}(n\mid k)$ is $ad+bc$. If
$L=a+b$ and $U=c+d$, then
\[
ad+bc\leq(a+b)(c+d)=LU.
\]
Because $L+U=N$, the elementary integer inequality
$LU\leq\lfloor N^2/4\rfloor$ gives
\[
0\leq\mathrm P_{\Delta}^{\mathbf X}(n\mid k)
=\frac{ad+bc}{N(N-1)}
\leq\beta_{\Delta}(n).
\]

For the off-diagonal term, let $A$ and $B$ denote the numbers of
nonpivot observations below the pivot in the first and second margins,
respectively. The exact weighted identity established in
Appendix~\ref{app:h0-identity} shows that the numerator of
$\mathrm P_{\mathrm O}^{\mathbf X}(n\mid k)$ is
\[
A(N-A)B(N-B).
\]
For every integer $r\in\{0,\ldots,N\}$,
$r(N-r)\leq\lfloor N^2/4\rfloor$. Applying this inequality to $A$ and
$B$, and using the normalization $m_n(m_n-1)$, yields
\[
0\leq\mathrm P_{\mathrm O}^{\mathbf X}(n\mid k)
\leq
\frac{\lfloor N^2/4\rfloor^2}{m_n(m_n-1)}
=\beta_{\mathrm O}(n).
\]
Subtracting the two nonnegative terms gives the local bounds. Averaging
them over $k$ gives the corresponding bounds for
$\mathbb S_n^{\mathbf X}$.
\end{proof}

The quantities $\beta_{\Delta}(n)$ and $\beta_{\mathrm O}(n)$ are
finite-sample constants determined solely by $n$; they are not
parameters of the underlying distribution.

As noted above, under independence the appropriate reference value is the finite-sample null mean $\mu_n$ derived below, not zero, and inference is based on
$\mathbb S_n^{\mathbf X}-\mu_n$ or its permutation distribution, rather than
on the raw sign of $\mathbb S_n^{\mathbf X}$.

\subsection{Population functional and relations to classical rank measures}
\label{sec:classical-relations}

Let $C$ be the copula of $(X_1,X_2)$ and put
$\delta_C(u,v)=C(u,v)-uv$ and $w(u,v)=u(1-u)v(1-v)$. We use the
unscaled population functionals
\begin{equation}\label{eq:classical-population-functionals}
D_{\mathrm H}(C)
:=\int_{[0,1]^2}\delta_C(u,v)^2\,dC(u,v),
\qquad
R_{\mathrm{BKR}}(C)
:=\int_{[0,1]^2}\delta_C(u,v)^2\,du\,dv.
\end{equation}
These are the criteria introduced by Hoeffding \cite{Hoeffding1948} and by
Blum, Kiefer, and Rosenblatt \cite{BlumKieferRosenblatt1961}, respectively.

\begin{proposition}[Relations with classical rank functionals]
\label{prop:classical-relation}
Let $(X_{1i},X_{2i})$, $i\geq1$, be an i.i.d.\ sequence with continuous
marginal distribution functions and copula $C$. For $n\geq3$, let
$\mu_n=(m_n-2)/\{36(m_n-1)\}$, where $m_n=(n-1)(n-2)$.
Write $\mathcal S(C)$ for the population functional defined in
\eqref{eq:population-global-contrast} below and
$\mathcal S_0(C)=\mathcal S(C)-1/36$ for its centered version.

\emph{(i) Relation with Hoeffding's functional.} The proposed statistic
satisfies
\begin{equation}\label{eq:relation-hoeffding}
\boxed{
\widetilde{\mathbb S}_n^{\mathbf X}
:=\mathbb S_n^{\mathbf X}-\mu_n
\xrightarrow{\,p\,}
2D_{\mathrm H}(C)
+\int_{[0,1]^2}\!\bigl\{(1-2u)(1-2v)\delta_C(u,v)+w(u,v)\bigr\}
\,dC(u,v)-\frac1{36}.}
\end{equation}
Thus $2D_{\mathrm H}(C)$ is one component of the population limit of the
proposed measure, not the whole limit.

\emph{(ii) The proposed measure is not a rescaling of Hoeffding or BKR.}
If the common sampling distribution has copula
\[
C_a(u,v)=(1-a)uv+a\min(u,v),\qquad 0\leq a\leq1,
\]
then the proposed centered statistic and the two classical functionals
satisfy
\[
\widetilde{\mathbb S}_n^{\mathbf X}
\xrightarrow{\,p\,}
\mathcal S_0(C_a)=\frac{2a+9a^2+8a^3}{180},\qquad
D_{\mathrm H}(C_a)=\frac{a^2(1+2a)}{90},\qquad
R_{\mathrm{BKR}}(C_a)=\frac{a^2}{90}.
\]
For $a\in(0,1]$, the ratios
$\mathcal S_0(C_a)/D_{\mathrm H}(C_a)$ and
$\mathcal S_0(C_a)/R_{\mathrm{BKR}}(C_a)$ depend on $a$; hence there is no
constant $c$ for which the probability limit of
$\widetilde{\mathbb S}_n^{\mathbf X}$ equals $cD_{\mathrm H}(C)$ or
$cR_{\mathrm{BKR}}(C)$ for every copula $C$.

\emph{(iii) Relation with Pearson under bivariate normality.} Pearson's
correlation is not determined by the copula when the margins are allowed to
vary, whereas $\widetilde{\mathbb S}_n^{\mathbf X}$ is a rank statistic and
is therefore copula-invariant. Consequently, the following relation is
asserted only under the restricted model
$\mathbf X\sim N_2(\boldsymbol\mu,\boldsymbol\Sigma)$, where
$\boldsymbol\Sigma$ is positive definite. Let
$\rho_P$ be the Pearson correlation and let $C_{\rho_P}$ be the Gaussian
copula. Define
\begin{equation}\label{eq:gaussian-link-function}
G(\rho)
:=2D_{\mathrm H}(C_\rho)
+\int_{[0,1]^2}\!\bigl\{(1-2u)(1-2v)\delta_{C_\rho}(u,v)+w(u,v)\bigr\}
\,dC_\rho(u,v)-\frac1{36}.
\end{equation}
Then $G(-\rho)=G(\rho)$ and
\begin{equation}\label{eq:gaussian-classical-relation}
\boxed{
\widetilde{\mathbb S}_n^{\mathbf X}\xrightarrow{\,p\,}G(\rho_P)
=G\!\left(\sin\frac{\pi\tau}{2}\right)
=G\!\left(2\sin\frac{\pi\rho_S}{6}\right),}
\end{equation}
where $\tau$ and $\rho_S$ are the population Kendall and Spearman
coefficients. The Gaussian identities
$\tau=(2/\pi)\arcsin(\rho_P)$ and
$\rho_S=(6/\pi)\arcsin(\rho_P/2)$ are given in
\cite{Kruskal1958}.

\emph{(iv) Closed-form relations in the FGM family.} For the
Farlie--Gumbel--Morgenstern copula
\[
C_\theta(u,v)=uv\{1+\theta(1-u)(1-v)\},
\qquad -1\leq\theta\leq1,
\]
introduced in \cite{Farlie1960,Gumbel1960}, the probability limit of the
proposed measure satisfies the exact identities
\begin{equation}\label{eq:fgm-classical-relations}
\boxed{
\widetilde{\mathbb S}_n^{\mathbf X}\xrightarrow{\,p\,}
\mathcal S_0(C_\theta)
=3D_{\mathrm H}(C_\theta)
=3R_{\mathrm{BKR}}(C_\theta)
=\frac{27}{400}\tau^2
=\frac{3}{100}\rho_S^2.}
\end{equation}
If the two margins are uniform, then Pearson's population correlation
equals Spearman's coefficient, and the last member of
\eqref{eq:fgm-classical-relations} is also $3\rho_P^2/100$. For general
FGM margins, this Pearson identity need not hold because Pearson's
correlation depends on the marginal distributions.
\end{proposition}

\begin{proof}
The exact weighted identity in Appendix~\ref{app:h0-identity} and direct
expansion give the local population limit
\begin{equation}\label{eq:population-local-contrast}
s_C(u,v)=(1-2u)(1-2v)\delta_C(u,v)+2\delta_C(u,v)^2+w(u,v).
\end{equation}
Define
\begin{equation}\label{eq:population-global-contrast}
\mathcal S(C)=\int_{[0,1]^2}s_C(u,v)\,dC(u,v).
\end{equation}
To make the passage from the empirical statistic to this population target
explicit, uniform consistency gives
$\|\widehat C_n-C\|_\infty\xrightarrow{p}0$ and hence uniform convergence of
the integrand in \eqref{eq:copula-plugin-statistic} to $s_C$. Moreover,
$\widehat C_n\Rightarrow C$ in probability, and $s_C$ is continuous because
every copula is continuous. Adding and subtracting
$\int s_C\,d\widehat C_n$ therefore shows that
$\mathcal T_n\xrightarrow{p}\int s_C\,dC=\mathcal S(C)$.
Lemma~\ref{lem:copula-equivalence} then yields
$\mathbb S_n^{\mathbf X}\xrightarrow{p}\mathcal S(C)$, and
$\mu_n\to1/36$ proves \eqref{eq:relation-hoeffding}.
Substituting the mixture measure
$dC_a=(1-a)\,du\,dv+a\,dM$, where $M$ is uniform on the main diagonal,
gives the three displayed polynomials. For the Gaussian statement,
\eqref{eq:relation-hoeffding} applied to the
fixed copula $C_{\rho_P}$ first gives
\[
\widetilde{\mathbb S}_n^{\mathbf X}\xrightarrow{p}G(\rho_P).
\]
If $\mathbf X^{(1)}=(X_1,-X_2)$, then $\mathbf X^{(1)}$ is again bivariate
normal and has Pearson correlation $-\rho_P$. The reflection identity
from Proposition~\ref{prop:strict-monotone} gives
$\widetilde{\mathbb S}_n^{\mathbf X^{(1)}}
=\widetilde{\mathbb S}_n^{\mathbf X}$ for every $n$. Taking probability
limits on both sides yields $G(-\rho_P)=G(\rho_P)$. Finally, the Gaussian
identities
\[
\rho_P=\sin(\pi\tau/2)
\qquad\text{and}\qquad
\rho_P=2\sin(\pi\rho_S/6)
\]
give \eqref{eq:gaussian-classical-relation} by direct substitution. For the FGM copula,
$\delta_{C_\theta}(u,v)=\theta w(u,v)$ and
$dC_\theta(u,v)=\{1+\theta(1-2u)(1-2v)\}\,du\,dv$. Direct substitution,
using
\[
\int_0^1 u(1-u)\,du=\frac16,\qquad
\int_0^1 u^2(1-u)^2\,du=\frac1{30},\qquad
\int_0^1(1-2u)^2u(1-u)\,du=\frac1{30},
\]
and the vanishing of the odd terms gives
\[
\mathcal S_0(C_\theta)=\frac{\theta^2}{300},\qquad
D_{\mathrm H}(C_\theta)=R_{\mathrm{BKR}}(C_\theta)
=\frac{\theta^2}{900}.
\]
Finally, the established FGM formulas
$\tau=2\theta/9$ and $\rho_S=\theta/3$
\cite{Farlie1960,Gumbel1960} yield
\eqref{eq:fgm-classical-relations}.
\end{proof}

\subsection{Perfect dependence, invariance, and null centering}
\label{sec:invariance-null-centering}

\begin{proposition}[Limit under perfect positive and negative dependence]
\label{Prop_21}
Let $(X_{1i},X_{2i})$, $i\geq1$, be an i.i.d.\ sequence with continuous
margins and copula $C$. Let
\[
M(u,v)=\min(u,v),
\qquad
W(u,v)=\max(u+v-1,0)
\]
be the comonotone and countermonotone Fr\'echet--Hoeffding bounds,
respectively \cite{nelsen1999}. If $C\in\{M,W\}$, then
\begin{equation}\label{eq:perfect-dependence-limit}
\boxed{
\widetilde{\mathbb S}_n^{\mathbf X}
\xrightarrow{\,p\,}
\mathcal S_0(M)=\mathcal S_0(W)=\frac{19}{180}.}
\end{equation}
Thus the centered statistic has the same probability limit under perfect
positive and perfect negative dependence.
\end{proposition}
\begin{proof}
Put $q(u)=u(1-u)$. Under $M$, the copula measure is concentrated on
$v=u$ and $\delta_M(u,u)=q(u)$. Therefore, from
\eqref{eq:population-local-contrast},
\[
\mathcal S(M)=\int_0^1
\left\{(1-2u)^2q(u)+3q(u)^2\right\}\,du.
\]
Under $W$, the copula measure is concentrated on $v=1-u$. On this line,
\[
\delta_W(u,1-u)=-q(u),
\qquad
1-2v=-(1-2u),
\qquad
w(u,1-u)=q(u)^2.
\]
Consequently,
\[
(1-2u)(1-2v)\delta_W(u,v)=(1-2u)^2q(u),
\]
and the quadratic term is again $2q(u)^2$. Hence $\mathcal S(W)$ is given
by the same integral as $\mathcal S(M)$. Since
\[
\int_0^1(1-2u)^2q(u)\,du=\frac1{30},
\qquad
\int_0^1q(u)^2\,du=\frac1{30},
\]
we obtain
\[
\mathcal S(M)=\mathcal S(W)
=\frac1{30}+3\left(\frac1{30}\right)=\frac{2}{15}.
\]
By definition, $\mathcal S_0(C)=\mathcal S(C)-1/36$; therefore
\[
\mathcal S_0(M)=\mathcal S_0(W)
=\frac{2}{15}-\frac1{36}=\frac{19}{180}.
\]
Finally, the convergence result in \eqref{eq:relation-hoeffding} yields
\eqref{eq:perfect-dependence-limit}.
\end{proof}

\begin{proposition}[Marginal monotone invariance]
\label{prop:strict-monotone}
Let
\[
\mathbf{X}_i=(X_{1i},X_{2i}),\qquad i=1,\dots,n,
\]
be any sample of size $n\geq3$ with no ties in either margin. Let
$\phi_1,\phi_2:\mathbb R\to\mathbb R$ be strictly monotone, each either
increasing or decreasing, and define
\[
\mathbf{Y}_i=(Y_{1i},Y_{2i})
=\big(\phi_1(X_{1i}),\phi_2(X_{2i})\big),\qquad i=1,\dots,n.
\]
For every $k\in[n]$,
\[
\mathrm{P}_{\Delta}^{\mathbf{Y}}(n\mid k)
=\mathrm{P}_{\Delta}^{\mathbf{X}}(n\mid k),
\qquad
\mathrm{P}_{\mathrm{O}}^{\mathbf{Y}}(n\mid k)
=\mathrm{P}_{\mathrm{O}}^{\mathbf{X}}(n\mid k).
\]
Consequently,
\[
\mathbb{S}_n^{\mathbf{Y}}(k)=\mathbb{S}_n^{\mathbf{X}}(k)
\quad\text{for every }k\in[n],
\qquad
\mathbb{S}_n^{\mathbf{Y}}=\mathbb{S}_n^{\mathbf{X}}.
\]
\end{proposition}

\begin{proof}
A strictly increasing transformation preserves every marginal order,
whereas a strictly decreasing transformation reverses it. Thus each
$\phi_r$ merely permutes the four quadrant labels relative to every
pivot. Reversing one coordinate interchanges the two opposite-quadrant
products in each numerator; reversing both coordinates interchanges
the factors within those products. In either case their sum is
unchanged. Moreover, $w_k(\mathbf p,\mathbf q)$ depends only on equality
relations among the four observation indices, so it is unaffected by
the marginal transformations. The denominators depend only on $n$.
Therefore both empirical probabilities, every local contrast, and the
global statistic remain unchanged.
\end{proof}

\begin{remark}
Proposition~\ref{prop:strict-monotone} shows that the statistic is
rank-based: it depends only on the two marginal orderings, not on the
observed numerical values. Under continuous margins, its distribution
therefore depends on the joint law only through the copula. Invariance
under decreasing transformations also makes the statistic reflection
invariant and hence insensitive to the direction of monotone
association. Affine changes of location and nonzero scale are immediate
special cases.
\end{remark}

\begin{corollary}[Rank representation]\label{cor:ranks}
For a sample with no marginal ties and $n\geq3$, let
$\mathrm R_{ri}=\operatorname{rank}(X_{ri})$, $r=1,2$, and write
$\mathbf R_1=(\mathrm R_{11},\ldots,\mathrm R_{1n})$ and
$\mathbf R_2=(\mathrm R_{21},\ldots,\mathrm R_{2n})$. Then there exists
a function
$\mathfrak{G}_{n}:\mathcal{S}_n\times\mathcal{S}_n
\longrightarrow[-\beta_{\mathrm O}(n),\beta_{\Delta}(n)]$ such that
\[
\mathbb{S}_n^{\mathbf X}=\mathfrak{G}_{n}(\mathbf R_1,\mathbf R_2),
\]
where $\mathcal{S}_n$ is the permutation group on $[n]$.
\end{corollary}

\begin{proof}
Every comparison in Definition~\ref{local-statistic} is determined by
the two rank vectors. The stated codomain follows from the uniform
bounds established in the preceding subsection.
\end{proof}

\begin{proposition}[Finite-sample null mean] \label{Prop_22}
Let \(X_{1}\) and \(X_{2}\) be independent random variables with
continuous marginal distribution functions. Let
\(\{(X_{1j},X_{2j})\}_{j=1}^{n}\) be an i.i.d.\ sample from their
product distribution, where $n\geq3$, and fix
\(k\in\{1,\ldots,n\}\). Then

\begin{align}
\mathbb{E}_0\!\left[\mathbb S_n^{\mathbf X}(k)\right]
=\mu_n
:=\frac{m_n-2}{36(m_n-1)},
\qquad m_n=(n-1)(n-2).
\end{align}
Moreover,
\[
\mathbb E_0\!\left[\mathbb S_n^{\mathbf X}\right]=\mu_n.
\]
In particular, $\mu_n=1/36+O(n^{-2})$.

\end{proposition}
\begin{proof}
The detailed permutation count is given in Appendix~\ref{app:null-mean}.
\end{proof}

\section{Asymptotic null distribution}\label{sec:asymptotic-null}
Let $R_{ri}$ denote the rank of $X_{ri}$ in margin $r$ and define
\[
\widehat C_n(u,v)=\frac1n\sum_{i=1}^n
\boldone\{R_{1i}/n\leq u,\ R_{2i}/n\leq v\},
\qquad \widehat\delta_n(u,v)=\widehat C_n(u,v)-uv.
\]
Put $a(u,v)=(1-2u)(1-2v)$ and
$w(u,v)=u(1-u)v(1-v)$, and define
\begin{equation}\label{eq:copula-plugin-statistic}
\mathcal T_n
:=\int_{[0,1]^2}
\left\{a(u,v)\widehat\delta_n(u,v)
+2\widehat\delta_n(u,v)^2+w(u,v)\right\}
\,d\widehat C_n(u,v).
\end{equation}

\begin{lemma}[First-order empirical-copula representation]
\label{lem:copula-equivalence}
There exists a universal constant $C<\infty$ such that, for every
$n\geq3$ and every sample without marginal ties,
\[
\left|\mathbb S_n^{\mathbf X}-\mathcal T_n\right|
\leq\frac{C}{n}.
\]
Equivalently,
\[
\sup_{(\mathbf R_1,\mathbf R_2)\in\mathcal S_n^2}
\left|\mathbb S_n^{\mathbf X}-\mathcal T_n\right|
=O(n^{-1}),
\]
where $\mathcal S_n$ is the permutation group on $[n]$.
\end{lemma}

\begin{proof}
Fix a pivot $k$ and write
$u_k=R_{1k}/n$, $v_k=R_{2k}/n$,
$c_k=\widehat C_n(u_k,v_k)$, and $d_k=c_k-u_kv_k$.
The four diagonal quadrant counts are exactly
\[
nc_k-1,\quad n(1-u_k-v_k+c_k),\quad
n(u_k-c_k),\quad n(v_k-c_k),
\]
where the first count corresponds to the bottom-left quadrant; the
subtraction of one removes the pivot itself. Consequently,
\[
\mathrm P_{\Delta}^{\mathbf X}(n\mid k)
=\frac{n^2F_k-n(1-u_k-v_k+c_k)}{(n-1)(n-2)},
\]
where
\begin{align*}
F_k
&=c_k(1-u_k-v_k+c_k)+(u_k-c_k)(v_k-c_k)\\
&=a(u_k,v_k)d_k+2d_k^2+2w(u_k,v_k).
\end{align*}
The four normalized quadrant counts are nonnegative and sum to one;
hence $0\leq F_k\leq1/4$, while
$0\leq1-u_k-v_k+c_k\leq1$. Since
$(n-1)(n-2)=n^2-3n+2$, the exact difference is
\[
\mathrm P_{\Delta}^{\mathbf X}(n\mid k)-F_k
=\frac{(3n-2)F_k-n(1-u_k-v_k+c_k)}{(n-1)(n-2)},
\]
which is $O(n^{-1})$ uniformly in $k$ and in the rank configuration.
Thus
\[
\mathrm P_{\Delta}^{\mathbf X}(n\mid k)
=F_k+O(n^{-1})
\]
uniformly in $k$ and in the rank configuration.

For the off-diagonal term, put $A_k=R_{1k}-1=nu_k-1$ and
$B_k=R_{2k}-1=nv_k-1$. These are the numbers of nonpivot observations
below the pivot in the two margins. The exact weighted identity in
Appendix~\ref{app:h0-identity} gives
\[
\mathrm P_{\mathrm O}^{\mathbf X}(n\mid k)
=\frac{A_k(N-A_k)B_k(N-B_k)}{m_n(m_n-1)},
\qquad N=n-1.
\]
Because
$A_k=nu_k-1$, $N-A_k=n(1-u_k)$, and analogously for $B_k$,
the numerator divided by $n^4$ is
\[
\{u_k(1-u_k)-n^{-1}(1-u_k)\}
\{v_k(1-v_k)-n^{-1}(1-v_k)\}.
\]
The denominator satisfies
$m_n(m_n-1)/n^4=1+O(n^{-1})$, with a deterministic remainder.
Since $u_k,v_k\in[0,1]$, direct expansion therefore yields
\[
\mathrm P_{\mathrm O}^{\mathbf X}(n\mid k)
=w(u_k,v_k)+O(n^{-1})
\]
uniformly. Subtracting the two representations yields
\[
\mathbb S_n^{\mathbf X}(k)
=a(u_k,v_k)d_k+2d_k^2+w(u_k,v_k)+O(n^{-1}).
\]
Finally, $\widehat C_n$ assigns mass $1/n$ to each rank point
$(u_k,v_k)$. Therefore the average of the three displayed leading
terms is exactly $\mathcal T_n$. Averaging the uniform remainder over
$k$ proves the asserted bound for all sufficiently large $n$; enlarging
the universal constant to cover the finitely many remaining values
$n\geq3$ completes the proof.
\end{proof}

\begin{corollary}[First-order remainder under independence]
\label{cor:remainder-constant}
Suppose that the observations are i.i.d., their marginal distributions
are continuous, and $H_0:X_1\perp X_2$ holds. Then
\[
n\bigl(\mathbb S_n^{\mathbf X}-\mathcal T_n\bigr)
\xrightarrow{\,p\,}-\frac1{12},
\qquad
n\left|\mathbb S_n^{\mathbf X}-\mathcal T_n\right|
\xrightarrow{\,p\,}\frac1{12}.
\]
\end{corollary}

\begin{proof}
Retain the notation in the proof of
Lemma~\ref{lem:copula-equivalence}. Its exact diagonal identity gives,
uniformly in $k$,
\[
n\{\mathrm P_{\Delta}^{\mathbf X}(n\mid k)-F_k\}
=3F_k-Q_k+O(n^{-1}),
\qquad Q_k=1-u_k-v_k+c_k.
\]
Under $H_0$, $\|\widehat C_n-\Pi\|_\infty=o_{\mathbb P}(1)$; hence
$F_k=2w(u_k,v_k)+o_{\mathbb P}(1)$ and
$Q_k=(1-u_k)(1-v_k)+o_{\mathbb P}(1)$ uniformly in $k$.
Likewise, expansion of the exact off-diagonal identity yields
\[
n\{\mathrm P_{\mathrm O}^{\mathbf X}(n\mid k)-w(u_k,v_k)\}
=6w(u_k,v_k)
-(1-u_k)(1-v_k)(u_k+v_k)+o_{\mathbb P}(1)
\]
uniformly in $k$. Subtracting gives
\[
n\{\mathbb S_n^{\mathbf X}(k)-t_{n,k}\}
=h(u_k,v_k)+o_{\mathbb P}(1),
\quad
h(u,v)=(1-u)(1-v)(u+v-1),
\]
where $n^{-1}\sum_k t_{n,k}=\mathcal T_n$. Since $h$ is continuous
and the empirical copula measure converges weakly in probability to
the probability measure induced by $\Pi$,
\begin{align*}
n(\mathbb S_n^{\mathbf X}-\mathcal T_n)
&\xrightarrow{p}\int_{[0,1]^2}h(u,v)\,du\,dv\\
&=2\left\{\int_0^1u(1-u)\,du\right\}
  \left\{\int_0^1(1-v)\,dv\right\}
-\left\{\int_0^1(1-u)\,du\right\}^2
=-\frac1{12}.
\end{align*}
The second assertion follows from the continuous mapping theorem.
\end{proof}

\begin{theorem}[Asymptotic distribution under independence]
\label{thm:asymptotic-null}
Let $(X_{1i},X_{2i})$, $i\geq1$, be an i.i.d.\ sequence with continuous
marginal distribution functions, and suppose that
$H_0:X_1\perp X_2$ holds. With
\[
m_n=(n-1)(n-2),\qquad
\mu_n=\frac{m_n-2}{36(m_n-1)},
\]
as $n\to\infty$,
\begin{equation}\label{eq:asymptotic-null}
\sqrt n\left(\mathbb S_n^{\mathbf X}-\mu_n\right)
\rightsquigarrow N\!\left(0,\frac1{8100}\right),
\qquad
90\sqrt n\left(\mathbb S_n^{\mathbf X}-\mu_n\right)
\rightsquigarrow N(0,1).
\end{equation}
\end{theorem}

\begin{proof}
The argument has three steps: transfer the rank statistic to the
empirical-copula functional $\Phi$, differentiate $\Phi$ at the independence
copula, and apply the central limit theorem to the resulting influence
function.
Under $H_0$, the copula is $\Pi(u,v)=uv$ and
$\sqrt n(\widehat C_n-\Pi)\rightsquigarrow\mathbb G_\Pi$ in
$\ell^\infty([0,1]^2)$
\cite{FermanianRadulovicWegkamp2004,Segers2012}. The regularity conditions
for this empirical-copula limit hold here because the independence copula
$\Pi$ has continuous first-order partial derivatives. Its pointwise influence
functions are
\[
g_{u,v}(U,V)
=\{\boldone(U\leq u)-u\}\{\boldone(V\leq v)-v\},
\qquad U,V\stackrel{\mathrm{i.i.d.}}{\sim}\operatorname{Unif}(0,1).
\]
More precisely, under independence the empirical-copula expansion is
\begin{equation}\label{eq:empirical-copula-linearization}
\sqrt n\{\widehat C_n(u,v)-uv\}
=\frac1{\sqrt n}\sum_{i=1}^n g_{u,v}(U_i,V_i)
+o_{\mathbb P}(1),
\end{equation}
in $\ell^\infty([0,1]^2)$. The empirical copula in this article uses the
standard rank grid $R_{ri}/n$. Its marginal boundary discrepancy from the
identity map is at most $1/n$; equivalently, replacing it by a checkerboard
copula or using another standard pseudo-observation convention changes it
uniformly by $O(n^{-1})$. Consequently, this discrepancy is
$o(n^{-1/2})$, and the limiting process in
\eqref{eq:empirical-copula-linearization} belongs to the continuous copula
tangent space: its sample paths vanish on all four edges.
For any bivariate distribution function $C$ on $[0,1]^2$ for which
the following integrals are defined, put
\[
\Phi(C)=\int_{[0,1]^2}
\{a(u,v)(C(u,v)-uv)+2(C(u,v)-uv)^2+w(u,v)\}\,dC(u,v).
\]
By construction, $\mathcal T_n=\Phi(\widehat C_n)$, and
$\Phi(\Pi)=\int w\,d\Pi=1/36$. We now verify the derivative directly. Let $t\downarrow0$ and let
$C_t=\Pi+t h_t$ be a path of copulas such that
$\|h_t-h\|_\infty\to0$, where $h$ is continuous. Copula margins imply
that $h$ vanishes on the boundary of $[0,1]^2$. Direct substitution
gives
\begin{align*}
\frac{\Phi(C_t)-\Phi(\Pi)}{t}
={}&\int_{[0,1]^2}a h_t\,dC_t
+2t\int_{[0,1]^2}h_t^2\,dC_t
+\int_{[0,1]^2}w\,dh_t.
\end{align*}
The middle term tends to zero because $\|h_t\|_\infty$ is bounded.
For the first term, uniform convergence of $h_t$ and weak convergence
$C_t\Rightarrow\Pi$ give
\[
\int a h_t\,dC_t\longrightarrow\int a h\,d\Pi
=\int a h\,du\,dv.
\]
For the last term, two-dimensional integration by parts has no boundary
contribution because both $w(u,v)=u(1-u)v(1-v)$ and the copula tangent
$h$ vanish on the boundary. Since
$\partial^2w/(\partial u\,\partial v)=a$, it gives
\[
\int_{[0,1]^2}w\,dh_t
=\int_{[0,1]^2}a(u,v)h_t(u,v)\,du\,dv
\longrightarrow\int_{[0,1]^2}a h\,du\,dv.
\]
Therefore $\Phi$ is Hadamard differentiable at $\Pi$, tangentially to
the continuous copula tangent space, with derivative
\begin{equation}\label{eq:Phi-derivative}
\dot\Phi_\Pi(h)=2\int_{[0,1]^2}a(u,v)h(u,v)\,du\,dv.
\end{equation}
The rank-grid boundary discrepancy noted above is of smaller order than
$n^{-1/2}$, so the extended functional delta method applies to
$\widehat C_n$ with precisely this tangent derivative.

Substitution of $g_{u,v}(U,V)$ in
\eqref{eq:Phi-derivative} and Fubini's theorem give the influence
function $2q(U)q(V)$, where
\[
q(t)=\int_0^1(1-2u)\{\boldone(t\leq u)-u\}\,du
=t^2-t+\frac16.
\]
Indeed,
\[
2\int_{[0,1]^2}a(u,v)g_{u,v}(U,V)\,du\,dv
=2q(U)q(V)=\xi(U,V).
\]
Since $\mathbb E q(U)=0$ and $\mathbb E q(U)^2=1/180$,
\[
\operatorname{Var}\{\xi(U,V)\}
=4\left(\frac1{180}\right)^2=\frac1{8100}.
\]
The empirical-copula expansion under independence and the functional
delta method \cite{vdWWellner1996} therefore give
\[
\sqrt n\{\mathcal T_n-\Phi(\Pi)\}
=\frac1{\sqrt n}\sum_{i=1}^n2q(U_i)q(V_i)+o_{\mathbb P}(1).
\]
Moreover, Lemma~\ref{lem:copula-equivalence} implies
$\sqrt n(\mathbb S_n^{\mathbf X}-\mathcal T_n)=O(n^{-1/2})=o(1)$
deterministically. Combining the last two displays yields the
asymptotically linear representation
\[
\sqrt n\left(\mathbb S_n^{\mathbf X}-\frac1{36}\right)
=\frac1{\sqrt n}\sum_{i=1}^n2q(U_i)q(V_i)+o_{\mathbb P}(1),
\qquad
U_i=F_1(X_{1i}),\quad V_i=F_2(X_{2i}).
\]
Under $H_0$, the pairs $(U_i,V_i)$ are i.i.d.\ with independent uniform
components. The central limit theorem and Slutsky's theorem therefore
give
\[
\sqrt n\left(\mathbb S_n^{\mathbf X}-\frac1{36}\right)
\rightsquigarrow N\!\left(0,\frac1{8100}\right).
\]
Finally, $\mu_n-1/36=-1/\{36(m_n-1)\}=O(n^{-2})$, so replacing
$1/36$ by the exact finite-sample null mean $\mu_n$ does not alter the
limit.
\end{proof}

\subsection{Monte Carlo validation of the asymptotic approximation}
\label{sec:asymptotic-simulation}

We now check numerically the two approximations on which the argument above relies. Under
$H_0$, continuity of the margins implies that the joint ranks are represented
exactly by a uniform random permutation. Using the fixed seed
2147483647, we generated $B=100000$ independent rank permutations for every
$n\in\{20,50,100,200,500,1000,2000,5000,10000,70000,275000\}$.
For each replication, we computed the complete statistic, the auxiliary
functional in
\eqref{eq:copula-plugin-statistic}, and
\[
Z_n=90\sqrt n\left(\mathbb S_n^{\mathbf X}-\mu_n\right),
\qquad
R_n=n\left|\mathbb S_n^{\mathbf X}-\mathcal T_n\right|.
\]

\begin{table}[H]
\centering
\caption{Monte Carlo diagnostics for $Z_n=90\sqrt n(\mathbb S_n^{\mathbf X}-\mu_n)$ under independence, based on $B=100000$ replications for every sample size and seed 2147483647. The final columns give the one-sample KS distance from $N(0,1)$ and the corresponding large-sample $p$-value.}
\label{tab:asymptotic-normality}
\resizebox{\textwidth}{!}{%
\begin{tabular}{rcccccccccc}
\toprule
$n$ & Mean & SD & Skewness & Excess kurtosis & $q_{.025}$ & $q_{.50}$ & $q_{.975}$ & $\Pr(|Z_n|\leq1.96)$ & $D_{KS}$ & $p_{KS}$ \\
\midrule
20 & -0.001 & 1.791 & 1.101 & 2.747 & -2.764 & -0.236 & 4.248 & 0.768 & 0.147 & $<10^{-6}$\\
50 & -0.005 & 1.314 & 0.574 & 1.009 & -2.296 & -0.105 & 2.861 & 0.876 & 0.069 & $<10^{-6}$\\
100 & -0.002 & 1.156 & 0.309 & 0.404 & -2.140 & -0.052 & 2.408 & 0.913 & 0.037 & $<10^{-6}$\\
200 & -0.001 & 1.078 & 0.151 & 0.089 & -2.040 & -0.026 & 2.184 & 0.932 & 0.021 & $<10^{-6}$\\
500 & 0.004 & 1.032 & 0.086 & 0.020 & -1.975 & -0.014 & 2.065 & 0.943 & 0.010 & $<10^{-6}$\\
1000 & -0.001 & 1.014 & 0.042 & 0.019 & -1.963 & -0.003 & 2.004 & 0.947 & 0.005 & 0.014\\
2000 & -0.000 & 1.006 & 0.027 & 0.000 & -1.959 & -0.007 & 1.987 & 0.948 & 0.003 & 0.176\\
5000 & 0.006 & 1.005 & 0.024 & 0.015 & -1.956 & 0.006 & 1.984 & 0.949 & 0.003 & 0.251\\
10000 & -0.004 & 1.001 & 0.022 & -0.005 & -1.949 & -0.005 & 1.974 & 0.950 & 0.004 & 0.097\\
70000 & -0.001 & 1.002 & 0.006 & 0.003 & -1.963 & -0.004 & 1.963 & 0.950 & 0.002 & 0.655\\
275000 & 0.002 & 1.003 & 0.008 & -0.002 & -1.957 & 0.004 & 1.972 & 0.950 & 0.003 & 0.402\\
\bottomrule
\end{tabular}}
\end{table}

\begin{table}[H]
\centering
\caption{Concentration of $R_n=n|\mathbb S_n^{\mathbf X}-\mathcal T_n|$ under independence. Corollary~\ref{cor:remainder-constant} implies that the mean and every fixed interior quantile converge to $1/12\approx0.08333$; MCSE denotes the Monte Carlo standard error of the estimated mean.}
\label{tab:asymptotic-remainder}
\begin{tabular}{rccc}
\toprule
$n$ & Mean of $R_n$ & MCSE(mean) & 95th percentile of $R_n$ \\
\midrule
20 & 0.08264 & 1.13e-04 & 0.13509\\
50 & 0.08233 & 7.63e-05 & 0.11871\\
100 & 0.08283 & 5.40e-05 & 0.10928\\
200 & 0.08308 & 3.82e-05 & 0.10212\\
500 & 0.08322 & 2.42e-05 & 0.09547\\
1000 & 0.08327 & 1.71e-05 & 0.09198\\
2000 & 0.08331 & 1.20e-05 & 0.08947\\
5000 & 0.08332 & 7.62e-06 & 0.08724\\
10000 & 0.08332 & 5.40e-06 & 0.08611\\
70000 & 0.08333 & 2.03e-06 & 0.08439\\
275000 & 0.08333 & 1.03e-06 & 0.08386\\
\bottomrule
\end{tabular}
\end{table}

\clearpage

Table~\ref{tab:asymptotic-normality} shows how the finite-sample distribution of $Z_n$ approaches the limit in Theorem~\ref{thm:asymptotic-null}. The approximation is poor at
$n=20$: the distribution of $Z_n$ is strongly right-skewed, has standard
deviation $1.791$ and excess kurtosis $2.747$, and places only $0.768$ of its
mass in $[-1.96,1.96]$. As $n$ increases, the mean remains near zero, the
standard deviation approaches one, and both skewness and excess kurtosis
approach zero. The Kolmogorov--Smirnov (KS) distance shows the same overall pattern, falling from
$0.147$ at $n=20$ to values between $0.002$ and $0.010$ for $n\geq500$.
These simultaneous changes in location, scale, shape, and distributional
distance are consistent with convergence to $N(0,1)$.

The KS column should not be read as a direct test of the
asymptotic theorem.
For each fixed $n$, it tests the sharper null hypothesis that the
finite-sample law of $Z_n$ is exactly $N(0,1)$. With $B=100000$ independent
replications, the test has substantial power to detect discrepancies that are
small in practical magnitude. It therefore rejects through $n=1000$, where
$D_{KS}=0.005$ but $p_{KS}=0.014$. For the simulated values $n\geq2000$, it
does not reject at level $0.05$; this absence of rejection is compatible with,
but does not establish, exact normality. Moreover, Monte Carlo $p$-values need
not vary monotonically with $n$. For assessing the accuracy of the
approximation, the magnitude of $D_{KS}$, together with the empirical
quantiles and coverage, is more informative than a sequence of binary KS
decisions.

Calibration of the central normal interval improves accordingly. Its coverage
increases from $0.768$ at $n=20$ to $0.943$ at $n=500$ and $0.947$ at
$n=1000$, and lies between $0.948$ and $0.950$ for the simulated values
$n\geq2000$. At $n=10000$, for example, the mean and standard deviation are
$-0.004$ and $1.001$, the empirical tail quantiles are $-1.949$ and $1.974$,
and the coverage is $0.950$. When the true coverage is near $0.95$, its Monte
Carlo standard error with $B=100000$ is about $0.0007$; the corresponding
first-order standard error of either normal tail quantile is about $0.008$.
Consequently, the observed deviations of the empirical quantiles from
$-1.960$ and $1.960$ reflect a combination of Monte Carlo uncertainty and the
remaining finite-sample approximation error. Taken together, the diagnostics support the limiting normal law, but they also show that normal critical
values are unreliable at small $n$. Permutation calibration is therefore the
safer choice when accurate finite-sample size control is required.

\begin{figure}[!htbp]
\centering
\includegraphics[width=.92\textwidth]{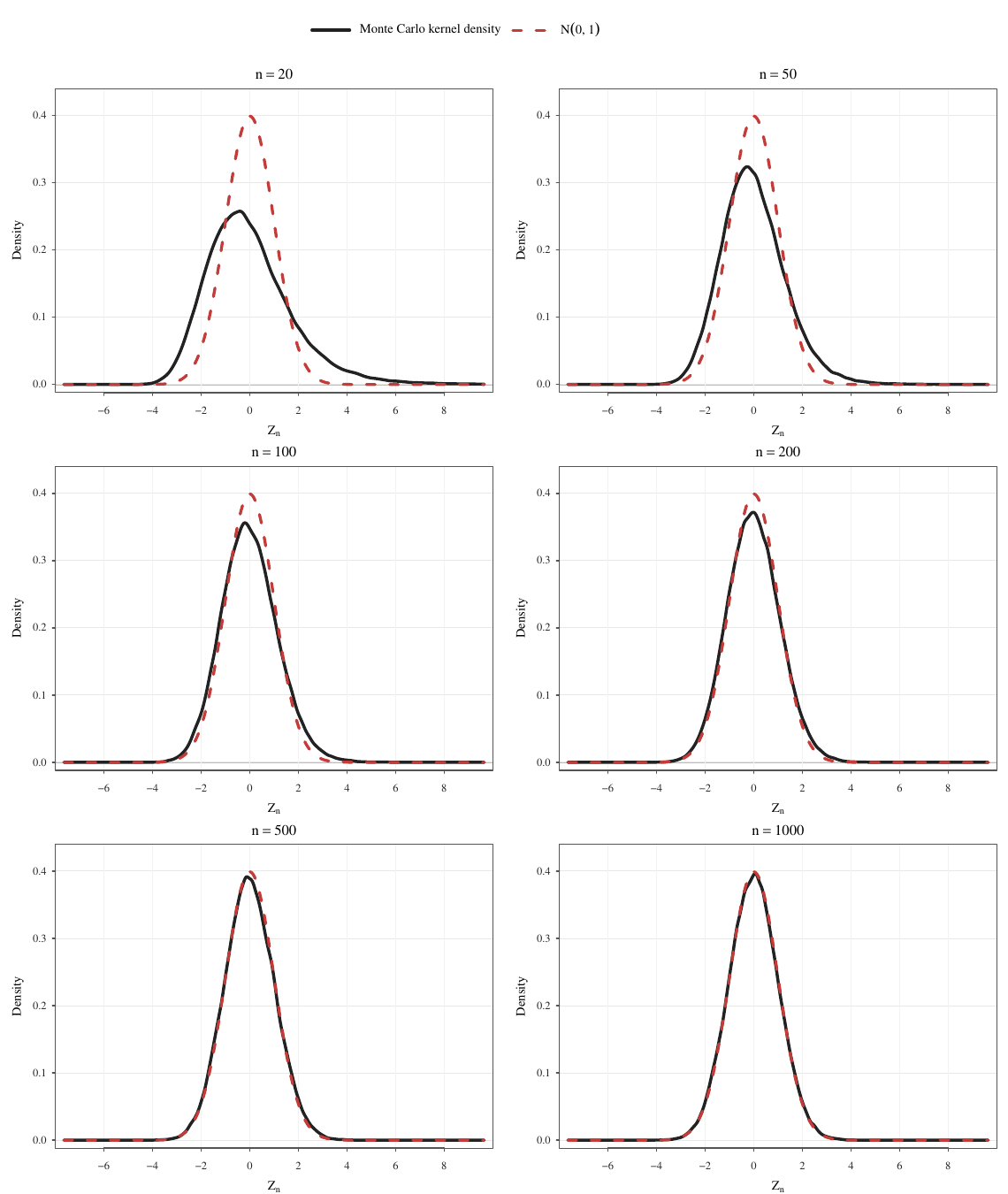}
\caption{Kernel density estimates of $Z_n$ under independence for
$n\in\{20,50,100,200,500,1000\}$. The solid black curve is the Monte Carlo
kernel-density estimate and the dashed red curve is the $N(0,1)$ density.
Common horizontal and vertical scales are used in every panel, so location,
dispersion, asymmetry, and tail behavior are directly comparable across
sample sizes. Small plotting margins prevent either curve from being clipped.}
\label{fig:asymptotic-density}
\end{figure}

\begin{figure}[H]
\centering
\includegraphics[width=.92\textwidth]{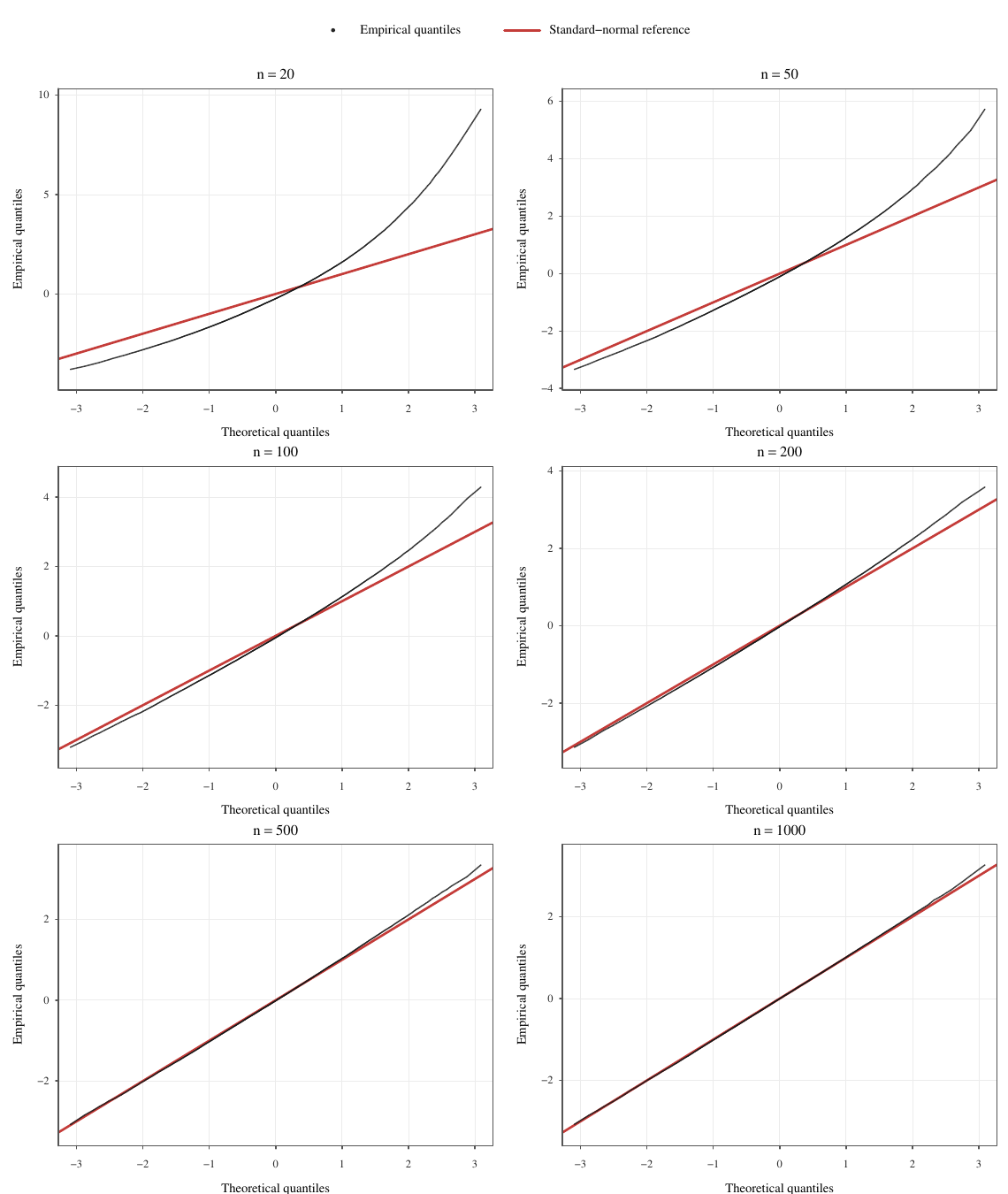}
\caption{Normal Q--Q plots of $Z_n$ under independence for
$n\in\{20,50,100,200,500,1000\}$. The horizontal axis gives $N(0,1)$
theoretical quantiles, and the vertical axis gives the corresponding Monte Carlo
quantiles; the red line is the reference $y=x$. Each panel uses the same 999
probability levels in $[0.001,0.999]$. Vertical limits are selected separately
to avoid clipping the tails; consequently, departure from normality should be
assessed relative to the reference line within each panel.}
\label{fig:asymptotic-qq}
\end{figure}

The second part of the experiment illustrates
Corollary~\ref{cor:remainder-constant}. In
Table~\ref{tab:asymptotic-remainder},
the estimated mean of $R_n$ lies between $0.08233$ and $0.08333$ over the
entire range of sample sizes and equals $0.08333$, to five decimal places, at
$n=275000$. The empirical $0.95$ quantile decreases from $0.13509$ at
$n=20$ to $0.08386$ at $n=275000$. Thus both summaries approach
$1/12\approx0.08333$, while the narrowing gap between the mean and the upper
quantile shows that the distribution of $R_n$ is concentrating around this
constant. The slight nonmonotonicity of the estimated means at the smallest
sample sizes reflects finite-sample behavior together with Monte Carlo
variation; the reported MCSEs quantify the latter
\cite{MorrisWhiteCrowther2019}.

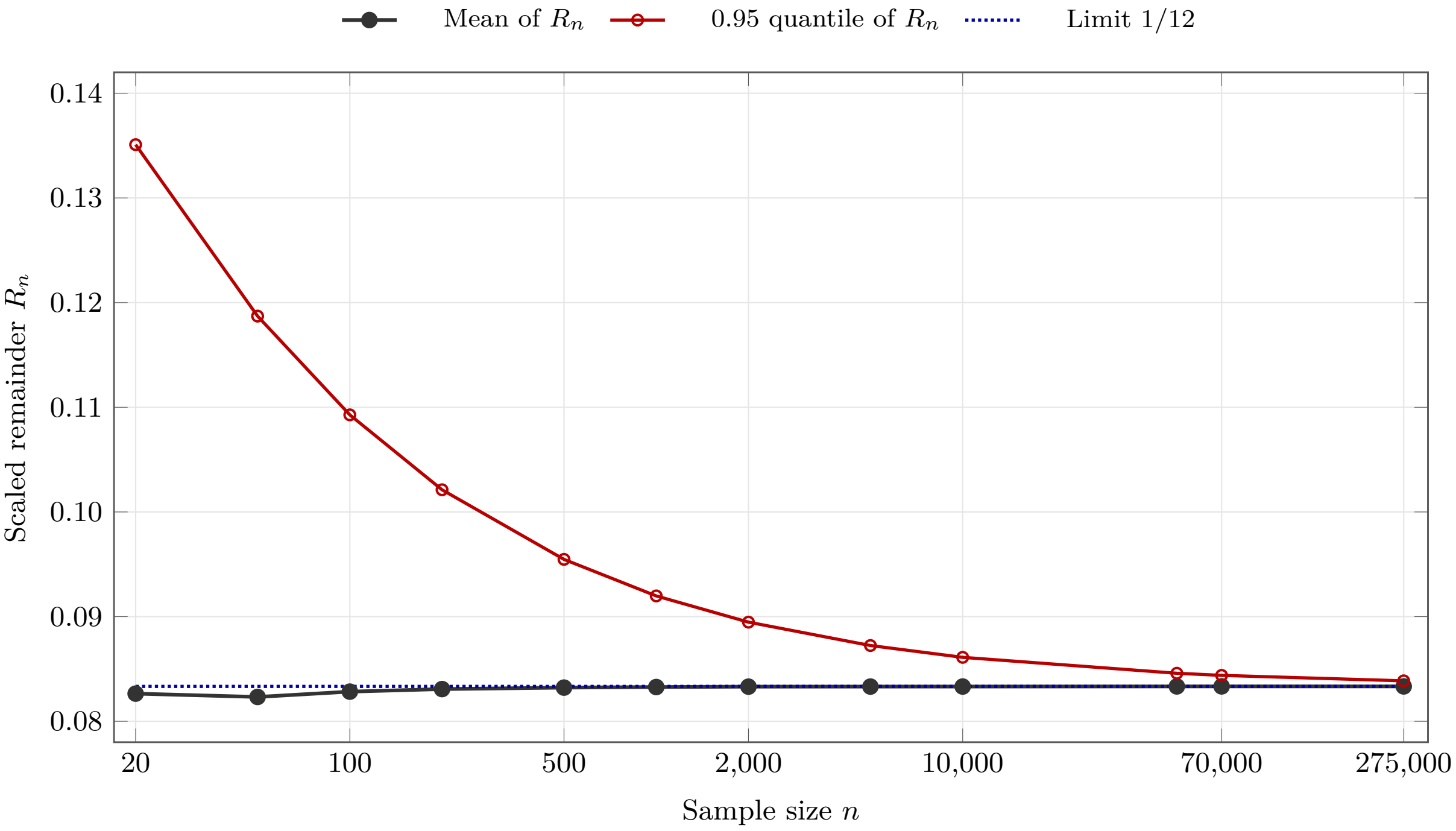
\begin{figure}[H]
\centering
\begin{tikzpicture}
\begin{axis}[
  width=.86\textwidth,
  height=.48\textwidth,
  xmode=log,
  xmin=17, xmax=330000,
  ymin=0.078, ymax=0.142,
  xlabel={Sample size \(n\)},
  ylabel={Scaled remainder \(R_n\)},
  xtick={20,100,500,2000,10000,70000,275000},
  xticklabels={\(20\),\(100\),\(500\),\(2{,}000\),\(10{,}000\),
               \(70{,}000\),\(275{,}000\)},
  ytick={0.08,0.09,0.10,0.11,0.12,0.13,0.14},
  yticklabels={\(0.08\),\(0.09\),\(0.10\),\(0.11\),\(0.12\),\(0.13\),\(0.14\)},
  tick label style={font=\small},
  label style={font=\small},
  axis line style={black!65,line width=.55pt},
  tick style={black!65},
  grid=major,
  grid style={black!10,line width=.4pt},
  legend style={
    at={(0.5,1.04)},anchor=south,
    legend columns=3,
    draw=none,fill=none,
    font=\footnotesize,
    column sep=12pt,
    /tikz/every even column/.append style={column sep=5pt}
  },
  clip=true
]
\addplot[
  color=black!80,
  line width=1.15pt,
  mark=*,
  mark size=2.0pt
] table[
  x=n,y=mean_n_abs_diff,col sep=comma
] {asymptotic_summary.csv};
\addlegendentry{Mean of \(R_n\)}

\addplot[
  color=red!72!black,
  line width=1.0pt,
  solid,
  mark=o,
  mark size=1.65pt,
  mark options={solid,fill=white,line width=.75pt}
] table[
  x=n,y=q95_n_abs_diff,col sep=comma
] {asymptotic_summary.csv};
\addlegendentry{\(0.95\) quantile of \(R_n\)}

\addplot[
  color=blue!65!black,
  line width=1.0pt,
  densely dotted
] coordinates {(20,0.0833333333333) (275000,0.0833333333333)};
\addlegendentry{Limit \(1/12\)}
\end{axis}
\end{tikzpicture}
\caption{Concentration of
\(R_n=n\lvert\mathbb S_n^{\mathbf X}-\mathcal T_n\rvert\) under independence.
The black curve is the Monte Carlo mean, the red curve is the empirical
\(0.95\) quantile, and the dotted horizontal line is the theoretical limit
\(1/12\). The sample-size axis is logarithmic.}
\label{fig:asymptotic-remainder}
\end{figure}

This numerical pattern agrees with the signed expansion
\[
n\bigl(\mathbb S_n^{\mathbf X}-\mathcal T_n\bigr)
\xrightarrow{p}-\frac1{12},
\]
which implies $R_n\xrightarrow{p}1/12$ by the continuous mapping theorem.
Moreover, Lemma~\ref{lem:copula-equivalence} yields the deterministic bound
$R_n\leq C$. Hence $(R_n)$ is uniformly integrable, and its mean also
converges to $1/12$. Convergence in probability to a constant likewise forces
every fixed interior quantile, including the $0.95$ quantile, to converge to
that constant. We do not report the maximum over the Monte Carlo replications:
unlike the mean and a fixed quantile, it depends directly on the chosen
number $B$ of replications and is not a distributional summary with a
fixed probability level. Figure~\ref{fig:asymptotic-remainder} displays the
resulting concentration.

\section{Permutation inference}\label{section:Test}

The finite-sample null distribution can be obtained without relying on a $U$-statistic representation. Although
Theorem~\ref{thm:asymptotic-null} supplies an analytic large-sample
calibration, permutation calibration remains preferable when feasible
because it is valid for finite $n$ and automatically captures discreteness
and higher-order effects. Define the exact null mean and centered statistic
\[
\mu_n:=\frac{m_n-2}{36(m_n-1)},
\qquad
\widetilde{\mathbb S}_n^{\mathbf X}:=\mathbb S_n^{\mathbf X}-\mu_n,
\]
and use the two-sided statistic
$T_n:=|\widetilde{\mathbb S}_n^{\mathbf X}|$. A one-sided statistic may instead be
used when a scientifically justified direction of the centered
diagonal--off-diagonal discrepancy has been specified in advance.

\begin{theorem}[Finite-sample validity of permutation calibration]
\label{thm:permutation-validity}
Let $n\geq3$. Assume that $(X_{1i},X_{2i})$, $i=1,\ldots,n$, are i.i.d., that the two
margins are continuous, and that $H_0:X_1\perp X_2$ holds. Conditional
on the two marginal order statistics (equivalently, on the two unordered
marginal samples), let $\pi$ range over all
permutations of $\{1,\ldots,n\}$ and let $T_n^{\pi}$ denote the statistic
recomputed from the pairs $(X_{1i},X_{2,\pi(i)})$. Define
\[
p_{\mathrm{perm}}
=\frac{1}{n!}\sum_{\pi\in\mathcal S_n}
\boldone\{T_n^\pi\geq T_n\}.
\]
Then the test that rejects when $p_{\mathrm{perm}}\leq\alpha$ has
conditional, and hence unconditional, level at most $\alpha$.
\end{theorem}

\begin{proof}
Under $H_0$, conditional on the two unordered marginal samples, every
pairing is equally likely. Continuity ensures that both samples contain
distinct values almost surely. Thus the rank of the observed statistic
among its permutation values is uniform apart from possible ties in the
statistic itself. The standard permutation-rank argument
\cite{PhipsonSmyth2010} gives level at
most $\alpha$, and a randomized treatment of boundary ties gives exact level $\alpha$.
\end{proof}

If $\pi_1,\ldots,\pi_B$ are sampled independently and uniformly from
$\mathcal S_n$, while the observed pairing is retained as the reference,
a valid conservative Monte Carlo $p$-value is
\begin{equation}\label{eq:permutation-pvalue}
p_B=\frac{1+\sum_{b=1}^{B}
\boldone\{T_n^{\pi_b}\geq T_n\}}{B+1}.
\end{equation}
The finite-sample correction in \eqref{eq:permutation-pvalue} is justified for
randomly sampled permutations by \cite{PhipsonSmyth2010}.
This calibration automatically accounts for the finite-sample bias and
the discrete support.

\begin{theorem}[Consistency on the identified alternative class]
\label{thm:identified-consistency}
Let $(X_{1i},X_{2i})$, $i\geq1$, be an i.i.d.\ sequence with continuous
margins and copula $C$, and suppose that
\[
 \Delta(C):=\mathcal S(C)-\frac1{36}\ne0.
\]
For any fixed $\alpha\in(0,1)$, both of the following two-sided tests are
consistent against $C$:
\begin{enumerate}[label=\textup{(\roman*)}]
\item the asymptotically calibrated test that rejects when
\[
 90\sqrt n\,\bigl|\mathbb S_n^{\mathbf X}-\mu_n\bigr|
 >z_{1-\alpha/2};
\]
\item the exact-permutation test of
Theorem~\ref{thm:permutation-validity}, based on
$T_n=|\mathbb S_n^{\mathbf X}-\mu_n|$.
\end{enumerate}
The rejection probability of each test converges to one as $n\to\infty$.
In particular, the tests are consistent for every nonindependent member of
the Farlie--Gumbel--Morgenstern family and for every mixture
$C_a=(1-a)\Pi+aM$ with $a>0$.
\end{theorem}

\begin{proof}
The population convergence in \eqref{eq:relation-hoeffding} and
$\mu_n\to1/36$ give
\[
 T_n=\bigl|\mathbb S_n^{\mathbf X}-\mu_n\bigr|
 \xrightarrow{p}|\Delta(C)|>0.
\]
Consequently, $90\sqrt n\,T_n\xrightarrow{p}\infty$, which proves
\textup{(i)}.

For \textup{(ii)}, because the statistic depends only on the two marginal
rank vectors, continuity of the margins implies that, conditionally on any
observed sample, a uniform permutation of the second margin produces a
uniform random rank permutation. Its distribution is therefore the same for
every tie-free sample and coincides with the null rank distribution.
Theorem~\ref{thm:asymptotic-null} then implies
\[
 90\sqrt n\,T_n^{\pi}\ \rightsquigarrow\ |N(0,1)|,
\]
so $T_n^\pi\xrightarrow{p}0$ under the permutation distribution. Put
$\varepsilon=|\Delta(C)|/2$. The exact permutation $p$-value satisfies
\[
p_{\mathrm{perm}}
\leq
\Pr_\pi(T_n^\pi\geq\varepsilon)
+\boldone\{T_n<\varepsilon\}.
\]
The first term is a deterministic null-rank tail probability that converges
to zero, and the second converges to zero in probability under $C$.
Therefore $p_{\mathrm{perm}}\xrightarrow{p}0$, which proves that its rejection
probability converges to one for every fixed $\alpha>0$.
Finally, the explicit formulas in
\eqref{eq:fgm-classical-relations} and Proposition~\ref{prop:classical-relation}
show, respectively, that $\Delta(C_\theta)>0$ for every $\theta\ne0$ in the
FGM family and that $\Delta(C_a)>0$ for every $a>0$ in the stated mixture
family.
\end{proof}

\begin{remark}[Scope of the consistency result]
Theorem~\ref{thm:identified-consistency} establishes pointwise consistency
on the class $\{C:\mathcal S(C)\ne1/36\}$. Omnibus consistency based on
separation by this functional would require the identification property
\[
 \mathcal S(C)=\frac1{36}\quad\Longrightarrow\quad C=\Pi.
\]
The following proposition disproves this implication over the full class of
copulas. Thus permutation validity and broad empirical power do not imply
omnibus consistency.
\end{remark}

\begin{proposition}[Failure of omnibus identification]
\label{prop:failure-omnibus-identification}
There exists an absolutely continuous copula $C\ne\Pi$ such that
$\mathcal S(C)=1/36$.
\end{proposition}

\begin{proof}
Let
\[
 f(u)=\frac32-5u+3u^2,
 \qquad
 F(u)=\int_0^u f(t)\,dt
      =\frac32u-\frac52u^2+u^3,
\]
and consider the rank-one functions
\begin{equation}\label{eq:null-level-counterexample-family}
 C_\vartheta(u,v)=uv+\vartheta F(u)F(v).
\end{equation}
Because $F(0)=F(1)=0$, this function has uniform margins, and its density is
\[
 c_\vartheta(u,v)=1+\vartheta f(u)f(v).
\]
The range of $f$ on $[0,1]$ is $[-7/12,3/2]$. Hence
$f(u)f(v)\leq9/4$. In particular, for
\[
 \vartheta_*=-\frac{392}{2523},
\]
we have
\[
 c_{\vartheta_*}(u,v)
 \geq1+\frac94\vartheta_*=\frac{547}{841}>0.
\]
Thus, $C_{\vartheta_*}$ is an absolutely continuous copula. It is not the
independence copula because $\vartheta_*\ne0$ and $F$ is not identically zero.

For a general construction of the form
$C_\vartheta(u,v)=uv+\vartheta F(u)F(v)$, direct substitution into
\eqref{eq:population-local-contrast}--\eqref{eq:population-global-contrast}
gives
\begin{equation}\label{eq:counterexample-functional}
 \mathcal S(C_\vartheta)-\frac1{36}
 =2\vartheta A^2+3\vartheta^2Q^2,
 \qquad
 A=\int_0^1(1-2u)F(u)\,du,
 \quad
 Q=\int_0^1F(u)^2\,du.
\end{equation}
Indeed, integration by parts yields
$\int_0^1u(1-u)f(u)\,du=-A$ and
$\int_0^1(1-2u)F(u)f(u)\,du=Q$, whereas
$\int_0^1F(u)^2f(u)\,du=0$. For the polynomial above,
\[
 A=\frac1{60},
 \qquad
 Q=\frac{29}{840}.
\]
The nonzero root of the right-hand side of
\eqref{eq:counterexample-functional} is therefore
\[
 -\frac{2A^2}{3Q^2}=-\frac{392}{2523}=\vartheta_*.
\]
Consequently, $C_{\vartheta_*}\ne\Pi$ but
$\mathcal S(C_{\vartheta_*})=1/36$.
\end{proof}

\subsection{Finite-sample stress test at the null level set}
\label{sec:null-level-counterexample-simulation}

We simulate the dependent copula constructed in
Proposition~\ref{prop:failure-omnibus-identification}.  We include this model as an adverse stress test: by construction it is unfavorable to the proposed procedure.  Writing
\[
 f(u)=\frac32-5u+3u^2,
 \qquad
 F(u)=\frac32u-\frac52u^2+u^3,
\]
its density and the conditional distribution function of $V$ given $U=u$ are
\[
 c_{\vartheta_*}(u,v)=1+\vartheta_*f(u)f(v),
 \qquad
 H_{\vartheta_*}(v\mid u)=v+\vartheta_*f(u)F(v).
\]
Because $c_{\vartheta_*}(u,v)\ge547/841>0$, the conditional distribution is
strictly increasing.  We therefore generated $U$ and an auxiliary variable
$Z$ independently from $\operatorname{Unif}(0,1)$ and obtained $V$ by numerical
inversion of $H_{\vartheta_*}(v\mid U)=Z$ using 60 bisection steps.  This
construction samples the stated copula directly and preserves its uniform
margins up to machine precision.

For each $n\in\{20,40,60,80,100\}$, we used $B=1000$ independent samples.
The proposed test used $G=1000$ conditional within-sample permutations and
seed 812805.  Rank distance covariance, rank HSIC, Bergsma--Dassios $\tau^*$,
Chatterjee's $\xi$, and Lin--Han's $\xi_{n,M}^{\pm}$ with
$M=\lfloor\sqrt n\rfloor$ used $G=9999$ common Monte Carlo rank-null draws,
with simulation and calibration seeds 812806 and 812807, respectively.  Every
Monte Carlo value used the correction $(1+b)/(G+1)$ and nominal level $0.05$.

\begin{table}[H]
\centering
\caption{Empirical rejection probabilities for the dependent null-level counterexample.}
\label{tab:null-level-counterexample}
\small
\begin{tabular}{@{}rcccccc@{}}
\toprule
$n$ & Rank dCov & Rank HSIC & $\tau^*$ & $\xi$ & $\xi_{n,M}^{\pm}$ & Proposed \\
\midrule
20 & 0.057 & 0.053 & 0.058 & 0.062 & 0.064 & 0.036 \\
40 & 0.060 & 0.053 & 0.058 & 0.045 & 0.062 & 0.065 \\
60 & 0.079 & 0.066 & 0.080 & 0.054 & 0.060 & 0.051 \\
80 & 0.058 & 0.055 & 0.060 & 0.054 & 0.058 & 0.059 \\
100 & 0.100 & 0.087 & 0.102 & 0.071 & 0.073 & 0.062 \\
\bottomrule
\end{tabular}
\end{table}

The proposed test rejects between $0.036$ and $0.065$ of the samples, with no
increase toward one over the reported range.  This is the finite-sample
behavior anticipated from the exact identity
$\mathcal S(C_{\vartheta_*})=1/36$: although the copula is dependent, its
population value lies on the same level set as independence.  The five
comparison procedures also have modest rejection probabilities at these
sample sizes, which indicates that this particular dependence is weak in
finite samples; their entries should not be read as evidence against their
established identification or consistency properties.  Of course, a finite simulation is not a proof of zero power; the experiment simply illustrates the theoretical reason why the
proposed test cannot have power tending to one against every fixed dependent
copula.

\section{Simulation study with permutation calibration of the proposed test}\label{sec:simulation}

We consider a prespecified collection of sixteen data-generating mechanisms:
one null model, five linear alternatives, seven hidden nonlinear alternatives,
and three visible nonlinear alternatives.  For each model and each sample size
$n\in\{20,40,60,80,100\}$, rejection probabilities were estimated from
$B=1000$ independent Monte Carlo replications at nominal level
$\alpha=0.05$, using random-number seed 12340777.  The maximum Monte Carlo
standard error of any estimated rejection probability is therefore
$1/(2\sqrt{B})\simeq0.0158$. Because each replication uses a newly generated
sample and its own independent set of permutations, this binomial standard
error includes both sampling variation and the randomization induced by the
finite permutation sample. It quantifies uncertainty for the implemented
$G=1000$ Monte Carlo test, rather than approximation error relative to
enumeration of all $n!$ permutations.

Throughout this article, ``prespecified'' means that the stated scenarios,
genes, analysis rules, and summary definitions were fixed by the first author before
the corresponding final confirmatory runs and before their aggregate results
were calculated. It does not mean ``preregistered'': this methodological study
did not have a public time-stamped protocol, registry entry, or immutable
analysis plan established before computation. The term therefore documents
the ordering of decisions in the project workflow, not independently verified
preregistration. The $-40^\circ$ Diamond configuration is labeled
exploratory precisely because it was selected after pilot visual inspection.

The procedures compared are the longest-increasing-subsequence tests $L_n$,
$JL_n$, and $JLM_n$~\cite{garcia2014126}; Pearson's correlation
test~\cite{Pearson1895}; Kendall's $\tau$~\cite{Kendall1938} and Spearman's
$\rho_S$~\cite{Spearman1904} rank-correlation tests; the empirical-copula
Cram\'er--von Mises test~\cite{GenestRemillard2004}; Hoeffding's $D$
test~\cite{Hoeffding1948}; the Heller--Heller--Gorfine (HHG)
test~\cite{HellerGorfine2013}; the maximal information coefficient
(MIC)~\cite{Reshef1518}; and the proposed test.  MIC was used as a
level-$0.05$ critical-value test, not as a procedure returning a continuous
$p$-value.  For $n=20,40,60,80,100$, respectively, its fixed null critical
values were $0.53983$, $0.39730$, $0.34429$, $0.31677$, and $0.29948$; rejection
occurred when the observed MIC exceeded the corresponding value.  An
independent reproducibility audit using the same \texttt{minerva}
implementation, 10,000 independent pairs of continuous uniform samples per
sample size, and seed 12340777 gave null rejection proportions $0.0498$,
$0.0528$, $0.0506$, $0.0511$, and $0.0493$, respectively.  Thus these entries
are rejection decisions from an empirically calibrated $5\%$ rule, not MIC
$p$-values. HHG
was calibrated with 1000 permutations within each Monte Carlo replication.
For the proposed test, every Monte Carlo sample was calibrated conditionally
using $G=1000$ independent random permutations of its second coordinate.  With
$T_n=|\mathbb S_n^{\mathbf X}-\mu_n|$, its Monte Carlo value was
\[
p_G=\frac{1+\sum_{g=1}^{G}\boldone\{T_n^{\pi_g}\geq T_n\}}{G+1},
\]
exactly as in equation~\eqref{eq:permutation-pvalue}. Thus, the results in this
section assess the finite-sample performance of the proposed test under
conditional permutation calibration, whereas the large-sample experiment in
the following section uses its asymptotic normal calibration.

The five linear alternatives include four bivariate normal distributions,
following the normal family considered by García and González-López
\cite{garcia2014126},
with correlations $\rho\in\{0.60,0.70,0.80,0.90\}$.  The fifth is a Student-$t$ mixture (switching model), a heavy-tailed version of
the positive Shih--Louis copula, which is a convex mixture of independence and
comonotonicity \cite{shih1995inferences}; it is also an instance of the mixture
construction of Dukic and Mari\'c for prescribed marginals and correlations
\cite{dukic2013minimum}. It has Student-$t$ margins with three degrees of
freedom and mixing probability
$\Pr(W=1)=0.60$.  Of the seven hidden nonlinear alternatives, four are contaminated Gaussian mixtures that modify distribution D5 of Garc\'ia and
Gonz\'alez-L\'opez~\cite{garcia2014126}: we retain a dispersed independent Gaussian component
and a concentrated correlated Gaussian component, but change the common
location, the dispersion of the independent component, the mixture weights,
and the correlation parameters.  These models are indexed by
$(\omega,\rho)\in\{(0.25,0.25),\allowbreak
(0.50,0.50),\allowbreak (0.75,0.75),\allowbreak (0.50,0.75)\}$. The other three are conditioned-uniform annulus models that
follow their distribution D2, with inner radii $0.15$, $0.20$, and $0.30$ \cite{garcia2014126}.  The three
visible nonlinear alternatives are the balanced two-component Gaussian design
adapted from their distribution D1, with exactly half of each simulated sample
generated with correlation $0.90$ and the other half with correlation $-0.90$
\cite{garcia2014126}; the Diamond model from Newton's supplementary R code
\cite{newton2009introducing}; and the restricted-uniform model, constructed for
the present study with $r_1=0.4$ and $r_2=0.8$ and conceptually motivated by
the nonfunctional X-shaped relationships illustrated by Reshef et
al.~\cite{Reshef1518}.

\subsection{Independence structure}

We evaluate empirical size under the bivariate standard-normal independence model
\[
(X_1,X_2)^\top\sim N_2(\boldsymbol 0,I_2),\qquad
\boldsymbol 0=(0,0)^\top,\qquad
I_2=\begin{pmatrix}1&0\\0&1\end{pmatrix}.
\]

\begin{table}[H]
\centering
\caption{Empirical significance level under independence.}
\label{tab:all-null}
\resizebox{\textwidth}{!}{%
\begin{tabular}{rccccccccccc}
\toprule
$n$ & \scriptsize $L_n$ & \scriptsize $JL_n$ & \scriptsize $JLM_n$ & \scriptsize Pearson $r$ & \scriptsize Kendall $\tau$ & \scriptsize Spearman $\rho_S$ & \scriptsize Copula CvM & \scriptsize Hoeffding $D$ & \scriptsize HHG & \scriptsize MIC & \scriptsize Proposed
\\
\midrule
20 & 0.158 & 0.060 & 0.053 & 0.041 & 0.046 & 0.036 & 0.044 & 0.081 & 0.055 & 0.058 & 0.043\\
40 & 0.124 & 0.049 & 0.049 & 0.054 & 0.050 & 0.056 & 0.055 & 0.066 & 0.050 & 0.046 & 0.055\\
60 & 0.066 & 0.051 & 0.053 & 0.056 & 0.051 & 0.052 & 0.054 & 0.061 & 0.059 & 0.053 & 0.058\\
80 & 0.068 & 0.058 & 0.059 & 0.053 & 0.059 & 0.056 & 0.057 & 0.070 & 0.054 & 0.046 & 0.035\\
100 & 0.083 & 0.046 & 0.053 & 0.046 & 0.053 & 0.050 & 0.044 & 0.051 & 0.042 & 0.053 & 0.051\\
\bottomrule
\end{tabular}}
\end{table}

\subsection{Linear dependence structures}

We consider the following two linear families.
\begin{enumerate}[label=\alph*)]
\item A correlated bivariate normal vector, following the normal family
considered by García and González-López~\cite{garcia2014126},
\[
(X_1,X_2)^\top\sim N_2(\boldsymbol 0,\Sigma_\rho),\qquad
\Sigma_\rho=\begin{pmatrix}1&\rho\\\rho&1\end{pmatrix},
\qquad \rho\in\{0.60,0.70,0.80,0.90\}.
\]
\item A Student-$t$ mixture (switching model), obtained by specializing the
positive Shih--Louis copula---a convex mixture of independence and
comonotonicity---to Student-$t_3$ marginals~\cite{shih1995inferences}. This is
also an instance of the mixture construction for prescribed marginals and
correlations studied by Dukic and Mari\'c~\cite{dukic2013minimum}.
Let $X,Z\stackrel{\mathrm{iid}}{\sim}t_3$ and
$W\sim\mathrm{Bernoulli}(0.60)$ be mutually independent, and define
\[X_1=X,\qquad X_2=WX+(1-W)Z.\]
Equivalently, its bivariate law is the mixture
\[
\mathcal L(X_1,X_2)=0.60\,\mathcal L(X,X)
+0.40\,(t_3\otimes t_3),
\]
where the first component is concentrated on $X_2=X_1$ and the second
has independent Student-$t_3$ coordinates.
\end{enumerate}

\begin{table}[H]
\centering
\caption{Empirical power: bivariate normal, $\rho=0.60$.}
\label{tab:all-n060}
\resizebox{\textwidth}{!}{%
\begin{tabular}{rccccccccccc}
\toprule
$n$ & \scriptsize $L_n$ & \scriptsize $JL_n$ & \scriptsize $JLM_n$ & \scriptsize Pearson $r$ & \scriptsize Kendall $\tau$ & \scriptsize Spearman $\rho_S$ & \scriptsize Copula CvM & \scriptsize Hoeffding $D$ & \scriptsize HHG & \scriptsize MIC & \scriptsize Proposed
\\
\midrule
20 & 0.212 & 0.416 & 0.364 & 0.814 & 0.740 & 0.756 & 0.706 & 0.741 & 0.495 & 0.357 & 0.698\\
40 & 0.398 & 0.677 & 0.512 & 0.990 & 0.974 & 0.978 & 0.962 & 0.963 & 0.850 & 0.725 & 0.935\\
60 & 0.536 & 0.795 & 0.639 & 1.000 & 0.999 & 0.999 & 0.998 & 0.998 & 0.964 & 0.865 & 0.988\\
80 & 0.751 & 0.855 & 0.789 & 1.000 & 1.000 & 1.000 & 1.000 & 1.000 & 0.995 & 0.920 & 0.998\\
100 & 0.843 & 0.844 & 0.834 & 1.000 & 1.000 & 1.000 & 1.000 & 1.000 & 1.000 & 0.976 & 0.999\\
\bottomrule
\end{tabular}}
\end{table}

\begin{table}[H]
\centering
\caption{Empirical power: bivariate normal, $\rho=0.70$.}
\label{tab:all-n070}
\resizebox{\textwidth}{!}{%
\begin{tabular}{rccccccccccc}
\toprule
$n$ & \scriptsize $L_n$ & \scriptsize $JL_n$ & \scriptsize $JLM_n$ & \scriptsize Pearson $r$ & \scriptsize Kendall $\tau$ & \scriptsize Spearman $\rho_S$ & \scriptsize Copula CvM & \scriptsize Hoeffding $D$ & \scriptsize HHG & \scriptsize MIC & \scriptsize Proposed
\\
\midrule
20 & 0.358 & 0.576 & 0.536 & 0.961 & 0.928 & 0.930 & 0.902 & 0.902 & 0.739 & 0.563 & 0.869\\
40 & 0.608 & 0.866 & 0.731 & 1.000 & 1.000 & 1.000 & 0.998 & 0.999 & 0.979 & 0.896 & 0.994\\
60 & 0.772 & 0.934 & 0.837 & 1.000 & 1.000 & 1.000 & 1.000 & 1.000 & 1.000 & 0.973 & 1.000\\
80 & 0.936 & 0.974 & 0.957 & 1.000 & 1.000 & 1.000 & 1.000 & 1.000 & 1.000 & 0.996 & 1.000\\
100 & 0.963 & 0.976 & 0.975 & 1.000 & 1.000 & 1.000 & 1.000 & 1.000 & 1.000 & 1.000 & 1.000\\
\bottomrule
\end{tabular}}
\end{table}

\begin{table}[H]
\centering
\caption{Empirical power: bivariate normal, $\rho=0.80$.}
\label{tab:all-n080}
\resizebox{\textwidth}{!}{%
\begin{tabular}{rccccccccccc}
\toprule
$n$ & \scriptsize $L_n$ & \scriptsize $JL_n$ & \scriptsize $JLM_n$ & \scriptsize Pearson $r$ & \scriptsize Kendall $\tau$ & \scriptsize Spearman $\rho_S$ & \scriptsize Copula CvM & \scriptsize Hoeffding $D$ & \scriptsize HHG & \scriptsize MIC & \scriptsize Proposed
\\
\midrule
20 & 0.588 & 0.772 & 0.747 & 0.995 & 0.981 & 0.980 & 0.968 & 0.971 & 0.926 & 0.768 & 0.970\\
40 & 0.848 & 0.972 & 0.920 & 1.000 & 1.000 & 1.000 & 1.000 & 1.000 & 0.999 & 0.994 & 0.999\\
60 & 0.943 & 0.993 & 0.970 & 1.000 & 1.000 & 1.000 & 1.000 & 1.000 & 1.000 & 1.000 & 1.000\\
80 & 0.996 & 1.000 & 0.997 & 1.000 & 1.000 & 1.000 & 1.000 & 1.000 & 1.000 & 1.000 & 1.000\\
100 & 0.999 & 0.999 & 0.999 & 1.000 & 1.000 & 1.000 & 1.000 & 1.000 & 1.000 & 1.000 & 1.000\\
\bottomrule
\end{tabular}}
\end{table}

\begin{table}[H]
\centering
\caption{Empirical power: bivariate normal, $\rho=0.90$.}
\label{tab:all-n090}
\resizebox{\textwidth}{!}{%
\begin{tabular}{rccccccccccc}
\toprule
$n$ & \scriptsize $L_n$ & \scriptsize $JL_n$ & \scriptsize $JLM_n$ & \scriptsize Pearson $r$ & \scriptsize Kendall $\tau$ & \scriptsize Spearman $\rho_S$ & \scriptsize Copula CvM & \scriptsize Hoeffding $D$ & \scriptsize HHG & \scriptsize MIC & \scriptsize Proposed
\\
\midrule
20 & 0.853 & 0.958 & 0.955 & 1.000 & 0.998 & 0.998 & 0.999 & 0.999 & 0.997 & 0.948 & 1.000\\
40 & 0.993 & 1.000 & 0.998 & 1.000 & 1.000 & 1.000 & 1.000 & 1.000 & 1.000 & 1.000 & 1.000\\
60 & 1.000 & 1.000 & 1.000 & 1.000 & 1.000 & 1.000 & 1.000 & 1.000 & 1.000 & 1.000 & 1.000\\
80 & 1.000 & 1.000 & 1.000 & 1.000 & 1.000 & 1.000 & 1.000 & 1.000 & 1.000 & 1.000 & 1.000\\
100 & 1.000 & 1.000 & 1.000 & 1.000 & 1.000 & 1.000 & 1.000 & 1.000 & 1.000 & 1.000 & 1.000\\
\bottomrule
\end{tabular}}
\end{table}

\begin{table}[H]
\centering
\caption{Empirical power: Student-$t$ mixture with $f=3$ and $\rho=0.60$.}
\label{tab:all-t}
\resizebox{\textwidth}{!}{%
\begin{tabular}{rccccccccccc}
\toprule
$n$ & \scriptsize $L_n$ & \scriptsize $JL_n$ & \scriptsize $JLM_n$ & \scriptsize Pearson $r$ & \scriptsize Kendall $\tau$ & \scriptsize Spearman $\rho_S$ & \scriptsize Copula CvM & \scriptsize Hoeffding $D$ & \scriptsize HHG & \scriptsize MIC & \scriptsize Proposed
\\
\midrule
20 & 0.966 & 0.981 & 0.966 & 0.707 & 0.860 & 0.740 & 0.762 & 0.915 & 0.960 & 0.543 & 0.957\\
40 & 1.000 & 1.000 & 1.000 & 0.883 & 0.992 & 0.970 & 0.982 & 1.000 & 1.000 & 0.904 & 0.999\\
60 & 1.000 & 1.000 & 1.000 & 0.954 & 1.000 & 0.998 & 0.999 & 1.000 & 1.000 & 0.972 & 1.000\\
80 & 1.000 & 1.000 & 1.000 & 0.983 & 1.000 & 0.999 & 1.000 & 1.000 & 1.000 & 0.989 & 1.000\\
100 & 1.000 & 1.000 & 1.000 & 0.991 & 1.000 & 1.000 & 1.000 & 1.000 & 1.000 & 1.000 & 1.000\\
\bottomrule
\end{tabular}}
\end{table}

\subsection{Nonlinear dependence structures}

\subsubsection{Hidden nonlinear dependence structures}

We consider the following two families.
\begin{enumerate}[label=\alph*)]
\item The contaminated Gaussian mixtures are modifications of distribution D5
of García and González-López~\cite{garcia2014126}. They retain a dispersed
independent Gaussian component and a concentrated correlated Gaussian component,
but change the common location, the dispersion of the independent component,
the mixture weights, and the correlation parameters:
\[
(X_1,X_2)^\top\sim\omega N_2(\boldsymbol\mu,17I_2)
+(1-\omega)N_2(\boldsymbol\mu,\Sigma_\rho),
\]
\[
\boldsymbol\mu=(11,11)^\top,\qquad
\Sigma_\rho=\begin{pmatrix}0.25&0.25\rho\\0.25\rho&0.25\end{pmatrix},
\]
with $(\omega,\rho)\in\{(.25,.25),(.50,.50),(.75,.75),(.50,.75)\}$.
\item Following distribution D2 of García and González-López
~\cite{garcia2014126}, a vector $\boldsymbol X=(X_1,X_2)^\top$ uniformly distributed on
\[
\mathcal A_p=\bigl\{(x_1,x_2)\in[-1,1]^2:
p\leq\sqrt{x_1^2+x_2^2}\leq1\bigr\},
\qquad p\in\{0.15,0.20,0.30\}.
\]
Equivalently, its joint density is
\[
f_p(x_1,x_2)=\frac{1}{\pi(1-p^2)}
\boldone\!\left\{p\leq\sqrt{x_1^2+x_2^2}\leq1\right\}.
\]
\end{enumerate}

\begin{table}[H]
\centering
\caption{Empirical power: Gaussian mixture, $\omega=0.25$, $\rho=0.25$.}
\label{tab:all-h2525}
\resizebox{\textwidth}{!}{%
\begin{tabular}{rccccccccccc}
\toprule
$n$ & \scriptsize $L_n$ & \scriptsize $JL_n$ & \scriptsize $JLM_n$ & \scriptsize Pearson $r$ & \scriptsize Kendall $\tau$ & \scriptsize Spearman $\rho_S$ & \scriptsize Copula CvM & \scriptsize Hoeffding $D$ & \scriptsize HHG & \scriptsize MIC & \scriptsize Proposed
\\
\midrule
20 & 0.130 & 0.194 & 0.166 & 0.373 & 0.146 & 0.124 & 0.127 & 0.176 & 0.638 & 0.081 & 0.350\\
40 & 0.169 & 0.346 & 0.286 & 0.327 & 0.186 & 0.149 & 0.185 & 0.231 & 0.938 & 0.112 & 0.753\\
60 & 0.278 & 0.535 & 0.424 & 0.332 & 0.247 & 0.204 & 0.257 & 0.305 & 0.989 & 0.150 & 0.942\\
80 & 0.447 & 0.569 & 0.550 & 0.322 & 0.294 & 0.234 & 0.334 & 0.391 & 0.999 & 0.138 & 0.987\\
100 & 0.571 & 0.624 & 0.625 & 0.317 & 0.317 & 0.240 & 0.396 & 0.425 & 1.000 & 0.165 & 0.999\\
\bottomrule
\end{tabular}}
\end{table}

\begin{table}[H]
\centering
\caption{Empirical power: Gaussian mixture, $\omega=0.50$, $\rho=0.50$.}
\label{tab:all-h5050}
\resizebox{\textwidth}{!}{%
\begin{tabular}{rccccccccccc}
\toprule
$n$ & \scriptsize $L_n$ & \scriptsize $JL_n$ & \scriptsize $JLM_n$ & \scriptsize Pearson $r$ & \scriptsize Kendall $\tau$ & \scriptsize Spearman $\rho_S$ & \scriptsize Copula CvM & \scriptsize Hoeffding $D$ & \scriptsize HHG & \scriptsize MIC & \scriptsize Proposed
\\
\midrule
20 & 0.174 & 0.287 & 0.271 & 0.178 & 0.149 & 0.117 & 0.137 & 0.216 & 0.651 & 0.127 & 0.355\\
40 & 0.323 & 0.641 & 0.508 & 0.162 & 0.230 & 0.154 & 0.243 & 0.336 & 0.967 & 0.210 & 0.821\\
60 & 0.435 & 0.783 & 0.647 & 0.148 & 0.226 & 0.126 & 0.297 & 0.393 & 0.997 & 0.310 & 0.982\\
80 & 0.644 & 0.826 & 0.797 & 0.177 & 0.266 & 0.170 & 0.410 & 0.487 & 0.999 & 0.421 & 0.998\\
100 & 0.792 & 0.872 & 0.896 & 0.158 & 0.296 & 0.165 & 0.572 & 0.612 & 1.000 & 0.528 & 1.000\\
\bottomrule
\end{tabular}}
\end{table}

\begin{table}[H]
\centering
\caption{Empirical power: Gaussian mixture, $\omega=0.75$, $\rho=0.75$.}
\label{tab:all-h7575}
\resizebox{\textwidth}{!}{%
\begin{tabular}{rccccccccccc}
\toprule
$n$ & \scriptsize $L_n$ & \scriptsize $JL_n$ & \scriptsize $JLM_n$ & \scriptsize Pearson $r$ & \scriptsize Kendall $\tau$ & \scriptsize Spearman $\rho_S$ & \scriptsize Copula CvM & \scriptsize Hoeffding $D$ & \scriptsize HHG & \scriptsize MIC & \scriptsize Proposed
\\
\midrule
20 & 0.140 & 0.216 & 0.180 & 0.083 & 0.086 & 0.076 & 0.081 & 0.131 & 0.324 & 0.102 & 0.154\\
40 & 0.198 & 0.423 & 0.309 & 0.078 & 0.107 & 0.081 & 0.101 & 0.163 & 0.614 & 0.143 & 0.354\\
60 & 0.310 & 0.618 & 0.517 & 0.071 & 0.106 & 0.072 & 0.124 & 0.215 & 0.799 & 0.211 & 0.565\\
80 & 0.541 & 0.717 & 0.675 & 0.095 & 0.138 & 0.100 & 0.180 & 0.287 & 0.936 & 0.292 & 0.764\\
100 & 0.649 & 0.767 & 0.781 & 0.104 & 0.134 & 0.084 & 0.199 & 0.324 & 0.972 & 0.375 & 0.859\\
\bottomrule
\end{tabular}}
\end{table}

\begin{table}[H]
\centering
\caption{Empirical power: Gaussian mixture, $\omega=0.50$, $\rho=0.75$.}
\label{tab:all-h5075}
\resizebox{\textwidth}{!}{%
\begin{tabular}{rccccccccccc}
\toprule
$n$ & \scriptsize $L_n$ & \scriptsize $JL_n$ & \scriptsize $JLM_n$ & \scriptsize Pearson $r$ & \scriptsize Kendall $\tau$ & \scriptsize Spearman $\rho_S$ & \scriptsize Copula CvM & \scriptsize Hoeffding $D$ & \scriptsize HHG & \scriptsize MIC & \scriptsize Proposed
\\
\midrule
20 & 0.285 & 0.491 & 0.430 & 0.168 & 0.197 & 0.122 & 0.174 & 0.312 & 0.789 & 0.231 & 0.494\\
40 & 0.574 & 0.848 & 0.752 & 0.177 & 0.303 & 0.187 & 0.347 & 0.542 & 0.994 & 0.447 & 0.897\\
60 & 0.765 & 0.945 & 0.879 & 0.166 & 0.395 & 0.218 & 0.547 & 0.706 & 1.000 & 0.601 & 0.989\\
80 & 0.914 & 0.981 & 0.969 & 0.138 & 0.454 & 0.225 & 0.730 & 0.815 & 1.000 & 0.792 & 1.000\\
100 & 0.970 & 0.990 & 0.991 & 0.183 & 0.523 & 0.300 & 0.873 & 0.901 & 1.000 & 0.889 & 1.000\\
\bottomrule
\end{tabular}}
\end{table}

\begin{table}[H]
\centering
\caption{Empirical power: conditioned uniform model with $p=0.15$.}
\label{tab:all-a15}
\resizebox{\textwidth}{!}{%
\begin{tabular}{rccccccccccc}
\toprule
$n$ & \scriptsize $L_n$ & \scriptsize $JL_n$ & \scriptsize $JLM_n$ & \scriptsize Pearson $r$ & \scriptsize Kendall $\tau$ & \scriptsize Spearman $\rho_S$ & \scriptsize Copula CvM & \scriptsize Hoeffding $D$ & \scriptsize HHG & \scriptsize MIC & \scriptsize Proposed
\\
\midrule
20 & 0.236 & 0.118 & 0.139 & 0.015 & 0.012 & 0.024 & 0.032 & 0.048 & 0.059 & 0.064 & 0.074\\
40 & 0.304 & 0.114 & 0.207 & 0.020 & 0.019 & 0.029 & 0.047 & 0.052 & 0.096 & 0.058 & 0.353\\
60 & 0.230 & 0.202 & 0.367 & 0.016 & 0.009 & 0.028 & 0.051 & 0.052 & 0.207 & 0.068 & 0.634\\
80 & 0.255 & 0.266 & 0.458 & 0.016 & 0.009 & 0.015 & 0.043 & 0.043 & 0.324 & 0.055 & 0.849\\
100 & 0.403 & 0.315 & 0.558 & 0.015 & 0.012 & 0.016 & 0.047 & 0.056 & 0.471 & 0.065 & 0.954\\
\bottomrule
\end{tabular}}
\end{table}

\begin{table}[H]
\centering
\caption{Empirical power: conditioned uniform model with $p=0.20$.}
\label{tab:all-a20}
\resizebox{\textwidth}{!}{%
\begin{tabular}{rccccccccccc}
\toprule
$n$ & \scriptsize $L_n$ & \scriptsize $JL_n$ & \scriptsize $JLM_n$ & \scriptsize Pearson $r$ & \scriptsize Kendall $\tau$ & \scriptsize Spearman $\rho_S$ & \scriptsize Copula CvM & \scriptsize Hoeffding $D$ & \scriptsize HHG & \scriptsize MIC & \scriptsize Proposed
\\
\midrule
20 & 0.208 & 0.109 & 0.158 & 0.023 & 0.015 & 0.029 & 0.045 & 0.076 & 0.068 & 0.061 & 0.092\\
40 & 0.270 & 0.134 & 0.258 & 0.009 & 0.005 & 0.009 & 0.025 & 0.033 & 0.101 & 0.044 & 0.390\\
60 & 0.252 & 0.234 & 0.442 & 0.020 & 0.013 & 0.023 & 0.047 & 0.046 & 0.212 & 0.068 & 0.696\\
80 & 0.284 & 0.325 & 0.575 & 0.016 & 0.011 & 0.022 & 0.058 & 0.053 & 0.357 & 0.062 & 0.883\\
100 & 0.415 & 0.415 & 0.651 & 0.014 & 0.010 & 0.021 & 0.066 & 0.068 & 0.542 & 0.068 & 0.965\\
\bottomrule
\end{tabular}}
\end{table}

\begin{table}[H]
\centering
\caption{Empirical power: conditioned uniform model with $p=0.30$.}
\label{tab:all-a30}
\resizebox{\textwidth}{!}{%
\begin{tabular}{rccccccccccc}
\toprule
$n$ & \scriptsize $L_n$ & \scriptsize $JL_n$ & \scriptsize $JLM_n$ & \scriptsize Pearson $r$ & \scriptsize Kendall $\tau$ & \scriptsize Spearman $\rho_S$ & \scriptsize Copula CvM & \scriptsize Hoeffding $D$ & \scriptsize HHG & \scriptsize MIC & \scriptsize Proposed
\\
\midrule
20 & 0.235 & 0.155 & 0.222 & 0.016 & 0.010 & 0.017 & 0.039 & 0.039 & 0.072 & 0.092 & 0.123\\
40 & 0.301 & 0.265 & 0.435 & 0.013 & 0.006 & 0.014 & 0.037 & 0.043 & 0.155 & 0.071 & 0.571\\
60 & 0.255 & 0.414 & 0.662 & 0.012 & 0.004 & 0.014 & 0.051 & 0.051 & 0.317 & 0.065 & 0.861\\
80 & 0.280 & 0.544 & 0.769 & 0.015 & 0.008 & 0.017 & 0.065 & 0.070 & 0.532 & 0.072 & 0.962\\
100 & 0.421 & 0.666 & 0.852 & 0.019 & 0.007 & 0.018 & 0.086 & 0.086 & 0.715 & 0.084 & 0.995\\
\bottomrule
\end{tabular}}
\end{table}

\subsubsection{Visible nonlinear dependence structures}

We consider the following four models.
\begin{enumerate}[label=\alph*)]
\item The balanced two-component Gaussian design, adapted from distribution D1
of García and González-López~\cite{garcia2014126}. In every simulated sample,
exactly $\lfloor n/2\rfloor$ observations are generated from
$N_2(\boldsymbol0,\Sigma_+)$ and the remaining observations from
$N_2(\boldsymbol0,\Sigma_-)$, where
\[
\Sigma_\pm=\begin{pmatrix}1&\pm0.90\\\pm0.90&1\end{pmatrix}.
\]
Thus the simulation uses fixed component counts rather than independent
Bernoulli component labels.
\item The prespecified Diamond model corresponds to the third simulation
example in Newton's supplementary R code~\cite{newton2009introducing}.
If $(U,V)$ is uniform on $[-1,1]^2$, then
\[
\binom{X_1}{X_2}=
\begin{pmatrix}\cos(-\pi/4)&\sin(-\pi/4)\\
 -\sin(-\pi/4)&\cos(-\pi/4)\end{pmatrix}
\binom{U}{V}.
\]
\item Motivated by the Diamond scenario with rotation angle $-45^\circ$ in
Newton's supplementary code, we additionally examined the nearby angle
$\theta=-2\pi/9=-40^\circ$:
\[
\binom{X_1}{X_2}=
\begin{pmatrix}\cos(-2\pi/9)&\sin(-2\pi/9)\\
 -\sin(-2\pi/9)&\cos(-2\pi/9)\end{pmatrix}
\binom{U}{V},\qquad (U,V)\sim\operatorname{Unif}([-1,1]^2).
\]
The angle was selected during exploratory analysis after visual inspection
revealed a discernible rotated-square dependence pattern. Consequently, this
scenario is reported separately and excluded from the prespecified collection
and aggregate performance summaries. The benchmark columns came from a
separate Monte Carlo run with seed 90261005; the proposed-test
column uses conditional permutation calibration and seed 12340777.
\item Motivated conceptually by the nonfunctional X-shaped relationships
illustrated by Reshef et al.~\cite{Reshef1518}, we define the following
restricted-uniform model for the present study. Its exact support, uniform
distribution, and parameter values are our specification: a vector uniformly
distributed on $R_1\cup R_2\subset(0,1)^2$, where
\[
R_1=\left\{(u_1,u_2):\frac{-u_1+u_2}{r_1}<1,
\frac{u_1-u_2}{r_1}<1\right\},
\]
\[
R_2=\left\{(u_1,u_2):\frac{u_1+u_2}{r_2}>1,
\frac{u_1+u_2}{2-r_2}<1\right\},
\qquad r_1=0.4,\quad r_2=0.8.
\]
\end{enumerate}

\begin{table}[H]
\centering
\caption{Empirical power: Gaussian mixture with correlations $\rho=0.90$ and $-\rho$.}
\label{tab:all-signed}
\resizebox{\textwidth}{!}{%
\begin{tabular}{rccccccccccc}
\toprule
$n$ & \scriptsize $L_n$ & \scriptsize $JL_n$ & \scriptsize $JLM_n$ & \scriptsize Pearson $r$ & \scriptsize Kendall $\tau$ & \scriptsize Spearman $\rho_S$ & \scriptsize Copula CvM & \scriptsize Hoeffding $D$ & \scriptsize HHG & \scriptsize MIC & \scriptsize Proposed
\\
\midrule
20 & 0.118 & 0.233 & 0.276 & 0.124 & 0.038 & 0.030 & 0.034 & 0.061 & 0.669 & 0.072 & 0.477\\
40 & 0.241 & 0.504 & 0.661 & 0.150 & 0.046 & 0.037 & 0.067 & 0.087 & 0.977 & 0.106 & 0.989\\
60 & 0.444 & 0.765 & 0.895 & 0.152 & 0.055 & 0.036 & 0.132 & 0.148 & 1.000 & 0.155 & 1.000\\
80 & 0.674 & 0.851 & 0.967 & 0.148 & 0.047 & 0.031 & 0.174 & 0.230 & 1.000 & 0.299 & 1.000\\
100 & 0.834 & 0.899 & 0.996 & 0.128 & 0.037 & 0.025 & 0.295 & 0.324 & 1.000 & 0.477 & 1.000\\
\bottomrule
\end{tabular}}
\end{table}

\begin{table}[H]
\centering
\caption{Empirical power: Diamond model.}
\label{tab:all-diamond}
\resizebox{\textwidth}{!}{%
\begin{tabular}{rccccccccccc}
\toprule
$n$ & \scriptsize $L_n$ & \scriptsize $JL_n$ & \scriptsize $JLM_n$ & \scriptsize Pearson $r$ & \scriptsize Kendall $\tau$ & \scriptsize Spearman $\rho_S$ & \scriptsize Copula CvM & \scriptsize Hoeffding $D$ & \scriptsize HHG & \scriptsize MIC & \scriptsize Proposed
\\
\midrule
20 & 0.246 & 0.127 & 0.215 & 0.002 & 0.006 & 0.018 & 0.042 & 0.055 & 0.143 & 0.082 & 0.160\\
40 & 0.372 & 0.204 & 0.385 & 0.002 & 0.004 & 0.011 & 0.033 & 0.043 & 0.496 & 0.071 & 0.718\\
60 & 0.355 & 0.302 & 0.572 & 0.001 & 0.001 & 0.005 & 0.046 & 0.043 & 0.784 & 0.070 & 0.945\\
80 & 0.430 & 0.415 & 0.732 & 0.006 & 0.010 & 0.019 & 0.063 & 0.086 & 0.951 & 0.073 & 0.992\\
100 & 0.561 & 0.517 & 0.777 & 0.000 & 0.002 & 0.007 & 0.086 & 0.117 & 0.988 & 0.081 & 0.999\\
\bottomrule
\end{tabular}}
\end{table}

\begin{table}[H]
\centering
\caption{Empirical power for the exploratory Diamond scenario with rotation angle $-40^\circ$; the proposed-test column uses conditional within-sample permutation calibration.}
\label{tab:all-diamond-exploratory}
\resizebox{\textwidth}{!}{%
\begin{tabular}{rccccccccccc}
\toprule
$n$ & \scriptsize $L_n$ & \scriptsize $JL_n$ & \scriptsize $JLM_n$ & \scriptsize Pearson $r$ & \scriptsize Kendall $\tau$ & \scriptsize Spearman $\rho_S$ & \scriptsize Copula CvM & \scriptsize Hoeffding $D$ & \scriptsize HHG & \scriptsize MIC & \scriptsize Proposed
\\
\midrule
20 & 0.258 & 0.132 & 0.218 & 0.004 & 0.006 & 0.012 & 0.035 & 0.055 & 0.143 & 0.074 & 0.137\\
40 & 0.355 & 0.194 & 0.353 & 0.003 & 0.004 & 0.011 & 0.044 & 0.042 & 0.436 & 0.078 & 0.665\\
60 & 0.349 & 0.298 & 0.571 & 0.002 & 0.005 & 0.014 & 0.049 & 0.065 & 0.745 & 0.071 & 0.919\\
80 & 0.430 & 0.432 & 0.688 & 0.000 & 0.001 & 0.011 & 0.068 & 0.092 & 0.922 & 0.085 & 0.986\\
100 & 0.569 & 0.485 & 0.732 & 0.001 & 0.001 & 0.013 & 0.100 & 0.129 & 0.977 & 0.096 & 0.994\\
\bottomrule
\end{tabular}}
\end{table}

\begin{table}[H]
\centering
\caption{Empirical power: restricted uniform model with $r_1=0.4$ and $r_2=0.8$.}
\label{tab:all-restricted}
\resizebox{\textwidth}{!}{%
\begin{tabular}{rccccccccccc}
\toprule
$n$ & \scriptsize $L_n$ & \scriptsize $JL_n$ & \scriptsize $JLM_n$ & \scriptsize Pearson $r$ & \scriptsize Kendall $\tau$ & \scriptsize Spearman $\rho_S$ & \scriptsize Copula CvM & \scriptsize Hoeffding $D$ & \scriptsize HHG & \scriptsize MIC & \scriptsize Proposed
\\
\midrule
20 & 0.085 & 0.084 & 0.078 & 0.104 & 0.108 & 0.096 & 0.080 & 0.139 & 0.111 & 0.066 & 0.150\\
40 & 0.065 & 0.117 & 0.109 & 0.127 & 0.129 & 0.110 & 0.131 & 0.158 & 0.185 & 0.095 & 0.260\\
60 & 0.054 & 0.121 & 0.119 & 0.166 & 0.178 & 0.154 & 0.179 & 0.211 & 0.272 & 0.116 & 0.466\\
80 & 0.095 & 0.118 & 0.162 & 0.170 & 0.189 & 0.163 & 0.188 & 0.232 & 0.346 & 0.120 & 0.635\\
100 & 0.126 & 0.129 & 0.151 & 0.218 & 0.228 & 0.211 & 0.253 & 0.288 & 0.440 & 0.143 & 0.764\\
\bottomrule
\end{tabular}}
\end{table}

We look first at the null results, which are needed to interpret the rejection probabilities under the alternatives.  Most procedures are reasonably close to the nominal
level $\alpha=0.05$, but $L_n$ is markedly liberal at the smallest sample
sizes, with empirical size $0.158$ at $n=20$. Hoeffding's $D$ is also somewhat liberal
for $n\leq80$, with empirical sizes $0.081$, $0.066$, $0.061$, and $0.070$.  The proposed test has empirical
sizes $0.043$, $0.055$, $0.058$, $0.035$, and $0.051$ at
$n=20,40,60,80,$ and $100$, respectively. For a rejection probability near $0.05$ the Monte Carlo standard error is
about $0.007$, so small differences from the nominal level should not be
overinterpreted. Nevertheless, comparisons involving $L_n$ or Hoeffding's $D$
at small $n$ must
be read jointly with the corresponding null rejection probabilities. The alternative entries below
are empirical rejection probabilities, not automatically
size-adjusted measures of power.

For the restricted-uniform alternative with $(r_1,r_2)=(0.4,0.8)$, the
proposed test yields the largest estimated rejection probability among the
eleven procedures at every reported size, with values $0.150$, $0.260$,
$0.466$, $0.635$, and $0.764$, respectively. At $n=20$ its estimate is close
to that of Hoeffding's $D$, $0.139$, and the difference is within Monte Carlo
uncertainty. The numerical separation becomes clearer as the sample size grows.
Differences comparable to one or two Monte Carlo standard errors should,
however, be interpreted as simulation uncertainty rather than as definitive
evidence of superior power.

For the conditioned-uniform annulus with inner radius $p=0.30$, the proposed
test has estimated rejection probabilities $0.123$, $0.571$, $0.861$, $0.962$,
and $0.995$ for $n=20,40,60,80,$ and $100$, respectively. It has the largest
estimate from $n=40$ onward; at $n=20$, $L_n$ and $JLM_n$ attain $0.235$ and
$0.222$, respectively. The corresponding $JLM_n$ values at the remaining sizes
are $0.435$, $0.662$, $0.769$, and $0.852$. This example shows why a general test of independence can reject more often
than signed rank correlations: rotational symmetry gives zero covariance, yet
$X_1$ and $X_2$ are dependent because the joint support excludes the disk
$x_1^2+x_2^2<p^2$. The absence of linear association does not imply
independence here.

Motivated by the Diamond scenario with rotation angle $-45^\circ$ in Newton's
supplementary code, we also examined the nearby angle $-40^\circ$ by
replacing $-\pi/4$ with $-2\pi/9$ in the rotation matrix. The angle was selected
during exploratory analysis after visual inspection revealed a discernible
rotated-square dependence pattern. The results are reported separately in
Table~\ref{tab:all-diamond-exploratory}; the proposed-test column uses
the conditional permutation design and base seed 12340777 of the main study,
whereas the benchmark columns come from the separate run with seed 90261005.
The proposed test has estimated rejection probabilities $0.137$, $0.665$, $0.919$, $0.986$,
and $0.994$. The estimates show strong performance for the selected
configuration but do not independently assess the entire Diamond family,
because the angle was chosen after examining pilot results. The scenario is
excluded from both the prespecified collection and the aggregate summaries.

Across the $75$ prespecified alternative--sample-size combinations, the
unadjusted mean rejection probabilities are $0.795$ for the proposed test,
$0.735$ for HHG, and $0.630$ for $JLM_n$.  These averages are only a compact descriptive summary and should not be read as a formal ranking: they weight all models and sample
sizes equally, do not adjust for differences in empirical size, and inherit
Monte Carlo uncertainty.  The model-specific results are consequently more
informative.  The benchmark collection should also not be regarded as a
geometry-neutral survey of dependence.  Several of its nonlinear models are
symmetric or support-driven structures that are naturally compatible with the
quadrant and reflection geometry of the proposed statistic.  Although the
original prespecified design includes a heavy-tailed model and cases in which
competing procedures have larger rejection estimates, it did not systematically
span weak or local signals, asymmetric alternatives, or neighborhoods of the
null level set
$\{C:\mathcal S(C)=1/36\}$.  The favorable aggregate average therefore
describes only this finite collection and is not an estimate of performance
over a general population of dependence structures.  Pearson's, Kendall's,
and Spearman's tests are highly effective
for the Gaussian linear alternatives, whereas HHG and the proposed statistic
are more competitive for several hidden or symmetric nonlinear alternatives
in which signed association measures have limited sensitivity.  No procedure
is uniformly best over all models and sample sizes considered.

We also broadened the comparison to include canonical distance covariance on the original observations
\cite{SzekelyRizzoBakirov2007}, HSIC \cite{GrettonEtAl2005HSIC},
Bergsma--Dassios $\tau^*$ \cite{BergsmaDassios2014}, multiscale graph
correlation (MGC) \cite{VogelsteinEtAl2019}, and Chatterjee's $\xi$
\cite{Chatterjee2021}. We additionally evaluated distance covariance after
rank transformation, so the distance family is represented on both its
canonical raw-data scale and the marginal-invariant copula scale. These
supplementary benchmarks use the same sixteen
prespecified mechanisms, the same five sample sizes, $B=1000$ replications,
and nominal level $0.05$; the exploratory $-40^\circ$ Diamond model remains
separate. ``Raw dCov'' denotes the canonical statistic computed on the
original observations. The other five benchmarks were evaluated after
replacing both continuous margins by their scaled ranks to give them a common
marginal-invariant calibration. Thus ``Rank dCov'', ``Rank HSIC'', and ``Rank
MGC'' denote rank-transformed versions of the corresponding methods, rather
than their raw-data implementations; $\tau^*$, $\xi$, and Lin--Han's
$\xi_{n,M}^{\pm}$ are intrinsically rank based. For Lin--Han we fixed
$M=\lfloor\sqrt n\rfloor$ before simulation, used the published
right-nearest-neighbor formula, and maximized over $Y$ and $-Y$ as prescribed
in their simulation-based test~\cite{LinHan2023}. Rank HSIC used Gaussian
kernels with the package's median-distance bandwidth rule. Because Chatterjee's coefficient is
directional, its column reports $\xi(X_1,X_2)$ in the coordinate order used
to define each model; no post hoc maximization over the two directions was
performed.

For direct comparison, Tables~\ref{tab:modern-null}--
\ref{tab:modern-diamond-exploratory} reproduce the corresponding estimates
for the proposed test in their final column.  Horizontal rules delimit the
five sample-size rows belonging to each data-generating scenario.  The
six rank-scale benchmarks retain the common unconditional rank-null
calibration described below. Raw dCov and the proposed test instead use
separate conditional within-sample permutation calibrations; thus the tables
compare the complete testing procedures actually studied rather than imposing
a common calibration algorithm on different statistics.

For each $n$, the null reference for every rank-scale benchmark was generated
from $G=9999$ independent random permutations of one of the two fixed rank
vectors $1/(n+1),\ldots,n/(n+1)$.  If $b$ reference statistics were at least
as large as the observed statistic, the implemented Monte Carlo value was
$(1+b)/(G+1)$.  Under continuous independence both rank vectors are uniformly
distributed permutations of $1,\ldots,n$; consequently, this construction
generates the exact unconditional rank-null distribution.  For each fixed
$n$, the same generated reference was reused across all $B=1000$ simulation
replications.  It is therefore a common Monte Carlo null reference, not the
conditional within-sample permutation calibration used for the proposed test.
Simulation and calibration seeds
were 26031415 and 26027182 for dCov, HSIC, $\tau^*$, $\xi$, and
$\xi_{n,M}^{\pm}$, and 26031416
and 26027183 for MGC.  Computations used \texttt{energy} 1.7-11,
\texttt{dHSIC} 2.2, \texttt{TauStar} 1.1.9, \texttt{XICOR} 0.4.1, and
\texttt{SciPy} 1.18.1.  MGC used an independent Monte Carlo stream but the
same data-generating definitions and replication count. Canonical raw dCov
used another independent stream with seed 26031417. For every generated
sample, its observed distance-covariance statistic was compared with
$G=999$ independent random permutations of that sample's second coordinate,
and its value was calculated as $(1+b)/(G+1)$. The maximum binomial Monte
Carlo standard error remains $0.0158$. For raw dCov and the proposed test this
includes the independently regenerated within-sample permutation
randomization; for the rank-scale methods it does not include the smaller
shared uncertainty from estimating a fixed reference with $G=9999$.

Although these algorithms obtain their references differently, this modern
panel is calibrated to a common effective null. Conditional on two continuous
marginal samples, permuting one coordinate makes its rank vector uniform over
all permutations; this is precisely the distribution generated directly by
the common rank-null reference. Thus the two calibrations are distributionally
equivalent for the rank statistics, apart from their independent Monte Carlo
errors and the different values of $G$. Raw dCov is calibrated conditionally
because its original-scale distances are retained. All procedures use the
same nominal level and the correction $(1+b)/(G+1)$. The 40 empirical null
rejection proportions (seven modern benchmarks plus the proposed test at five
sample sizes) range from $0.035$ to $0.058$. The modern panel is therefore our primary comparison for relative power,
because it is free of any material calibration imbalance. The older eleven-procedure tables are retained for
continuity with the original study, but, because $L_n$ is visibly liberal at small $n$, Hoeffding's $D$ is somewhat
liberal, and MIC uses fixed simulated critical values, they are interpreted
only method by method together with their null-size rows and are not used for
formal superiority claims. We do not transform observed rejection rates by an
ad hoc ratio or subtraction: such quantities are not power at a common
critical region and can introduce a different bias.

\begingroup
\scriptsize
\setlength{\tabcolsep}{1.5pt}
\begin{longtable}{@{}llcccccccc@{}}
\caption{Empirical size of canonical raw-data dCov, six rank-scale modern benchmarks, and the proposed test ($B=1000$, $\alpha=.05$).}\label{tab:modern-null}\\
\toprule
Model & $n$ & Raw dCov & Rank dCov & Rank HSIC & $\tau^*$ & Rank MGC & $\xi$ & $\xi_{n,M}^{\pm}$ & Proposed\\
\midrule
\endfirsthead
\multicolumn{10}{c}{\tablename\ \thetable{} (continued)}\\
\toprule
Model & $n$ & Raw dCov & Rank dCov & Rank HSIC & $\tau^*$ & Rank MGC & $\xi$ & $\xi_{n,M}^{\pm}$ & Proposed\\
\midrule
\endhead
\bottomrule
\endfoot
Independence & 20 & 0.036 & 0.055 & 0.054 & 0.055 & 0.042 & 0.038 & 0.057 & 0.043\\
 & 40 & 0.049 & 0.053 & 0.051 & 0.054 & 0.044 & 0.052 & 0.051 & 0.055\\
 & 60 & 0.053 & 0.050 & 0.046 & 0.053 & 0.053 & 0.051 & 0.056 & 0.058\\
 & 80 & 0.044 & 0.041 & 0.052 & 0.043 & 0.038 & 0.036 & 0.049 & 0.035\\
 & 100 & 0.046 & 0.058 & 0.052 & 0.057 & 0.052 & 0.049 & 0.052 & 0.051\\
\bottomrule
\end{longtable}

\begin{longtable}{@{}llcccccccc@{}}
\caption{Empirical rejection probabilities of canonical raw-data dCov, the rank-scale modern benchmarks, and the proposed test under the linear and switching alternatives.}\label{tab:modern-linear}\\
\toprule
Model & $n$ & Raw dCov & Rank dCov & Rank HSIC & $\tau^*$ & Rank MGC & $\xi$ & $\xi_{n,M}^{\pm}$ & Proposed\\
\midrule
\endfirsthead
\multicolumn{10}{c}{\tablename\ \thetable{} (continued)}\\
\toprule
Model & $n$ & Raw dCov & Rank dCov & Rank HSIC & $\tau^*$ & Rank MGC & $\xi$ & $\xi_{n,M}^{\pm}$ & Proposed\\
\midrule
\endhead
\bottomrule
\endfoot
Normal, $\rho=.60$ & 20 & 0.801 & 0.740 & 0.573 & 0.737 & 0.726 & 0.405 & 0.749 & 0.698\\
 & 40 & 0.973 & 0.968 & 0.897 & 0.963 & 0.948 & 0.620 & 0.966 & 0.935\\
 & 60 & 1.000 & 0.998 & 0.981 & 0.998 & 0.992 & 0.774 & 0.995 & 0.988\\
 & 80 & 1.000 & 0.999 & 0.995 & 0.999 & 1.000 & 0.870 & 0.999 & 0.998\\
 & 100 & 1.000 & 1.000 & 1.000 & 1.000 & 1.000 & 0.932 & 1.000 & 0.999\\
\midrule
Normal, $\rho=.70$ & 20 & 0.935 & 0.888 & 0.763 & 0.878 & 0.904 & 0.591 & 0.909 & 0.869\\
 & 40 & 1.000 & 0.998 & 0.985 & 0.997 & 0.996 & 0.862 & 0.997 & 0.994\\
 & 60 & 1.000 & 1.000 & 1.000 & 1.000 & 1.000 & 0.955 & 1.000 & 1.000\\
 & 80 & 1.000 & 1.000 & 1.000 & 1.000 & 1.000 & 0.987 & 1.000 & 1.000\\
 & 100 & 1.000 & 1.000 & 1.000 & 1.000 & 1.000 & 0.997 & 1.000 & 1.000\\
\midrule
Normal, $\rho=.80$ & 20 & 0.994 & 0.976 & 0.932 & 0.971 & 0.974 & 0.846 & 0.984 & 0.970\\
 & 40 & 1.000 & 1.000 & 0.999 & 1.000 & 1.000 & 0.986 & 1.000 & 0.999\\
 & 60 & 1.000 & 1.000 & 1.000 & 1.000 & 1.000 & 0.998 & 1.000 & 1.000\\
 & 80 & 1.000 & 1.000 & 1.000 & 1.000 & 1.000 & 1.000 & 1.000 & 1.000\\
 & 100 & 1.000 & 1.000 & 1.000 & 1.000 & 1.000 & 1.000 & 1.000 & 1.000\\
\midrule
Normal, $\rho=.90$ & 20 & 1.000 & 0.999 & 0.994 & 0.999 & 1.000 & 0.980 & 0.999 & 1.000\\
 & 40 & 1.000 & 1.000 & 1.000 & 1.000 & 1.000 & 1.000 & 1.000 & 1.000\\
 & 60 & 1.000 & 1.000 & 1.000 & 1.000 & 1.000 & 1.000 & 1.000 & 1.000\\
 & 80 & 1.000 & 1.000 & 1.000 & 1.000 & 1.000 & 1.000 & 1.000 & 1.000\\
 & 100 & 1.000 & 1.000 & 1.000 & 1.000 & 1.000 & 1.000 & 1.000 & 1.000\\
\midrule
Student-$t_3$ switch, $\rho=.60$ & 20 & 0.832 & 0.780 & 0.834 & 0.832 & 0.818 & 0.671 & 0.835 & 0.957\\
 & 40 & 0.979 & 0.986 & 0.996 & 0.993 & 0.993 & 0.904 & 0.991 & 0.999\\
 & 60 & 0.999 & 1.000 & 1.000 & 1.000 & 1.000 & 0.967 & 1.000 & 1.000\\
 & 80 & 1.000 & 1.000 & 1.000 & 1.000 & 1.000 & 0.990 & 1.000 & 1.000\\
 & 100 & 1.000 & 1.000 & 1.000 & 1.000 & 1.000 & 0.996 & 1.000 & 1.000\\
\bottomrule
\end{longtable}

\begin{longtable}{@{}llcccccccc@{}}
\caption{Empirical rejection probabilities of canonical raw-data dCov, the rank-scale modern benchmarks, and the proposed test under hidden nonlinear dependence.}\label{tab:modern-hidden}\\
\toprule
Model & $n$ & Raw dCov & Rank dCov & Rank HSIC & $\tau^*$ & Rank MGC & $\xi$ & $\xi_{n,M}^{\pm}$ & Proposed\\
\midrule
\endfirsthead
\multicolumn{10}{c}{\tablename\ \thetable{} (continued)}\\
\toprule
Model & $n$ & Raw dCov & Rank dCov & Rank HSIC & $\tau^*$ & Rank MGC & $\xi$ & $\xi_{n,M}^{\pm}$ & Proposed\\
\midrule
\endhead
\bottomrule
\endfoot
Gaussian mixture, $(\omega,\rho)=(.25,.25)$ & 20 & 0.569 & 0.108 & 0.140 & 0.104 & 0.114 & 0.130 & 0.189 & 0.350\\
 & 40 & 0.848 & 0.215 & 0.375 & 0.204 & 0.299 & 0.193 & 0.380 & 0.753\\
 & 60 & 0.959 & 0.276 & 0.525 & 0.276 & 0.493 & 0.234 & 0.531 & 0.942\\
 & 80 & 0.989 & 0.350 & 0.702 & 0.342 & 0.630 & 0.267 & 0.682 & 0.987\\
 & 100 & 0.998 & 0.395 & 0.793 & 0.387 & 0.848 & 0.308 & 0.797 & 0.999\\
\midrule
Gaussian mixture, $(\omega,\rho)=(.50,.50)$ & 20 & 0.372 & 0.141 & 0.260 & 0.144 & 0.159 & 0.166 & 0.209 & 0.355\\
 & 40 & 0.584 & 0.216 & 0.696 & 0.218 & 0.561 & 0.259 & 0.434 & 0.821\\
 & 60 & 0.793 & 0.322 & 0.936 & 0.332 & 0.879 & 0.323 & 0.663 & 0.982\\
 & 80 & 0.911 & 0.405 & 0.992 & 0.416 & 0.973 & 0.375 & 0.818 & 0.998\\
 & 100 & 0.969 & 0.535 & 1.000 & 0.513 & 0.999 & 0.417 & 0.918 & 1.000\\
\midrule
Gaussian mixture, $(\omega,\rho)=(.75,.75)$ & 20 & 0.129 & 0.079 & 0.135 & 0.085 & 0.116 & 0.108 & 0.116 & 0.154\\
 & 40 & 0.170 & 0.100 & 0.310 & 0.110 & 0.328 & 0.148 & 0.192 & 0.354\\
 & 60 & 0.213 & 0.136 & 0.543 & 0.170 & 0.534 & 0.167 & 0.296 & 0.565\\
 & 80 & 0.263 & 0.163 & 0.710 & 0.180 & 0.716 & 0.201 & 0.402 & 0.764\\
 & 100 & 0.360 & 0.193 & 0.824 & 0.222 & 0.912 & 0.226 & 0.528 & 0.859\\
\midrule
Gaussian mixture, $(\omega,\rho)=(.50,.75)$ & 20 & 0.375 & 0.205 & 0.438 & 0.233 & 0.292 & 0.251 & 0.311 & 0.494\\
 & 40 & 0.661 & 0.353 & 0.901 & 0.397 & 0.830 & 0.388 & 0.625 & 0.897\\
 & 60 & 0.825 & 0.556 & 0.993 & 0.606 & 0.989 & 0.490 & 0.858 & 0.989\\
 & 80 & 0.939 & 0.730 & 0.998 & 0.759 & 0.999 & 0.580 & 0.956 & 1.000\\
 & 100 & 0.978 & 0.888 & 1.000 & 0.907 & 1.000 & 0.663 & 0.991 & 1.000\\
\midrule
Conditioned annulus, $p=.15$ & 20 & 0.037 & 0.037 & 0.058 & 0.033 & 0.059 & 0.047 & 0.010 & 0.074\\
 & 40 & 0.037 & 0.040 & 0.111 & 0.038 & 0.083 & 0.075 & 0.015 & 0.353\\
 & 60 & 0.041 & 0.054 & 0.173 & 0.051 & 0.148 & 0.082 & 0.013 & 0.634\\
 & 80 & 0.034 & 0.036 & 0.212 & 0.042 & 0.196 & 0.075 & 0.012 & 0.849\\
 & 100 & 0.065 & 0.057 & 0.314 & 0.060 & 0.278 & 0.083 & 0.018 & 0.954\\
\midrule
Conditioned annulus, $p=.20$ & 20 & 0.038 & 0.039 & 0.071 & 0.038 & 0.064 & 0.055 & 0.016 & 0.092\\
 & 40 & 0.042 & 0.048 & 0.127 & 0.044 & 0.097 & 0.071 & 0.017 & 0.390\\
 & 60 & 0.035 & 0.043 & 0.215 & 0.043 & 0.168 & 0.082 & 0.016 & 0.696\\
 & 80 & 0.052 & 0.048 & 0.324 & 0.047 & 0.291 & 0.091 & 0.012 & 0.883\\
 & 100 & 0.055 & 0.060 & 0.428 & 0.066 & 0.422 & 0.092 & 0.017 & 0.965\\
\midrule
Conditioned annulus, $p=.30$ & 20 & 0.036 & 0.035 & 0.100 & 0.041 & 0.074 & 0.075 & 0.011 & 0.123\\
 & 40 & 0.043 & 0.037 & 0.218 & 0.036 & 0.149 & 0.086 & 0.014 & 0.571\\
 & 60 & 0.046 & 0.055 & 0.437 & 0.055 & 0.301 & 0.114 & 0.020 & 0.861\\
 & 80 & 0.054 & 0.064 & 0.618 & 0.069 & 0.554 & 0.111 & 0.026 & 0.962\\
 & 100 & 0.067 & 0.074 & 0.768 & 0.082 & 0.753 & 0.121 & 0.024 & 0.995\\
\bottomrule
\end{longtable}

\clearpage
\begin{longtable}{@{}llcccccccc@{}}
\caption{Empirical rejection probabilities of canonical raw-data dCov, the rank-scale modern benchmarks, and the proposed test under visible nonlinear dependence.}\label{tab:modern-visible}\\
\toprule
Model & $n$ & Raw dCov & Rank dCov & Rank HSIC & $\tau^*$ & Rank MGC & $\xi$ & $\xi_{n,M}^{\pm}$ & Proposed\\
\midrule
\endfirsthead
\multicolumn{10}{c}{\tablename\ \thetable{} (continued)}\\
\toprule
Model & $n$ & Raw dCov & Rank dCov & Rank HSIC & $\tau^*$ & Rank MGC & $\xi$ & $\xi_{n,M}^{\pm}$ & Proposed\\
\midrule
\endhead
\bottomrule
\endfoot
Balanced Gaussian $\pm.90$ mixture & 20 & 0.194 & 0.032 & 0.149 & 0.028 & 0.061 & 0.151 & 0.149 & 0.477\\
 & 40 & 0.378 & 0.066 & 0.707 & 0.044 & 0.521 & 0.225 & 0.454 & 0.989\\
 & 60 & 0.610 & 0.098 & 0.959 & 0.072 & 0.852 & 0.267 & 0.699 & 1.000\\
 & 80 & 0.826 & 0.172 & 0.996 & 0.140 & 0.971 & 0.325 & 0.891 & 1.000\\
 & 100 & 0.946 & 0.297 & 0.999 & 0.237 & 1.000 & 0.394 & 0.980 & 1.000\\
\midrule
Diamond, $\theta=-45^\circ$ & 20 & 0.019 & 0.026 & 0.079 & 0.026 & 0.059 & 0.077 & 0.007 & 0.160\\
 & 40 & 0.032 & 0.052 & 0.216 & 0.052 & 0.194 & 0.075 & 0.010 & 0.718\\
 & 60 & 0.058 & 0.059 & 0.415 & 0.059 & 0.365 & 0.119 & 0.012 & 0.945\\
 & 80 & 0.081 & 0.063 & 0.588 & 0.072 & 0.593 & 0.124 & 0.024 & 0.992\\
 & 100 & 0.136 & 0.061 & 0.718 & 0.083 & 0.793 & 0.147 & 0.020 & 0.999\\
\midrule
Restricted uniform, $(r_1,r_2)=(.4,.8)$ & 20 & 0.102 & 0.099 & 0.111 & 0.104 & 0.098 & 0.097 & 0.109 & 0.150\\
 & 40 & 0.142 & 0.122 & 0.139 & 0.117 & 0.132 & 0.102 & 0.157 & 0.260\\
 & 60 & 0.169 & 0.146 & 0.214 & 0.145 & 0.193 & 0.098 & 0.208 & 0.466\\
 & 80 & 0.218 & 0.206 & 0.285 & 0.207 & 0.271 & 0.131 & 0.293 & 0.635\\
 & 100 & 0.272 & 0.248 & 0.377 & 0.253 & 0.345 & 0.139 & 0.367 & 0.764\\
\bottomrule
\end{longtable}

\begin{longtable}{@{}llcccccccc@{}}
\caption{Empirical rejection probabilities of canonical raw-data dCov, the rank-scale modern benchmarks, and the proposed test for the exploratory Diamond scenario.}\label{tab:modern-diamond-exploratory}\\
\toprule
Model & $n$ & Raw dCov & Rank dCov & Rank HSIC & $\tau^*$ & Rank MGC & $\xi$ & $\xi_{n,M}^{\pm}$ & Proposed\\
\midrule
\endfirsthead
\multicolumn{10}{c}{\tablename\ \thetable{} (continued)}\\
\toprule
Model & $n$ & Raw dCov & Rank dCov & Rank HSIC & $\tau^*$ & Rank MGC & $\xi$ & $\xi_{n,M}^{\pm}$ & Proposed\\
\midrule
\endhead
\bottomrule
\endfoot
Exploratory Diamond, $\theta=-40^\circ$ & 20 & 0.023 & 0.033 & 0.102 & 0.039 & 0.069 & 0.066 & 0.015 & 0.137\\
 & 40 & 0.040 & 0.041 & 0.213 & 0.041 & 0.197 & 0.093 & 0.015 & 0.665\\
 & 60 & 0.067 & 0.038 & 0.405 & 0.048 & 0.328 & 0.109 & 0.022 & 0.919\\
 & 80 & 0.101 & 0.074 & 0.579 & 0.080 & 0.587 & 0.159 & 0.034 & 0.986\\
 & 100 & 0.160 & 0.078 & 0.718 & 0.090 & 0.772 & 0.160 & 0.041 & 0.994\\
\bottomrule
\end{longtable}

\endgroup

\subsection{Post-audit stress scenarios for selection bias}
\label{sec:bias-stress}

To assess the sensitivity of the preceding conclusions to the original choice
of alternatives, we added five deliberately nonconfirmatory stress scenarios
after auditing that design: (i) a local Gaussian sequence with
$\rho_n=1.5/\sqrt n$; (ii) the asymmetric heteroscedastic regression
$X\sim N(0,1)$ and
$Y=X+\{0.35+0.65\max(X,0)\}\varepsilon$, with
$\varepsilon\sim N(0,1)$ independent of $X$; (iii) a heavy-tailed regression
$X\sim t_3$, $Y=0.35X+\varepsilon$ in which, independently with probability
$0.05$, $8Z$ is added to $Y$, where $Z$ is standard Cauchy; (iv) a Gaussian
copula with correlation $0.5$ whose margins are discretized at the normal
quintiles; and (v) the copula in
Proposition~\ref{prop:failure-omnibus-identification} evaluated at $0.9\vartheta_*$, where $\vartheta_*=-392/2523$ is its nonzero null-level root.
For the discretized model, independent uniform jitter of width $10^{-8}$ was
prespecified for every method to implement randomized tie breaking; this is an
operational sensitivity analysis and does not extend the tie-free theory.

Table~\ref{tab:bias-stress} reports $B=1000$ replications.  The proposed test
used $G=1000$ conditional within-sample permutations and seed 913001.  The
five rank benchmarks used a common $G=1999$ Monte Carlo rank-null reference,
with simulation and calibration seeds 913002 and 913003.  The scenarios are
excluded from the original aggregate power averages because they were added
after the selection-bias audit.

\begingroup
\scriptsize
\setlength{\tabcolsep}{2.4pt}
\begin{longtable}{@{}llcccccc@{}}
\caption{Post-audit stress scenarios: empirical rejection probabilities ($B=1000$, $\alpha=.05$).}\label{tab:bias-stress}\\
\toprule
Model & $n$ & Rank dCov & Rank HSIC & $\tau^*$ & $\xi$ & $\xi_{n,M}^{\pm}$ & Proposed\\
\midrule\endfirsthead
\multicolumn{8}{c}{\tablename\ \thetable{} (continued)}\\
\toprule Model & $n$ & Rank dCov & Rank HSIC & $\tau^*$ & $\xi$ & $\xi_{n,M}^{\pm}$ & Proposed\\
\midrule\endhead\bottomrule\endfoot
Local Gaussian, $\rho_n=1.5/\sqrt n$ & 20 & 0.261 & 0.196 & 0.243 & 0.127 & 0.272 & 0.226\\
 & 40 & 0.250 & 0.176 & 0.251 & 0.094 & 0.224 & 0.178\\
 & 60 & 0.283 & 0.206 & 0.284 & 0.087 & 0.237 & 0.179\\
 & 80 & 0.241 & 0.147 & 0.245 & 0.078 & 0.223 & 0.144\\
 & 100 & 0.251 & 0.154 & 0.250 & 0.072 & 0.216 & 0.140\\
\midrule
Asymmetric heteroscedastic & 20 & 0.992 & 0.985 & 0.991 & 0.947 & 0.996 & 0.999\\
 & 40 & 1.000 & 1.000 & 1.000 & 0.999 & 1.000 & 1.000\\
 & 60 & 1.000 & 1.000 & 1.000 & 1.000 & 1.000 & 1.000\\
 & 80 & 1.000 & 1.000 & 1.000 & 1.000 & 1.000 & 1.000\\
 & 100 & 1.000 & 1.000 & 1.000 & 1.000 & 1.000 & 1.000\\
\midrule
Heavy tail with $5\%$ contamination & 20 & 0.338 & 0.227 & 0.333 & 0.157 & 0.380 & 0.346\\
 & 40 & 0.626 & 0.443 & 0.622 & 0.232 & 0.667 & 0.608\\
 & 60 & 0.821 & 0.690 & 0.822 & 0.321 & 0.831 & 0.748\\
 & 80 & 0.894 & 0.789 & 0.891 & 0.391 & 0.934 & 0.874\\
 & 100 & 0.963 & 0.897 & 0.961 & 0.493 & 0.973 & 0.921\\
\midrule
Five-level discretization with ties & 20 & 0.441 & 0.328 & 0.427 & 0.220 & 0.446 & 0.371\\
 & 40 & 0.784 & 0.636 & 0.787 & 0.320 & 0.716 & 0.592\\
 & 60 & 0.918 & 0.817 & 0.917 & 0.384 & 0.841 & 0.804\\
 & 80 & 0.973 & 0.939 & 0.971 & 0.502 & 0.927 & 0.893\\
 & 100 & 0.996 & 0.978 & 0.996 & 0.600 & 0.979 & 0.947\\
\midrule
Near null-level copula, $.9\vartheta_*$ & 20 & 0.064 & 0.061 & 0.062 & 0.061 & 0.060 & 0.062\\
 & 40 & 0.054 & 0.051 & 0.053 & 0.051 & 0.055 & 0.062\\
 & 60 & 0.062 & 0.056 & 0.062 & 0.052 & 0.058 & 0.051\\
 & 80 & 0.056 & 0.043 & 0.054 & 0.045 & 0.056 & 0.057\\
 & 100 & 0.082 & 0.070 & 0.086 & 0.050 & 0.066 & 0.060\\
\bottomrule
\end{longtable}
\endgroup

The stress results temper the favorable picture given by the original collection. Under the local Gaussian sequence, Rank dCov, $\tau^*$, and the
Lin--Han statistic generally have higher point estimates than the proposed
test. These competitors also have higher estimates for most larger samples
under heavy-tail contamination and five-level discretization. All six procedures remain near the nominal level for the copula close to the
nonzero null-level root of the proposed functional; this neighborhood is
difficult for every method considered and says nothing about broad consistency.  The asymmetric heteroscedastic model is comparatively
easy for all procedures.  Overall, the sensitivity of the proposed test clearly depends on the geometry of the alternative, and a uniformly favorable reading is not warranted.

The decline of the proposed test along the local Gaussian sequence, from
$0.226$ at $n=20$ to $0.140$ at $n=100$, has a structural explanation. By the
proof of Theorem~\ref{thm:asymptotic-null}, the statistic is asymptotically
linear under independence with influence function $\xi(U,V)=2q(U)q(V)$, where
$q(t)=t^2-t+1/6$ is symmetric about $t=1/2$. The score of the Gaussian copula
at $\rho=0$ is $\Phi^{-1}(u)\Phi^{-1}(v)$, which is antisymmetric about $1/2$
in each argument, so its covariance with $\xi$ vanishes:
\[
 \mathbb E\bigl\{\xi(U,V)\Phi^{-1}(U)\Phi^{-1}(V)\bigr\}
 =2\bigl[\mathbb E\{q(U)\Phi^{-1}(U)\}\bigr]^2=0.
\]
By Le Cam's third lemma \cite{vdWWellner1996}, $Z_n$ then has the same
$N(0,1)$ limit along $\rho_n=c/\sqrt n$ as under independence, and the
asymptotic power of the two-sided test against such sequences equals its
level. The same cancellation occurs in the FGM family, whose score
$(1-2u)(1-2v)$ is also antisymmetric; this agrees with the quadratic behavior
$\mathcal S_0(C_\theta)=\theta^2/300$ and with the symmetry
$G(-\rho)=G(\rho)$ in Proposition~\ref{prop:classical-relation}. In contrast,
$\mathcal S_0(C_a)=a/90+O(a^2)$ along the mixture family $C_a$, so the
functional responds at first order in that direction. The proposed test is
therefore not designed for smooth, weak monotone signals of this kind, for
which Rank dCov, $\tau^*$, and the Lin--Han statistic are better suited.

Table~\ref{tab:modern-null} should be read before the power tables.  The 35
empirical sizes of the modern benchmarks range from $0.036$ to $0.058$; those
of the proposed test range from $0.035$ to $0.058$.  All are close
to the nominal level at the simulated resolution, with no systematic
evidence of the liberal behavior observed when the available small-sample
asymptotic or gamma approximations were used in a preliminary calibration
check.

Under the Gaussian linear alternatives in
Table~\ref{tab:modern-linear}, the strongest modern benchmark has slightly
higher estimated power than the proposed test for $\rho=.60,.70$, and $.80$,
while all procedures approach one as the signal increases.  The proposed
test is also highly sensitive to the Student-$t_3$ switching construction.
The proposed test thus performs well under ordinary monotone association, although methods designed for that setting can have higher
estimated power.

The hidden nonlinear results in Table~\ref{tab:modern-hidden} are more
geometry dependent. Canonical raw dCov, Rank HSIC, and Rank MGC are especially
competitive for the Gaussian-mixture alternatives; raw dCov substantially
improves on its rank-transformed counterpart in several of these scale-mixture
settings. In contrast, raw dCov has rejection probabilities close to the
nominal level for the conditioned annuli, where the proposed test has the
largest estimate at every reported sample size. The proposed test remains
competitive in the Gaussian mixtures, but no longer has the largest estimate
throughout the $(.25,.25)$ case once canonical raw dCov is included.
Table~\ref{tab:modern-visible} shows the same
complementarity: the proposed test performs strongly for the balanced
signed-normal mixture and has the largest estimate at every sample size for
the prespecified Diamond and restricted-uniform models.  For the exploratory
$-40^\circ$ Diamond model in
Table~\ref{tab:modern-diamond-exploratory}, it likewise has the largest
estimate throughout; its exploratory status and exclusion from the aggregate
summaries are documented with the original comparison above.

The added Lin--Han statistic is especially strong for the Gaussian linear,
Student-$t_3$ switching, several Gaussian-mixture, and signed-normal models.
Conversely, its estimates are low for the annuli and Diamond configurations,
where its directional nearest-neighbor target and the proposed quadrant
functional emphasize different geometries. This contrast is one more reason not to choose competitors only from families that favor the proposed statistic.

The words ``largest'' and ``higher'' in the preceding paragraphs compare
point estimates only.  They are not inferential claims about pairwise power
differences.  The proposed-test columns and several benchmark
columns were produced in separate Monte Carlo runs rather than through a
common-random-number, paired design.  Consequently, the retained aggregate
outputs support marginal binomial Monte Carlo standard errors, but not paired
confidence intervals for method differences.  We did not perform post hoc
size adjustment or simultaneous inference over the many scenario--size--method
comparisons.  Such comparisons require a separately prespecified experiment;
here the evidence is descriptive, and its limits are set by the null-size tables, the model-specific estimates, and the reported Monte Carlo precision.

Each method brings something different to these comparisons: canonical raw dCov, Rank HSIC, and Rank MGC are powerful general-purpose competitors,
while Rank dCov, $\tau^*$, $\xi$, and $\xi_{n,M}^{\pm}$ offer different sensitivity profiles and
theoretical properties. In particular, the population version of $\tau^*$
identifies independence for the continuous distributions considered here,
whereas the proposed functional does not; lower simulated power of $\tau^*$
in a particular finite-sample scenario does not weaken its omnibus
consistency guarantee. What the evidence supports is a geometry-specific advantage
of the proposed test in several symmetric or support-driven alternatives,
not universal superiority. Differences of one or two Monte
Carlo standard errors should not be treated as stable rankings, and no formal
multiple-comparison claim is made. The Lin--Han column was added after the
competitor-selection audit and is therefore a sensitivity comparison rather
than part of the original prespecified benchmark set. Its tuning sequence
$M=\lfloor\sqrt n\rfloor$ was fixed before the added runs and was not selected
from the observed rejection probabilities.

\section{Large-sample simulation study with asymptotic calibration of the proposed test}
\label{sec:simulation-intermediate}

This section complements the permutation-calibrated finite-sample experiment
in Section~\ref{sec:simulation} by examining larger sample sizes under a
common simulation design
and calibrating the proposed test using its asymptotic null distribution. The
same prespecified collection of dependence structures is considered: the
independence model and the linear, hidden nonlinear, and visible nonlinear
alternatives. For every model and each
$n\in\{200,400,600,800,1000\}$, rejection probabilities were estimated from
$B=5000$ independent Monte Carlo replications at nominal level $\alpha=0.05$
using random-number seed 12340777. The exploratory Diamond model with rotation
angle $-40^\circ$ is reported separately, as in
Section~\ref{sec:simulation}. With $B=5000$, the
Monte Carlo standard error of an estimated rejection probability is at most
$1/(2\sqrt{5000})\simeq0.0071$. For the empirical-copula and MIC procedures,
this binomial standard error is conditional on their fixed Monte Carlo null
references; it does not include the additional calibration uncertainty from
estimating each reference with $G=1000$ simulations. Their entries should
therefore be interpreted together with the empirical null sizes reported
below.

The comparison includes seven procedures selected for the scope of this
larger-sample experiment: Pearson's correlation
test, Kendall's and Spearman's rank-correlation tests, the empirical-copula
Cram\'er--von Mises test, Hoeffding's $D$ test, MIC, and the proposed test.
All seven procedures were resimulated for every scenario and sample size; the
empirical-copula and MIC null-reference distributions were each based on
$G=1000$ simulations. The longest-increasing-subsequence procedures $L_n$,
$JL_n$, and $JLM_n$, as well as HHG, were not run in this experiment. The
historical workflow did not retain wall-clock times, peak-memory measurements,
a maximum allowed runtime, failed-attempt logs, or a documented optimization
protocol for these omissions. We therefore treat their omission as a declared scope
decision. It is not evidence that these methods are infeasible or slower, and
it should not be read as zero power or as evidence against them. The complete
small-sample comparison remains available in Section~\ref{sec:simulation}.

For the proposed procedure, every Monte Carlo sample is calibrated using the
asymptotic null distribution established in
Theorem~\ref{thm:asymptotic-null}. Specifically, with
\[
 Z_n=90\sqrt{n}\bigl(\mathbb{S}_n^{\mathbf X}-\mu_n\bigr),
 \qquad
 \mu_n=\frac{m_n-2}{36(m_n-1)},
 \]
the null hypothesis is rejected when $|Z_n|>z_{0.975}=1.959964$. Thus, the
entries in the proposed-test column are direct Monte Carlo estimates of
rejection probabilities obtained with the standard-normal critical value;
they use neither permutation calibration nor an empirical null-reference
sample. The benchmark procedures use their standard calibrations. The independence table should therefore be examined first, because it quantifies the
finite-sample size of each procedure and provides the reference needed to
interpret rejection probabilities under the alternatives.

The experiment assesses large-sample behavior and complements, rather than
replaces, the main finite-sample comparison. The data-generating mechanisms are
exactly those defined in Section~\ref{sec:simulation}, and the subsections
below retain the same classification.

\subsection{Independence structure}

\begin{table}[H]
\centering
\caption{Empirical significance level under independence ($B=5000$).}
\label{tab:review-null}
\resizebox{\textwidth}{!}{%
\begin{tabular}{rccccccc}
\toprule
$n$ & \scriptsize Pearson $r$ & \scriptsize Kendall $\tau$ & \scriptsize Spearman $\rho_S$ & \scriptsize Copula CvM & \scriptsize Hoeffding $D$ & \scriptsize MIC & \scriptsize Proposed (asymptotic)
\\
\midrule
200 & 0.050 & 0.051 & 0.053 & 0.053 & 0.055 & 0.053 & 0.067\\
400 & 0.052 & 0.056 & 0.056 & 0.050 & 0.056 & 0.049 & 0.056\\
600 & 0.049 & 0.048 & 0.049 & 0.047 & 0.053 & 0.058 & 0.056\\
800 & 0.052 & 0.048 & 0.047 & 0.044 & 0.048 & 0.054 & 0.046\\
1000 & 0.044 & 0.043 & 0.043 & 0.044 & 0.047 & 0.055 & 0.056\\
\bottomrule
\end{tabular}}
\end{table}

\subsection{Linear dependence structures}

\begin{table}[H]
\centering
\caption{Empirical power: bivariate normal, $\rho=0.60$ ($B=5000$).}
\label{tab:review-normal-0.60}
\resizebox{\textwidth}{!}{%
\begin{tabular}{rccccccc}
\toprule
$n$ & \scriptsize Pearson $r$ & \scriptsize Kendall $\tau$ & \scriptsize Spearman $\rho_S$ & \scriptsize Copula CvM & \scriptsize Hoeffding $D$ & \scriptsize MIC & \scriptsize Proposed (asymptotic)
\\
\midrule
200 & 1.000 & 1.000 & 1.000 & 1.000 & 1.000 & 1.000 & 1.000\\
400 & 1.000 & 1.000 & 1.000 & 1.000 & 1.000 & 1.000 & 1.000\\
600 & 1.000 & 1.000 & 1.000 & 1.000 & 1.000 & 1.000 & 1.000\\
800 & 1.000 & 1.000 & 1.000 & 1.000 & 1.000 & 1.000 & 1.000\\
1000 & 1.000 & 1.000 & 1.000 & 1.000 & 1.000 & 1.000 & 1.000\\
\bottomrule
\end{tabular}}
\end{table}

\begin{table}[H]
\centering
\caption{Empirical power: bivariate normal, $\rho=0.70$ ($B=5000$).}
\label{tab:review-normal-0.70}
\resizebox{\textwidth}{!}{%
\begin{tabular}{rccccccc}
\toprule
$n$ & \scriptsize Pearson $r$ & \scriptsize Kendall $\tau$ & \scriptsize Spearman $\rho_S$ & \scriptsize Copula CvM & \scriptsize Hoeffding $D$ & \scriptsize MIC & \scriptsize Proposed (asymptotic)
\\
\midrule
200 & 1.000 & 1.000 & 1.000 & 1.000 & 1.000 & 1.000 & 1.000\\
400 & 1.000 & 1.000 & 1.000 & 1.000 & 1.000 & 1.000 & 1.000\\
600 & 1.000 & 1.000 & 1.000 & 1.000 & 1.000 & 1.000 & 1.000\\
800 & 1.000 & 1.000 & 1.000 & 1.000 & 1.000 & 1.000 & 1.000\\
1000 & 1.000 & 1.000 & 1.000 & 1.000 & 1.000 & 1.000 & 1.000\\
\bottomrule
\end{tabular}}
\end{table}

\begin{table}[H]
\centering
\caption{Empirical power: bivariate normal, $\rho=0.80$ ($B=5000$).}
\label{tab:review-normal-0.80}
\resizebox{\textwidth}{!}{%
\begin{tabular}{rccccccc}
\toprule
$n$ & \scriptsize Pearson $r$ & \scriptsize Kendall $\tau$ & \scriptsize Spearman $\rho_S$ & \scriptsize Copula CvM & \scriptsize Hoeffding $D$ & \scriptsize MIC & \scriptsize Proposed (asymptotic)
\\
\midrule
200 & 1.000 & 1.000 & 1.000 & 1.000 & 1.000 & 1.000 & 1.000\\
400 & 1.000 & 1.000 & 1.000 & 1.000 & 1.000 & 1.000 & 1.000\\
600 & 1.000 & 1.000 & 1.000 & 1.000 & 1.000 & 1.000 & 1.000\\
800 & 1.000 & 1.000 & 1.000 & 1.000 & 1.000 & 1.000 & 1.000\\
1000 & 1.000 & 1.000 & 1.000 & 1.000 & 1.000 & 1.000 & 1.000\\
\bottomrule
\end{tabular}}
\end{table}

\begin{table}[H]
\centering
\caption{Empirical power: bivariate normal, $\rho=0.90$ ($B=5000$).}
\label{tab:review-normal-0.90}
\resizebox{\textwidth}{!}{%
\begin{tabular}{rccccccc}
\toprule
$n$ & \scriptsize Pearson $r$ & \scriptsize Kendall $\tau$ & \scriptsize Spearman $\rho_S$ & \scriptsize Copula CvM & \scriptsize Hoeffding $D$ & \scriptsize MIC & \scriptsize Proposed (asymptotic)
\\
\midrule
200 & 1.000 & 1.000 & 1.000 & 1.000 & 1.000 & 1.000 & 1.000\\
400 & 1.000 & 1.000 & 1.000 & 1.000 & 1.000 & 1.000 & 1.000\\
600 & 1.000 & 1.000 & 1.000 & 1.000 & 1.000 & 1.000 & 1.000\\
800 & 1.000 & 1.000 & 1.000 & 1.000 & 1.000 & 1.000 & 1.000\\
1000 & 1.000 & 1.000 & 1.000 & 1.000 & 1.000 & 1.000 & 1.000\\
\bottomrule
\end{tabular}}
\end{table}

\begin{table}[H]
\centering
\caption{Empirical power: Student-$t_3$ mixture, $\rho=0.60$ ($B=5000$).}
\label{tab:review-t-switch}
\resizebox{\textwidth}{!}{%
\begin{tabular}{rccccccc}
\toprule
$n$ & \scriptsize Pearson $r$ & \scriptsize Kendall $\tau$ & \scriptsize Spearman $\rho_S$ & \scriptsize Copula CvM & \scriptsize Hoeffding $D$ & \scriptsize MIC & \scriptsize Proposed (asymptotic)
\\
\midrule
200 & 0.999 & 1.000 & 1.000 & 1.000 & 1.000 & 1.000 & 1.000\\
400 & 1.000 & 1.000 & 1.000 & 1.000 & 1.000 & 1.000 & 1.000\\
600 & 1.000 & 1.000 & 1.000 & 1.000 & 1.000 & 1.000 & 1.000\\
800 & 1.000 & 1.000 & 1.000 & 1.000 & 1.000 & 1.000 & 1.000\\
1000 & 1.000 & 1.000 & 1.000 & 1.000 & 1.000 & 1.000 & 1.000\\
\bottomrule
\end{tabular}}
\end{table}

\subsection{Nonlinear dependence structures}

\subsubsection{Hidden nonlinear dependence structures}

\begin{table}[H]
\centering
\caption{Empirical power: Gaussian mixture, $(\omega,\rho)=(.25,.25)$ ($B=5000$).}
\label{tab:review-hidden-0.25-0.25}
\resizebox{\textwidth}{!}{%
\begin{tabular}{rccccccc}
\toprule
$n$ & \scriptsize Pearson $r$ & \scriptsize Kendall $\tau$ & \scriptsize Spearman $\rho_S$ & \scriptsize Copula CvM & \scriptsize Hoeffding $D$ & \scriptsize MIC & \scriptsize Proposed (asymptotic)
\\
\midrule
200 & 0.313 & 0.498 & 0.388 & 0.785 & 0.753 & 0.325 & 1.000\\
400 & 0.309 & 0.731 & 0.596 & 0.998 & 0.991 & 0.777 & 1.000\\
600 & 0.305 & 0.862 & 0.746 & 1.000 & 1.000 & 0.966 & 1.000\\
800 & 0.311 & 0.936 & 0.846 & 1.000 & 1.000 & 0.998 & 1.000\\
1000 & 0.314 & 0.968 & 0.910 & 1.000 & 1.000 & 1.000 & 1.000\\
\bottomrule
\end{tabular}}
\end{table}

\begin{table}[H]
\centering
\caption{Empirical power: Gaussian mixture, $(\omega,\rho)=(.50,.50)$ ($B=5000$).}
\label{tab:review-hidden-0.50-0.50}
\resizebox{\textwidth}{!}{%
\begin{tabular}{rccccccc}
\toprule
$n$ & \scriptsize Pearson $r$ & \scriptsize Kendall $\tau$ & \scriptsize Spearman $\rho_S$ & \scriptsize Copula CvM & \scriptsize Hoeffding $D$ & \scriptsize MIC & \scriptsize Proposed (asymptotic)
\\
\midrule
200 & 0.159 & 0.463 & 0.269 & 0.991 & 0.956 & 0.709 & 1.000\\
400 & 0.167 & 0.676 & 0.397 & 1.000 & 1.000 & 0.986 & 1.000\\
600 & 0.165 & 0.813 & 0.521 & 1.000 & 1.000 & 0.999 & 1.000\\
800 & 0.170 & 0.898 & 0.621 & 1.000 & 1.000 & 1.000 & 1.000\\
1000 & 0.165 & 0.945 & 0.702 & 1.000 & 1.000 & 1.000 & 1.000\\
\bottomrule
\end{tabular}}
\end{table}

\begin{table}[H]
\centering
\caption{Empirical power: Gaussian mixture, $(\omega,\rho)=(.75,.75)$ ($B=5000$).}
\label{tab:review-hidden-0.75-0.75}
\resizebox{\textwidth}{!}{%
\begin{tabular}{rccccccc}
\toprule
$n$ & \scriptsize Pearson $r$ & \scriptsize Kendall $\tau$ & \scriptsize Spearman $\rho_S$ & \scriptsize Copula CvM & \scriptsize Hoeffding $D$ & \scriptsize MIC & \scriptsize Proposed (asymptotic)
\\
\midrule
200 & 0.085 & 0.169 & 0.101 & 0.504 & 0.646 & 0.555 & 0.995\\
400 & 0.095 & 0.247 & 0.123 & 0.977 & 0.987 & 0.908 & 1.000\\
600 & 0.086 & 0.311 & 0.133 & 1.000 & 1.000 & 0.991 & 1.000\\
800 & 0.089 & 0.362 & 0.140 & 1.000 & 1.000 & 1.000 & 1.000\\
1000 & 0.085 & 0.432 & 0.165 & 1.000 & 1.000 & 1.000 & 1.000\\
\bottomrule
\end{tabular}}
\end{table}

\begin{table}[H]
\centering
\caption{Empirical power: Gaussian mixture, $(\omega,\rho)=(.50,.75)$ ($B=5000$).}
\label{tab:review-hidden-0.50-0.75}
\resizebox{\textwidth}{!}{%
\begin{tabular}{rccccccc}
\toprule
$n$ & \scriptsize Pearson $r$ & \scriptsize Kendall $\tau$ & \scriptsize Spearman $\rho_S$ & \scriptsize Copula CvM & \scriptsize Hoeffding $D$ & \scriptsize MIC & \scriptsize Proposed (asymptotic)
\\
\midrule
200 & 0.159 & 0.765 & 0.443 & 1.000 & 0.999 & 0.993 & 1.000\\
400 & 0.164 & 0.948 & 0.674 & 1.000 & 1.000 & 1.000 & 1.000\\
600 & 0.160 & 0.990 & 0.820 & 1.000 & 1.000 & 1.000 & 1.000\\
800 & 0.173 & 0.999 & 0.896 & 1.000 & 1.000 & 1.000 & 1.000\\
1000 & 0.173 & 1.000 & 0.949 & 1.000 & 1.000 & 1.000 & 1.000\\
\bottomrule
\end{tabular}}
\end{table}

\begin{table}[H]
\centering
\caption{Empirical power: conditioned annulus, $p=.15$ ($B=5000$).}
\label{tab:review-annulus-0.15}
\resizebox{\textwidth}{!}{%
\begin{tabular}{rccccccc}
\toprule
$n$ & \scriptsize Pearson $r$ & \scriptsize Kendall $\tau$ & \scriptsize Spearman $\rho_S$ & \scriptsize Copula CvM & \scriptsize Hoeffding $D$ & \scriptsize MIC & \scriptsize Proposed (asymptotic)
\\
\midrule
200 & 0.016 & 0.012 & 0.022 & 0.094 & 0.092 & 0.061 & 1.000\\
400 & 0.014 & 0.010 & 0.020 & 0.234 & 0.374 & 0.056 & 1.000\\
600 & 0.016 & 0.011 & 0.022 & 0.612 & 0.812 & 0.061 & 1.000\\
800 & 0.013 & 0.010 & 0.018 & 0.906 & 0.980 & 0.054 & 1.000\\
1000 & 0.016 & 0.010 & 0.022 & 0.994 & 1.000 & 0.052 & 1.000\\
\bottomrule
\end{tabular}}
\end{table}

\begin{table}[H]
\centering
\caption{Empirical power: conditioned annulus, $p=.20$ ($B=5000$).}
\label{tab:review-annulus-0.20}
\resizebox{\textwidth}{!}{%
\begin{tabular}{rccccccc}
\toprule
$n$ & \scriptsize Pearson $r$ & \scriptsize Kendall $\tau$ & \scriptsize Spearman $\rho_S$ & \scriptsize Copula CvM & \scriptsize Hoeffding $D$ & \scriptsize MIC & \scriptsize Proposed (asymptotic)
\\
\midrule
200 & 0.014 & 0.008 & 0.018 & 0.111 & 0.129 & 0.055 & 1.000\\
400 & 0.014 & 0.007 & 0.018 & 0.387 & 0.586 & 0.052 & 1.000\\
600 & 0.018 & 0.009 & 0.020 & 0.845 & 0.953 & 0.066 & 1.000\\
800 & 0.017 & 0.009 & 0.021 & 0.992 & 0.999 & 0.060 & 1.000\\
1000 & 0.013 & 0.007 & 0.018 & 1.000 & 1.000 & 0.060 & 1.000\\
\bottomrule
\end{tabular}}
\end{table}

\begin{table}[H]
\centering
\caption{Empirical power: conditioned annulus, $p=.30$ ($B=5000$).}
\label{tab:review-annulus-0.30}
\resizebox{\textwidth}{!}{%
\begin{tabular}{rccccccc}
\toprule
$n$ & \scriptsize Pearson $r$ & \scriptsize Kendall $\tau$ & \scriptsize Spearman $\rho_S$ & \scriptsize Copula CvM & \scriptsize Hoeffding $D$ & \scriptsize MIC & \scriptsize Proposed (asymptotic)
\\
\midrule
200 & 0.011 & 0.003 & 0.012 & 0.258 & 0.346 & 0.089 & 1.000\\
400 & 0.012 & 0.004 & 0.013 & 0.911 & 0.979 & 0.236 & 1.000\\
600 & 0.011 & 0.004 & 0.013 & 1.000 & 1.000 & 0.526 & 1.000\\
800 & 0.012 & 0.004 & 0.013 & 1.000 & 1.000 & 0.860 & 1.000\\
1000 & 0.011 & 0.004 & 0.012 & 1.000 & 1.000 & 0.974 & 1.000\\
\bottomrule
\end{tabular}}
\end{table}

\subsubsection{Visible nonlinear dependence structures}

\begin{table}[H]
\centering
\caption{Empirical power: balanced two-component Gaussian $\pm.90$ design with fixed component counts ($B=5000$).}
\label{tab:review-signed-normal}
\resizebox{\textwidth}{!}{%
\begin{tabular}{rccccccc}
\toprule
$n$ & \scriptsize Pearson $r$ & \scriptsize Kendall $\tau$ & \scriptsize Spearman $\rho_S$ & \scriptsize Copula CvM & \scriptsize Hoeffding $D$ & \scriptsize MIC & \scriptsize Proposed (asymptotic)
\\
\midrule
200 & 0.139 & 0.036 & 0.024 & 0.997 & 0.993 & 0.804 & 1.000\\
400 & 0.148 & 0.042 & 0.030 & 1.000 & 1.000 & 0.999 & 1.000\\
600 & 0.145 & 0.041 & 0.026 & 1.000 & 1.000 & 1.000 & 1.000\\
800 & 0.144 & 0.043 & 0.031 & 1.000 & 1.000 & 1.000 & 1.000\\
1000 & 0.133 & 0.041 & 0.027 & 1.000 & 1.000 & 1.000 & 1.000\\
\bottomrule
\end{tabular}}
\end{table}

\begin{table}[H]
\centering
\caption{Empirical power: Diamond model, $\theta=-45^\circ$ ($B=5000$).}
\label{tab:review-diamond}
\resizebox{\textwidth}{!}{%
\begin{tabular}{rccccccc}
\toprule
$n$ & \scriptsize Pearson $r$ & \scriptsize Kendall $\tau$ & \scriptsize Spearman $\rho_S$ & \scriptsize Copula CvM & \scriptsize Hoeffding $D$ & \scriptsize MIC & \scriptsize Proposed (asymptotic)
\\
\midrule
200 & 0.002 & 0.003 & 0.011 & 0.261 & 0.558 & 0.075 & 1.000\\
400 & 0.001 & 0.001 & 0.009 & 0.925 & 0.998 & 0.111 & 1.000\\
600 & 0.002 & 0.002 & 0.013 & 1.000 & 1.000 & 0.221 & 1.000\\
800 & 0.002 & 0.002 & 0.010 & 1.000 & 1.000 & 0.468 & 1.000\\
1000 & 0.003 & 0.003 & 0.010 & 1.000 & 1.000 & 0.729 & 1.000\\
\bottomrule
\end{tabular}}
\end{table}

\begin{table}[H]
\centering
\caption{Empirical power: restricted-uniform model ($B=5000$).}
\label{tab:review-restricted}
\resizebox{\textwidth}{!}{%
\begin{tabular}{rccccccc}
\toprule
$n$ & \scriptsize Pearson $r$ & \scriptsize Kendall $\tau$ & \scriptsize Spearman $\rho_S$ & \scriptsize Copula CvM & \scriptsize Hoeffding $D$ & \scriptsize MIC & \scriptsize Proposed (asymptotic)
\\
\midrule
200 & 0.324 & 0.335 & 0.302 & 0.462 & 0.491 & 0.220 & 0.987\\
400 & 0.552 & 0.559 & 0.510 & 0.811 & 0.845 & 0.366 & 1.000\\
600 & 0.712 & 0.712 & 0.672 & 0.973 & 0.980 & 0.528 & 1.000\\
800 & 0.819 & 0.814 & 0.780 & 0.999 & 0.999 & 0.646 & 1.000\\
1000 & 0.880 & 0.878 & 0.854 & 1.000 & 1.000 & 0.756 & 1.000\\
\bottomrule
\end{tabular}}
\end{table}

\begin{table}[H]
\centering
\caption{Empirical power: exploratory Diamond model, $\theta=-40^\circ$ ($B=5000$).}
\label{tab:review-diamond-40}
\resizebox{\textwidth}{!}{%
\begin{tabular}{rccccccc}
\toprule
$n$ & \scriptsize Pearson $r$ & \scriptsize Kendall $\tau$ & \scriptsize Spearman $\rho_S$ & \scriptsize Copula CvM & \scriptsize Hoeffding $D$ & \scriptsize MIC & \scriptsize Proposed (asymptotic)
\\
\midrule
200 & 0.003 & 0.002 & 0.011 & 0.322 & 0.590 & 0.129 & 1.000\\
400 & 0.003 & 0.004 & 0.014 & 0.947 & 0.998 & 0.221 & 1.000\\
600 & 0.003 & 0.003 & 0.013 & 1.000 & 1.000 & 0.356 & 1.000\\
800 & 0.002 & 0.002 & 0.012 & 1.000 & 1.000 & 0.566 & 1.000\\
1000 & 0.003 & 0.003 & 0.010 & 1.000 & 1.000 & 0.755 & 1.000\\
\bottomrule
\end{tabular}}
\end{table}

Again, we begin with the independence results.  Let $\widehat\alpha_n^{\mathrm{asy}}$ denote the Monte Carlo rejection
proportion of the asymptotically calibrated proposed test under the null.  For
$n=200,400,600,800,$ and $1000$, respectively,
\[
 \widehat\alpha_n^{\mathrm{asy}}
 =0.0668,\ 0.0564,\ 0.0560,\ 0.0460,\ 0.0560,
\]
with estimated Monte Carlo standard errors $0.0035$, $0.0033$, $0.0033$,
$0.0030$, and $0.0033$.  The value at $n=200$ therefore indicates appreciable
liberal distortion relative to the nominal level $0.05$, whereas the departure
at $n=400$ is much smaller.  From $n=600$ onward, the observed deviations are
within approximately two Monte Carlo standard errors of $0.05$.  The other six
procedures have empirical sizes between $0.043$ and $0.058$ over the reported
sample sizes.  This pattern agrees with the diagnostics in
Section~\ref{sec:asymptotic-null}: the normal limit is valid, but its
finite-sample approximation remains imperfect at the lower end of the range.
At $n=200$, the proposed test's rejection probabilities are therefore not
size-matched to those of correctly sized procedures.

With this caveat about calibration in mind, the proposed test detects all of
the alternatives considered with high probability.  Its estimated rejection
probability is at least $0.9866$ in every reported alternative and is $1.000$,
to the resolution of $B=5000$ replications, throughout the linear family.
Excluding the exploratory Diamond model with angle $-40^\circ$, the
prespecified design contains $15\times5=75$ alternative--sample-size combinations.  The near-unit rejection probabilities show that the
prespecified alternatives are readily detected once $n\geq200$; they do not
provide a finely resolved ranking of procedures.  In particular, differences
such as $0.999$ versus $1.000$ are practically negligible at this Monte Carlo
resolution and are dominated by ceiling effects.

The model-specific pattern is more informative than an aggregate average.
Pearson's test is highly effective for linear association but can have little
sensitivity to symmetric dependence when covariance cancels.  Kendall's
$\tau$ and Spearman's $\rho_S$ respond to monotone association, including
nonlinear monotone relationships, but they are not omnibus tests of
independence and may lose power under nonmonotone or reflection-symmetric
alternatives.  By contrast, the empirical-copula Cram\'er--von Mises test,
Hoeffding's $D$, MIC, and the proposed statistic exhibit broader sensitivity
across the nonlinear families considered here.  Retaining the three
correlation-based procedures in every table is therefore useful for displaying
their expected strengths and limitations, not for treating them as general
tests against all forms of dependence.

This large-sample comparison is intentionally restricted to seven procedures
for all scenarios with $B=5000$ and $n\leq1000$. The absence of $L_n$, $JL_n$,
$JLM_n$, and HHG does not mean zero power, and it is no evidence of
inferiority or of computational impracticality. Because no auditable timing or
resource log survives, we make no quantitative runtime or memory comparison
based on their omission. The
broader finite-sample comparison, including these methods, is reported in
Section~\ref{sec:simulation}.  The present experiment supports
the practical large-sample calibration and high rejection probabilities of
the proposed test within its declared design.

\section{Application to gene-expression association}
\label{sec:genetic-application}

We illustrate the proposed test in a gene-coexpression analysis of the public
breast-cancer microarray study GSE2034. The data consist of Affymetrix
HG-U133A expression profiles from 286 lymph-node-negative primary breast
tumors collected by Wang et al.~\cite{Wang2005GSE2034}. The purpose of this
application is methodological: it examines whether the statistic detects
dependence between expression profiles across tumors. Such dependence may
reflect shared transcriptional programs, copy-number alterations, or tumor
subtype composition; it does not by itself establish direct regulation or a
causal interaction between two genes.

\subsection{Genes and analysis protocol}

We prespecified ten genes from three established areas of breast cancer
biology. The luminal and hormone-receptor group contains $ESR1$, $GATA3$,
$FOXA1$, and $PGR$; the HER2 amplicon contains $ERBB2$ and $GRB7$; and the
proliferation group contains $MKI67$, $CCNB1$, $BIRC5$, and $AURKA$.
These groupings are consistent with expression-based breast-cancer subtyping
and previous studies of the ERBB2 amplicon and proliferation markers
\cite{Parker2009PAM50,Stein1994GRB7,Rangel2020Proliferation}. When a gene was
represented by more than one GPL96 probe set, we selected the probe with the
largest interquartile range, without using any pairwise association measure.
The rule therefore avoids selecting probes by the pairwise test outcome, but it
systematically favors more variable probe sets.  Eligibility was determined
from the deposited GPL96 gene-symbol annotation; we did not independently
filter probes for transcript-level uniqueness, cross-hybridization, or updated
sequence remapping.  Gene-symbol agreement therefore should not be read as a
guarantee of biological specificity.  The reported permutation $p$-values are
conditional on the selected probes and do not incorporate probe-selection
uncertainty.
This is a deliberately biology-informed and association-enriched panel, not a
random or outcome-blind sample of genes.  It is useful for illustrating the
statistic on expected coexpression patterns, but it cannot estimate
genome-wide discovery sensitivity, specificity, or false-positive frequency.
In particular, $ERBB2$--$GRB7$ was included as an expected positive-control
relationship rather than as a candidate novel discovery.

All $\binom{10}{2}=45$ gene pairs were tested. For each pair, we report the
null-centered statistic
\[
\widetilde{\mathbb S}_n^{\mathbf X}
=\mathbb S_n^{\mathbf X}-\mu_n,
\qquad n=286,
\]
and a two-sided Monte Carlo rank-null $p$-value based on a common reference of
$B=100{,}000$ independent uniform rank permutations and seed 2147483647. For
each pair, the value was calculated as $(1+b)/(B+1)$, where $b$ is the number
of reference statistics at least as extreme as the observed absolute centered
statistic. Under continuous independence, the relative rank permutation is
uniform, so this reference has the exact unconditional rank-null law. It is
reused across the 45 pairs and is not a separate conditional permutation
sample for each pair. The finite precision of the GEO
matrix creates tied expression values. Among the selected probes, nine genes
had at most 10 observations in tie groups; $PGR$ had 76 such
observations distributed over 34 tie groups, with maximum multiplicity 4. We
therefore used a
prespecified randomized tie-breaking rule applied independently to each gene,
with the reported seed used to make the resulting ranks reproducible. These
ranks were then held fixed throughout the permutation analysis. The theoretical
results in the preceding sections assume continuous margins and therefore do
not directly cover tied observations; randomized tie-breaking is a practical
extension of the procedure rather than a formal consequence of those results.

Benjamini--Hochberg (BH) adjustment~\cite{BenjaminiHochberg1995} was applied jointly to the 45 permutation
$p$-values. Because pairs share genes, these tests are dependent, and the
positive-dependence condition sufficient for formal BH false-discovery-rate
control has not been established for this design. We therefore treat the BH
count as descriptive and additionally applied the more conservative
Benjamini--Yekutieli (BY) adjustment, which controls the false discovery rate
under arbitrary dependence~\cite{benjamini2001control}. Pearson's $r$ and Spearman's $\rho_S$ are included as descriptive
comparators, not as replacements for the permutation test. The complete
analysis, including the downloaded accession files and executable code, is
provided in the \texttt{application\_genetics} directory.

We assessed sensitivity to the randomized tie-breaking by repeating the complete
ranking and testing step with 20 consecutive tie-breaking seeds beginning at
2147483647, while retaining the same common reference of 100{,}000 rank
permutations.
The number of pairs with a Benjamini--Hochberg-adjusted $p$-value below $0.05$ was
33 for 19 seeds and 32 for one seed. Only the borderline $PGR$--$ERBB2$ pair
changed classification: its adjusted value ranged from $0.0427$ to $0.0502$.
All representative within-group pairs in Table~\ref{tab:gene-application}
retained the same conclusion. Thus the main qualitative findings are robust
to the examined tie resolutions, while borderline pairs remain sensitive to
the tie-breaking rule. A formal treatment of ties
remains a topic for future work.

We conducted two further sensitivity checks.  First, for every gene with more
than one GPL96 probe set, we replaced the selected largest-IQR probe by the
second-largest-IQR probe; genes having only one annotated probe were left
unchanged.  Under this deliberately less variable probe panel, 25 of 45 pairs
remained below $0.05$ after BH adjustment and 24 remained below $0.05$ after
BY adjustment, compared with 33 and 30 in the primary panel.  Thus the total
discovery count is partly probe-dependent.  Nevertheless, all six
representative within-group pairs reported below remained significant under
BY, each with adjusted value below $1.1\times10^{-4}$.  Second, we formed 100
negative-control panels by independently permuting each selected gene across
the 286 tumors before testing all 45 pairs.  The mean number of unadjusted
$p$-values below $0.05$ was 2.11.  Only four panels contained any BH discovery
and only two contained any BY discovery, with at most one adjusted discovery
in either case.  These are computational null controls for the analysis
pipeline, not externally validated biological negative-control genes.
They test implementation and calibration under an artificial
null; they do not remove the biological selection bias of the ten-gene panel.

The deposited GSE2034 series matrix supplies sample identifiers and a binary
bone-relapse characteristic but no molecular-subtype, receptor-status, grade,
or copy-number fields with which to perform a covariate-adjusted analysis.  Subtype adjustment therefore cannot be reconstructed from the
public files used here.  This data limitation is why the unadjusted pairwise
findings are interpreted as screening results rather than direct biological
relationships.

This is a single historical microarray cohort restricted to
lymph-node-negative tumors and measured on the Affymetrix HG-U133A/GPL96
platform.  The deposited series matrix used here does not provide batch
identifiers or the clinical and molecular variables needed to separate
platform, processing, cohort-composition, and subtype effects.  No independent
cohort or second expression platform was analyzed.  Consequently, neither the
individual associations nor the discovery counts should be generalized to
other breast-cancer populations, contemporary RNA-sequencing data, or other
laboratory and preprocessing workflows without external replication.

\subsection{Results}

Table~\ref{tab:gene-application} reports representative pairs. The largest
centered contrasts occur within biologically coherent groups. In particular,
$BIRC5$--$AURKA$, $CCNB1$--$AURKA$, and $MKI67$--$CCNB1$ belong to the
proliferation group, whereas $ESR1$--$GATA3$ and $GATA3$--$FOXA1$ represent
luminal expression.
The $ERBB2$--$GRB7$ expression association is also detected. Stein et
al.~\cite{Stein1994GRB7} reported amplification of $GRB7$ in concert with
$HER2/ERBB2$ in several breast-cancer cell lines and overexpression of $GRB7$
in cell lines and breast tumors. Our result is consistent with this established amplicon biology, but it does not by itself demonstrate
copy-number co-amplification. Each of these six representative within-group pairs has
a Benjamini--Hochberg-adjusted permutation $p$-value below
$2.1\times10^{-5}$.

Across all 45 tested pairs, 33 have Benjamini--Hochberg-adjusted permutation
$p$-values below $0.05$, whereas 30 remain below $0.05$ under the BY
adjustment. The three BH-only pairs are $FOXA1$--$CCNB1$, $PGR$--$MKI67$,
and $PGR$--$ERBB2$. All six representative within-group pairs in
Table~\ref{tab:gene-application} remain significant under BY. The BH count is
descriptive of the targeted panel; it is not a count of direct regulatory interactions:
shared tumor subtype, copy-number state, and other unadjusted covariates can
induce association between expression profiles.

\begin{table}[H]
\centering
\caption{Representative gene-expression associations in GSE2034
($n=286$). Here $\widetilde S=\mathbb S_n^{\mathbf X}-\mu_n$,
$p_{\rm perm}$ is the two-sided Monte Carlo rank-null $p$-value based on a
common reference of $B=100{,}000$ permutations, and $q_{\rm BH}$ is its Benjamini--Hochberg
adjustment over all 45 tested pairs. Values reported as $<10^{-5}$ attained
the minimum Monte Carlo resolution $1/(B+1)$.}
\label{tab:gene-application}
\small
\begin{tabular}{llrrrr}
\toprule
Gene 1 & Gene 2 & $\widetilde S$ & $p_{\rm perm}$ & $q_{\rm BH}$ & $\rho_S$\\
\midrule
$BIRC5$ & $AURKA$ & 0.03175 & $<10^{-5}$ & $<2.1\times10^{-5}$ & 0.799\\
$ESR1$  & $GATA3$ & 0.03000 & $<10^{-5}$ & $<2.1\times10^{-5}$ & 0.764\\
$GATA3$ & $FOXA1$ & 0.02920 & $<10^{-5}$ & $<2.1\times10^{-5}$ & 0.749\\
$CCNB1$ & $AURKA$ & 0.02598 & $<10^{-5}$ & $<2.1\times10^{-5}$ & 0.730\\
$MKI67$ & $CCNB1$ & 0.02067 & $<10^{-5}$ & $<2.1\times10^{-5}$ & 0.664\\
$ERBB2$ & $GRB7$  & 0.01858 & $<10^{-5}$ & $<2.1\times10^{-5}$ & 0.600\\
\midrule
$GATA3$ & $ERBB2$ & 0.00458 & $<10^{-5}$ & $<2.1\times10^{-5}$ & 0.280\\
$PGR$   & $GRB7$  & 0.00137 & 0.0489 & 0.0647 & 0.006\\
\bottomrule
\end{tabular}
\end{table}

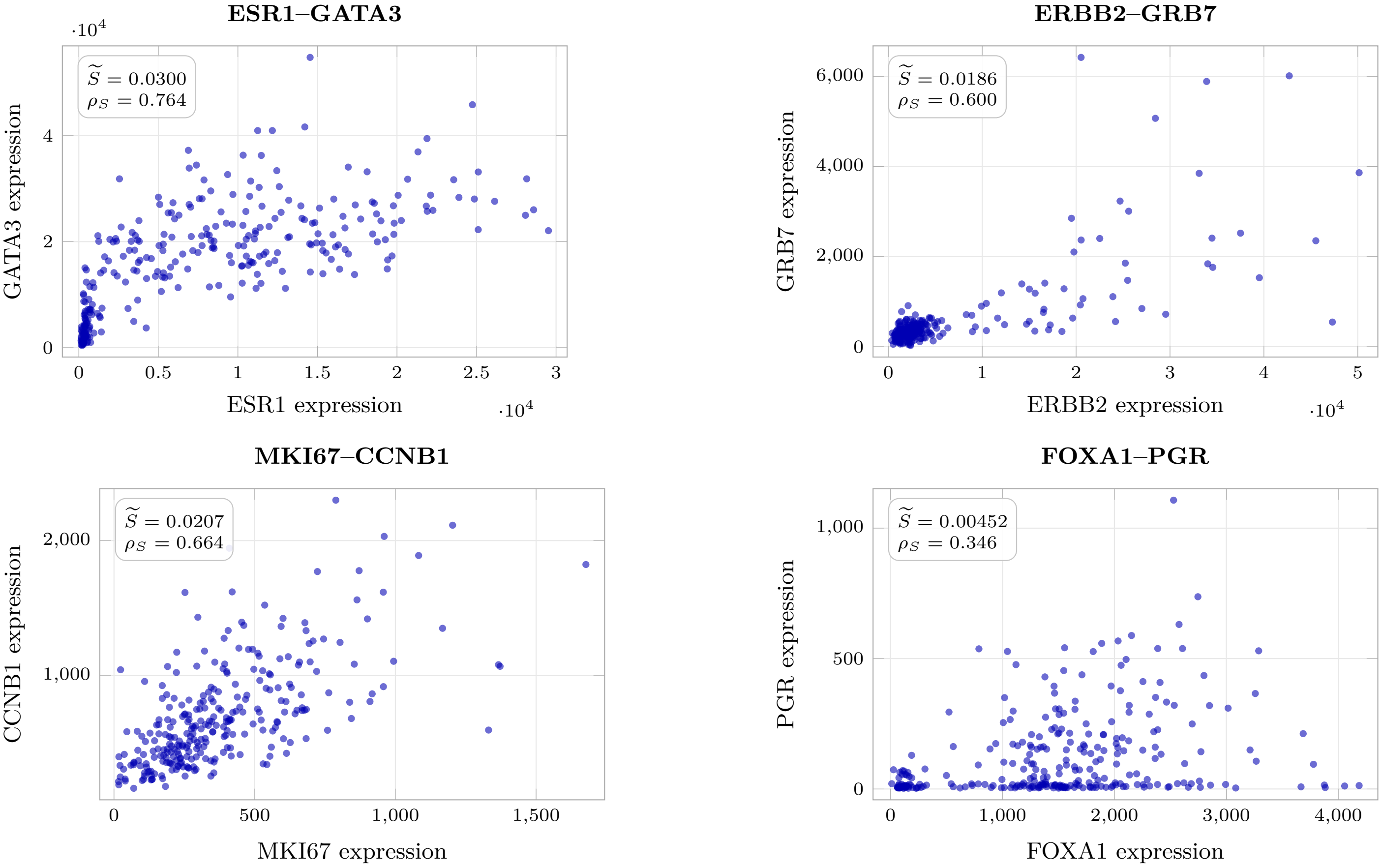
\begin{figure}[H]
\centering
\newcommand{\genepanel}[4]{%
\begin{tikzpicture}
\begin{axis}[
 width=.45\textwidth,height=.31\textwidth,
 title={\textbf{#1--#2}},
 xlabel={#1 expression},ylabel={#2 expression},
 tick label style={font=\scriptsize},label style={font=\small},
 title style={font=\small},grid=major,grid style={gray!18},
 axis line style={gray!65},tick style={gray!65},
 enlargelimits=0.04,clip marker paths=true]
\addplot[only marks,mark=*,mark size=1.15pt,
 blue!70!black,opacity=.58] table[x=#1,y=#2,col sep=comma]
 {#3};
\node[anchor=north west,fill=white,fill opacity=.88,text opacity=1,
 rounded corners,draw=gray!45,font=\scriptsize,align=left]
 at (rel axis cs:.03,.97) {#4};
\end{axis}
\end{tikzpicture}}
\genepanel{ESR1}{GATA3}{scatter_ESR1_GATA3.csv}
 {$\widetilde S=0.0300$\\$\rho_S=0.764$}
\hfill
\genepanel{ERBB2}{GRB7}{scatter_ERBB2_GRB7.csv}
 {$\widetilde S=0.0186$\\$\rho_S=0.600$}\\[4pt]
\genepanel{MKI67}{CCNB1}{scatter_MKI67_CCNB1.csv}
 {$\widetilde S=0.0207$\\$\rho_S=0.664$}
\hfill
\genepanel{FOXA1}{PGR}{scatter_FOXA1_PGR.csv}
 {$\widetilde S=0.00452$\\$\rho_S=0.346$}
\caption{Selected gene-expression pairs in GSE2034. Each point represents
one primary breast tumor. The annotations report the null-centered proposed
statistic and Spearman's rank correlation. The figure is descriptive; formal
inference is based on the permutation procedure in
Table~\ref{tab:gene-application}.}
\label{fig:gene-application}
\end{figure}

Figure~\ref{fig:gene-application} shows four expression pairs. The first
three display clear positive coexpression, although their shapes and marginal
scales differ. The $FOXA1$--$PGR$ panel illustrates a weaker association.
Here the directional description ``positive coexpression'' is based on the
scatterplots and the reported Spearman coefficients, not on the sign of
$\widetilde S$. A positive $\widetilde S$ denotes an excess relative to the
recombination benchmark and, because the proposed statistic is reflection
invariant, does not by itself identify a positive direction of association.
Because the proposed statistic is rank-based and invariant under strictly
monotone marginal transformations, these differences in scale do not affect
its value. The $GATA3$--$ERBB2$ result in
Table~\ref{tab:gene-application} is also noteworthy: Pearson's correlation is
$-0.078$ and Spearman's coefficient is $0.280$, yet the proposed permutation
test gives $q_{\rm BH}<2.1\times10^{-5}$. This discrepancy is consistent with
heterogeneous or non-elliptical dependence across tumors, although a formal
biological explanation would require adjustment for molecular subtype and
other clinical covariates.

The application uses the statistic as an unsigned screen for pairwise
gene-expression dependence. Applying the same procedure genome-wide would
require a substantially larger multiplicity correction and a computational
strategy for many gene pairs. The present
targeted analysis should therefore be viewed as a reproducible proof of
concept rather than as a newly validated breast-cancer gene network.  It does
not include an outcome-blind neutral gene panel, an independent breast-cancer
cohort, or association tests from the benchmark procedures for these 45
pairs; it therefore does not establish comparative biological discovery
performance or external replication.

\section{Conclusion}
We have introduced a rank-based test of independence for two continuous
random variables using a diagonal--off-diagonal contrast. At each sample
point, the local statistic compares the observed frequency of
opposite-quadrant pairings with a weighted benchmark formed from off-diagonal
recombinations.  The weighting is not just a computational device: an exact
combinatorial identity shows that it reproduces the product of the four
leave--one--out marginal counts.  This identity links the original set-based
definition, its rank representation, the population expansion, and the
statistic implemented in the numerical experiments. It also avoids explicit
enumeration of the off-diagonal recombinations: after marginal ranking, a
binary indexed tree sweep evaluates all joint quadrant counts, so one exact
evaluation requires $O(n\log n)$ time and $O(n)$ memory, as established in
Proposition~\ref{prop:computational-complexity}.

For two continuous univariate margins, the proposed statistic has
the same $O(n\log n)$ order as the specialized fast algorithm for univariate
distance covariance~\cite{HuoSzekely2016} and as fast algorithms for
Hoeffding's $D$, BKR's $R$, and $\tau^*$~\cite{EvenZohar2020}. Pearson's
coefficient can be
computed in $O(n)$ time, while standard sorting and inversion-counting
algorithms give $O(n\log n)$ implementations of Spearman's and Kendall's rank
coefficients; these procedures are computationally attractive but target more
specific forms of association. Standard implementations of the
original distance-rank HHG statistic operate on pairwise distances and their
ranks, and a direct implementation therefore requires at least quadratic time
or storage~\cite{HellerGorfine2013}. Subsequent
work within the HHG
framework has developed large-sample, atom-based variants with subquadratic
complexity by aggregating over a representative collection of partitions
rather than all candidate partitions~\cite{brill2018nonparametric}. These
comparisons describe algorithms with different constructions and inferential
scope: HHG applies to random vectors and has established consistency against
general dependent alternatives, whereas the present procedure is specialized
to two univariate continuous margins and has no comparable omnibus-consistency guarantee. Indeed,
Proposition~\ref{prop:failure-omnibus-identification} shows that its population
functional does not identify independence over the unrestricted copula class.
The $O(n\log n)$ bound is a concrete scalability property, not a
claim of general methodological superiority.

Evaluating the statistic and calibrating the test have different costs. One
evaluation of the proposed statistic costs $O(n\log n)$, but
$B$ sequential random permutations cost $O(Bn\log n)$. The asymptotic normal
calibration retains the single-evaluation cost and avoids this multiplicative
factor, at the price of the finite-sample approximation error documented in
Section~\ref{sec:asymptotic-simulation}. Permutation calibration, in contrast, provides finite-sample validity. Thus computational order, calibration
accuracy, dimensional scope, and power against particular alternatives should
be considered jointly when choosing among the proposed test, HHG, distance
covariance, and other established procedures.

The permutation-free xHSIC and xdCov tests provide another relevant point of
comparison \cite{ShekharKimRamdas2023}. They replace the degenerate null
limits of the original HSIC and distance-covariance statistics by
cross-statistic constructions with an asymptotically Gaussian null law. They
avoid repeating a quadratic-time statistic over many permutations,
while retaining broad consistency properties. By contrast, the proposed
statistic is intrinsically rank based and admits an $O(n\log n)$ evaluation;
its Gaussian limit follows from its own empirical-copula representation.
Here, ``permutation free'' and ``asymptotically normal'' describe a
shared inferential objective, not an equivalence between the statistics or
their computational costs. In both approaches, finite-sample accuracy of the
normal approximation remains an empirical consideration.

MultiFIT illustrates a different route to scalable finite-sample inference
\cite{GorskyMa2022MultiFIT}. Rather than calibrating one global statistic, it
performs an adaptive coarse-to-fine search over dyadic partitions, combines
local Fisher exact tests with multiplicity control, and attains finite-sample
level control without permutations or asymptotic calibration. This gives it
both broader multivariate scope and a local description of detected
dependence. The proposed method instead targets two continuous scalar margins
with one rank functional, offering a simpler $O(n\log n)$ summary and two
calibration options, but not MultiFIT's resampling-free finite-sample
guarantee.

Our numerical comparison is not meant to be an exhaustive benchmark of every
modern independence test. Section~\ref{sec:simulation} supplements the main
eleven-procedure comparison with canonical raw-data distance covariance and
six rank-scale procedures: distance covariance, HSIC, MGC,
Bergsma--Dassios $\tau^*$, Chatterjee's $\xi$, and Lin--Han's
$\xi_{n,M}^{\pm}$. The separate tables and
explicit calibration description are essential: Raw dCov uses conditional
within-sample permutations, while the rank-scale procedures use a common
Monte Carlo rank-null reference that differs from the conditional calibration
of the proposed procedure. The xHSIC and xdCov variants are not added as
further columns because the study already includes canonical and
rank-transformed distance covariance together with rank-transformed HSIC as
representatives of the corresponding distance and kernel families, whereas
the cross versions are distinct sample-splitting
constructions designed specifically to replace permutation calibration by a
Gaussian approximation. Including them would require a separate,
prespecified comparison of calibration accuracy and power for those variants,
rather than treating them as interchangeable implementations of HSIC and
dCov. MultiFIT is not added as another column because its implementation
requires prespecifying partition-depth, screening, and multiplicity-control
choices, and because its principal contribution concerns adaptive
multivariate localization rather than another calibration of the statistics
already tabulated. A valid empirical comparison would require a
separate design covering those choices. By contrast, the Lin--Han
nearest-neighbor extension is included in the post-audit comparison with the
single prespecified choice $M=\lfloor\sqrt n\rfloor$; its results are not part
of the original aggregate averages. The Henzi--Law
procedure is also not a like-for-like benchmark: it is designed for optional
stopping in a sequential data stream, whereas every procedure and sample size
in the present simulations is fixed in advance. The empirical rankings therefore apply only to the implementations and scenarios we actually evaluated, and should not be generalized to the whole contemporary literature.

Theorem~\ref{thm:identified-consistency} further shows that both the
asymptotically calibrated and exact-permutation versions are consistent
against every fixed alternative for which
$\mathcal S(C)\ne1/36$. This includes all nonindependent FGM copulas and the
mixture family examined analytically in
Proposition~\ref{prop:classical-relation}. The limit of this result is marked by the dependent null-level copula in
Proposition~\ref{prop:failure-omnibus-identification}; finite-sample
permutation validity under the null remains unaffected.

The finite-sample theory establishes deterministic bounds for the local and
global statistics, allows both positive and negative contrasts, and gives the
exact null expectation
\[
 \mu_n=\frac{m_n-2}{36(m_n-1)},
 \qquad m_n=(n-1)(n-2),
\]
where $\mu_n\to1/36$.  Invariance under strictly monotone transformations of
either margin confirms that the procedure is rank-based. Its additional
invariance under coordinate reflections means that it measures the magnitude
of departure from the recombination benchmark rather than the direction of
association.  At the population level, the statistic targets the copula
functional $\mathcal S(C)$ in \eqref{eq:population-global-contrast}.  The
decomposition in Section~\ref{sec:classical-relations} gives explicit
relations with Hoeffding's and the
Blum--Kiefer--Rosenblatt functionals, while also showing that the proposed
functional is not a universal rescaling of either one.

Two complementary calibration methods are available.  Under independence and
continuous margins, permuting one coordinate gives finite-sample level control
and is the preferred option when accurate small-sample inference is
required.  The empirical-copula expansion also yields
\[
 90\sqrt n\bigl(\mathbb S_n^{\mathbf X}-\mu_n\bigr)
 \rightsquigarrow N(0,1),
\]
providing a computationally simpler large-sample calibration.  The null
experiments clarify the distinction between validity of this limit and its
finite-sample accuracy.  Direct normal calibration is substantially liberal
for $20\leq n\leq100$ and remains detectably liberal at $n=200$; in the
reported large-sample experiment, its empirical size is compatible with
$0.05$, at the available Monte Carlo precision, from $n=600$ onward.  The
value $n=600$ describes this design rather than a universal sample-size
threshold.  The analysis further establishes the
sharper first-order relation
\[
 n\bigl(\mathbb S_n^{\mathbf X}-\mathcal T_n\bigr)
 \xrightarrow{p}-\frac{1}{12}
\]
under independence, which the simulations confirm numerically.

The permutation-calibrated comparison in Section~\ref{sec:simulation}
contains one null model and fifteen prespecified alternatives spanning linear,
hidden nonlinear, and visible nonlinear dependence.  The proposed test is
particularly competitive for several symmetric and hidden nonlinear
structures, including the annular and restricted-uniform models, whereas the
classical correlation tests retain their expected strength under Gaussian
linear association. The detailed qualifications concerning empirical size,
ceiling effects, aggregate summaries, omitted large-sample comparators, and
the separately reported exploratory Diamond angle are given alongside the
corresponding experiments rather than repeated here. Because $L_n$, $JL_n$,
$JLM_n$, and HHG were not run in the large-sample experiment, it cannot support
comparative conclusions about those omitted methods.

The breast-cancer application in Section~\ref{sec:genetic-application}
gives a reproducible illustration with real gene-expression data. The
permutation analysis provides strong evidence of dependence for selected
pairs within luminal, HER2-amplicon, and proliferation-related gene groups,
including an $ERBB2$--$GRB7$ expression association consistent with the
established shared-amplicon biology~\cite{Stein1994GRB7}. Overall, 33 of the
45 tested pairs have Benjamini--Hochberg-adjusted permutation $p$-values below
$0.05$, and 30 remain below $0.05$ with the more conservative
Benjamini--Yekutieli adjustment for arbitrary dependence. Because the
dependence condition required for formal Benjamini--Hochberg
false-discovery-rate control was not established here, the former count is
descriptive. The application supports the intended use as a pairwise
dependence screen. In this targeted panel, $ERBB2$--$GRB7$ functions as an
expected positive control rather than a novel finding; a neutral gene panel,
external-cohort replication, and comparative benchmark analysis were outside
the scope of this application. Further interpretation is
given in Section~\ref{sec:genetic-application}.

Several theoretical and methodological questions remain open. In particular, the asymptotic distributions under general fixed and contiguous alternatives have yet to be derived. Other directions for future
work include characterizing broader identifiable subclasses and the geometry
of the centered functional's zero set, developing fixed- and local-alternative
theory, constructing
higher-order or studentized finite-sample corrections, and conducting
prespecified size-adjusted comparisons over broader model classes.  These developments would clarify the statistical scope of the
proposed functional and the settings in which its calibration and power
properties are most useful.
	
\section*{Funding}
This research received no specific grant from any funding agency in the
public, commercial, or not-for-profit sectors.

\section*{Author contributions}
Sergio Luis Mercado Londo\~no: Conceptualization, Methodology, Software,
Validation, Formal analysis, Investigation, Data curation, Visualization,
Writing---original draft, and Writing---review and editing.

Christian E. Galarza: Supervision and Writing---review and editing.

\section*{Competing interests}
The authors declare no financial or personal competing interests related to
this work.

\section*{Data availability}
The empirical application uses the publicly available breast-cancer
microarray dataset GSE2034 from the NCBI Gene Expression Omnibus
(\url{https://www.ncbi.nlm.nih.gov/geo/query/acc.cgi?acc=GSE2034}), originally
reported by Wang et al.~\cite{Wang2005GSE2034}, together with the corresponding
Affymetrix HG-U133A platform annotation GPL96
(\url{https://www.ncbi.nlm.nih.gov/geo/query/acc.cgi?acc=GPL96}). The
simulation data are synthetic and can be regenerated from the reported
data-generating mechanisms, seeds, and code.

\section*{Code availability}
Code and data are available from the authors upon request.

\section*{Author responsibility}
Both authors approved the final version of the manuscript and accept full
responsibility for the accuracy and
integrity of the work.

\section*{Declaration of AI-assisted technologies}
OpenAI Codex was used during the revision of this manuscript to assist with
scientific and language editing, bibliographic searches and verification,
execution and auditing of the simulation code prepared and organized by the
first author, production of tables and figures from the resulting computational
outputs, and identification of publicly available data for the empirical
application. The first author designed the simulation scenarios and retained
control over the methodological and analytical decisions, including the final
choice of scenarios, gene panel, analysis rules, interpretations, and
manuscript claims. AI suggestions were treated as nonauthoritative and were checked by the first author against the locally executed code, retained numerical
outputs, identifiable bibliographic records, and, where relevant, the cited
primary sources. All numerical results reported in the manuscript were
obtained by locally executing the documented R, Python, and C++ code; Codex did not
supply untraceable numerical results or synthetic empirical data. Claude (Anthropic)
was subsequently used for language editing of the manuscript, for an
independent recomputation of selected rejection estimates as a consistency
check, and for a first draft of the remark on local Gaussian alternatives in
Section~\ref{sec:bias-stress}. The authors
reviewed the resulting text, code, tables, figures, references, and analyses and accept
full responsibility for the accuracy, originality, and integrity of the final
manuscript. Neither OpenAI Codex nor Claude is an author, and neither assumed responsibility
for any scientific decision.
	
\appendix
\section{Technical proofs}\label{app:technical-proofs}

This appendix contains the two finite-sample identities on which the main
development relies. Proposition~\ref{prop:weighted-identity} justifies the
weighted off-diagonal benchmark in \eqref{eq:PO-Q1} and is used in the rank
representation and population expansion. The second proof establishes the
exact centering asserted in Proposition~\ref{Prop_22}, which is used in the
asymptotic statistic and in the simulation study.

\subsection{Exact weighted off-diagonal identity}\label{app:h0-identity}

For a fixed pivot $k$, let $a$ and $c$ denote the numbers of nonpivot
observations below and above $X_{1k}$ in the first margin, and let $b$ and $d$
denote the corresponding counts in the second margin.

\begin{proposition}[Weighted off-diagonal identity]
\label{prop:weighted-identity}
For every sample of size $n\geq3$ without marginal ties and every pivot $k$,
\[
\sum_{\substack{\mathbf p,\mathbf q\in\Delta_n^c(\mathbf X;k)\\
                 \mathbf p\ne\mathbf q}}
w_k(\mathbf p,\mathbf q)K_k(\mathbf p,\mathbf q)=abcd,
\]
where $K_k(\mathbf p,\mathbf q)$ is the sum of the two opposite-quadrant
indicators appearing in \eqref{eq:PO-Q1}, and $a,c$ (respectively, $b,d$)
are the numbers of nonpivot observations below and above the pivot in the
first (respectively, second) margin. Consequently, the numerator of
$\mathrm P_{\mathrm O}^{\mathbf X}(n\mid k)$ equals the product of the four
leave--one--out marginal counts.
\end{proposition}

\begin{proof}
Let $K_k(\mathbf p,\mathbf q)$ denote the sum of the two opposite-quadrant
indicators inside the brackets in \eqref{eq:PO-Q1}. Abbreviate
\[
a=\sum_{j\ne k}\boldone\{X_{1j}<X_{1k}\},\quad
c=\sum_{j\ne k}\boldone\{X_{1j}>X_{1k}\},\quad
b=\sum_{j\ne k}\boldone\{X_{2j}<X_{2k}\},\quad
d=\sum_{j\ne k}\boldone\{X_{2j}>X_{2k}\}.
\]
Expanding the four marginal counts gives
\begin{equation}\label{eq:abcd-expansion}
abcd=
\sum_{\substack{j,\ell\in [n]_{-k},\ j\ne\ell\\
                  r,s\in [n]_{-k},\ r\ne s}}
\boldone\{X_{1j}<X_{1k},\ X_{1\ell}>X_{1k},
            X_{2r}<X_{2k},\ X_{2s}>X_{2k}\}.
\end{equation}
For a fixed quadruple $(j,\ell,r,s)$ whose indicator in
\eqref{eq:abcd-expansion} equals one, its coordinates can be grouped in
the following two oriented ways:
\[
\begin{array}{lll}
\mathrm{I}:&(X_{1\ell},X_{2s}),\ (X_{1j},X_{2r})&(>>,<<),\\
\mathrm{II}:&(X_{1j},X_{2s}),\ (X_{1\ell},X_{2r})&(<>,><).
\end{array}
\]
If $j,r,\ell,s$ are all distinct, both groupings consist of points of
$\Delta_n^c(\mathbf X;k)$ and each receives weight one half under
$w_k$. If fewer than four indices are distinct, the restrictions
$j\ne\ell$ and $r\ne s$ imply that exactly one of the two groupings is
off-diagonal; that grouping contributes one through $w_k$. Thus every
nonzero summand in \eqref{eq:abcd-expansion} contributes exactly one to
the weighted sum in \eqref{eq:PO-Q1}.

Conversely, every pair counted by $K_k(\mathbf p,\mathbf q)$ uniquely determines the
corresponding quadruple and oriented grouping. Therefore
\[
\sum_{\substack{\mathbf p,\mathbf q\in\Delta_n^c(\mathbf X;k)\\\mathbf p\ne\mathbf q}}
w_k(\mathbf p,\mathbf q)K_k(\mathbf p,\mathbf q)=abcd,
\]
which gives the marginal-count identity used in the subsequent
calculations. Note that $\mathbf p\ne\mathbf q$ is automatic whenever
$K_k(\mathbf p,\mathbf q)=1$, because $\mathbf p$ and $\mathbf q$ lie in
opposite quadrants. The identity is deterministic and requires only
the absence of marginal ties.
\end{proof}

\subsection{Finite-sample null centering}\label{app:null-mean}

We now give the permutation-count proof of
Proposition~\ref{Prop_22}. This calculation supplies the exact centering used
throughout the null asymptotic analysis.

\begin{proof}[Proof of Proposition~\ref{Prop_22}]
Put $N=n-1$ and fix the pivot $k$. Under $H_0$, the two marginal rank
vectors are independent uniform permutations. For two distinct
nonpivot indices $j$ and $\ell$, each of the two configurations counted
in the diagonal numerator prescribes one of the six possible orderings
of $(X_{1j},X_{1k},X_{1\ell})$ and, independently, one of the six
possible orderings in the second margin. Hence each has probability
$1/36$. Since there are $N(N-1)=m_n$ ordered choices of $(j,\ell)$,
\[
\mathbb E_0\!\left[\mathrm P_{\Delta}^{\mathbf X}(n\mid k)\right]
=\frac1{18}.
\]

Let $A$ and $B$ be the numbers of nonpivot observations below the pivot
in the first and second margins. Under $H_0$, $A$ and $B$ are independent
and uniform on $\{0,\ldots,N\}$. Since
$\mathbb E[A(N-A)]=\mathbb E[B(N-B)]=N(N-1)/6=m_n/6$,
\[
\mathbb E_0\!\left[\mathrm P_{\mathrm O}^{\mathbf X}(n\mid k)\right]
=\frac{\mathbb E[A(N-A)]\mathbb E[B(N-B)]}{m_n(m_n-1)}
=\frac{m_n}{36(m_n-1)}.
\]
Subtracting the two expressions gives
\[
\mathbb E_0\!\left[\mathbb S_n^{\mathbf X}(k)\right]
=\mu_n=\frac{m_n-2}{36(m_n-1)}.
\]
Exchangeability in the pivot index yields the same expectation for the
global average. Finally,
\[
 \mu_n-\frac1{36}=-\frac1{36(m_n-1)}=O(n^{-2}),
\]
which proves the last assertion.
\end{proof}

\bibliographystyle{abbrv}
\bibliography{abntex2-modelo-references}
	
\end{document}